\documentclass[10pt,onecolumn,table]{article}
\usepackage[T1]{fontenc}
\usepackage{lmodern}
\usepackage{graphicx,amssymb,amsmath,amsthm}
\usepackage{geometry}
\usepackage[authoryear,round]{natbib}
\usepackage{booktabs}
\usepackage{microtype}
\usepackage[most]{tcolorbox}
\usepackage{enumitem,array,colortbl}
\tcbuselibrary{skins,breakable,theorems}
\tcbset{lines before break=8, fontupper={\interlinepenalty=10000\relax}} 
\usepackage{wrapfig}
\usepackage{fancyhdr}
\usepackage[hidelinks]{hyperref}

\definecolor{assumptioncolor}{RGB}{70,130,180}    
\definecolor{lemmacolor}{RGB}{84,110,122}         
\definecolor{theoremcolor}{RGB}{46,125,50}        
\definecolor{propositioncolor}{RGB}{176,116,0}    
\definecolor{corollarycolor}{RGB}{156,39,176}     
\definecolor{assumpbg}{RGB}{242,248,254}          
\definecolor{lemmabg}{RGB}{245,247,249}           
\definecolor{theombg}{RGB}{245,251,246}           
\definecolor{propbg}{RGB}{254,250,241}            
\definecolor{corollbg}{RGB}{251,245,254}          
\definecolor{darktext}{RGB}{30,30,30}             

\newtcbtheorem[auto counter]{styledassumption}{Assumption}{
    enhanced,
    breakable,
    colback=assumpbg,
    colframe=assumptioncolor!80!black,
    colbacktitle=assumpbg,
    coltitle=darktext,
    fonttitle=\bfseries\large,
    attach boxed title to top left={yshift=-2mm, xshift=3mm},
    boxed title style={
        sharp corners,
        boxrule=1.2pt,
        colframe=assumptioncolor!80!black,
        colback=assumpbg,
        left=2mm, right=2mm, top=1.5mm, bottom=1.5mm
    },
    top=4mm, bottom=4mm, left=4mm, right=4mm,
    arc=1.5mm,
    before upper=\color{black}
}{ass}

\newtcbtheorem[auto counter]{styledlemma}{Lemma}{
    enhanced,
    breakable,
    colback=lemmabg,
    colframe=lemmacolor!80!black,
    colbacktitle=lemmabg,
    coltitle=darktext,
    fonttitle=\bfseries\large,
    attach boxed title to top left={yshift=-2mm, xshift=3mm},
    boxed title style={
        sharp corners,
        boxrule=1.2pt,
        colframe=lemmacolor!80!black,
        colback=lemmabg,
        left=2mm, right=2mm, top=1.5mm, bottom=1.5mm
    },
    top=4mm, bottom=4mm, left=4mm, right=4mm,
    arc=1.5mm,
    before upper=\color{black}
}{lem}

\newtcbtheorem[auto counter]{styledtheorem}{Theorem}{
    enhanced,
    breakable,
    colback=theombg,
    colframe=theoremcolor!80!black,
    colbacktitle=theombg,
    coltitle=darktext,
    fonttitle=\bfseries\large,
    attach boxed title to top left={yshift=-2mm, xshift=3mm},
    boxed title style={
        sharp corners,
        boxrule=1.2pt,
        colframe=theoremcolor!80!black,
        colback=theombg,
        left=2mm, right=2mm, top=1.5mm, bottom=1.5mm
    },
    top=4mm, bottom=4mm, left=4mm, right=4mm,
    arc=1.5mm,
    before upper=\color{black}
}{thm}

\newtcbtheorem[auto counter]{styledproposition}{Proposition}{
    enhanced,
    breakable,
    colback=propbg,
    colframe=propositioncolor!80!black,
    colbacktitle=propbg,
    coltitle=darktext,
    fonttitle=\bfseries\large,
    attach boxed title to top left={yshift=-2mm, xshift=3mm},
    boxed title style={
        sharp corners,
        boxrule=1.2pt,
        colframe=propositioncolor!80!black,
        colback=propbg,
        left=2mm, right=2mm, top=1.5mm, bottom=1.5mm
    },
    top=4mm, bottom=4mm, left=4mm, right=4mm,
    arc=1.5mm,
    before upper=\color{black}
}{prop}

\newtcbtheorem[auto counter]{styledcorollary}{Corollary}{
    enhanced,
    breakable,
    colback=corollbg,
    colframe=corollarycolor!80!black,
    colbacktitle=corollbg,
    coltitle=darktext,
    fonttitle=\bfseries\large,
    attach boxed title to top left={yshift=-2mm, xshift=3mm},
    boxed title style={
        sharp corners,
        boxrule=1.2pt,
        colframe=corollarycolor!80!black,
        colback=corollbg,
        left=2mm, right=2mm, top=1.5mm, bottom=1.5mm
    },
    top=4mm, bottom=4mm, left=4mm, right=4mm,
    arc=1.5mm,
    before upper=\color{black}
}{cor}

\DeclareMathOperator{\sech}{sech}
\DeclareMathOperator{\arcosh}{arcosh}
\newcommand{\R}{\mathbb R}
\newcommand{\E}{\mathbb E}
\renewcommand{\Pr}{\mathbb P}
\newcommand{\gd}{g^\dagger}
\newcommand{\xh}{\hat x}

\title{Can Human Adaptation Keep Pace with AI?\\ A Dynamic Theory of Human--AI Substitution}

\author{Bonny Banerjee$^{1,}$\thanks{Corresponding author: bonnybanerjee@yahoo.com} ~~ Simanti Bandyopadhyay$^2$ ~~ Shreya Singh$^3$\\
\\
$^1$Independent Scholar, USA\\ 
$^2$School of Management and Entrepreneurship, Shiv Nadar University, Delhi-NCR, India\\
$^3$Chennai Mathematical Institute, Chennai, Tamil Nadu, India\\
}

\date{}

\begin{document}

{\setlength{\tabcolsep}{-3pt}\maketitle} 

\begin{abstract}
\noindent As AI gets cheaper, when can humans keep or regain a task? Technology-gap models often specify how fast laggards catch up. Our innovation is to derive this speed endogenously from equilibrium investment in a human--AI contest for a task, where cost reductions last but incentives fade as either side pulls ahead. Our contribution to economics is to establish what static task assignment can and cannot reveal about whether automation lasts. With short-lived decision makers, the one-period assignment rule reveals a speed limit for AI progress per round: the largest cost disadvantage humans can overcome in one contest, provided the threshold is positive. At or below it, every incumbent keeps the task; at or above it, no displaced human recovers. Yet two tasks with identical one-period assignment rules, the same initial realized cost gap and the same AI progress can differ in retention above the limit and recovery below it. Below the limit, even without switching costs, one large improvement can displace humans for good, whereas the same improvement delivered in small steps would not.
\end{abstract}

\textbf{Keywords:} Artificial intelligence, Human--AI substitution, Human adaptation, Dynamic contests, Path dependence, Technological change.

\textbf{JEL codes:} O33, J24, C73, C62, L23.

\section{Introduction}
\label{sec:introduction}

Assigning a task to a human or to an AI agent is rarely a final decision. An AI agent that is too expensive or unreliable today may be the cheaper choice tomorrow. From 2019 to early 2025, the length, in human working time, of software tasks that the best AI agents completed about half of the time doubled roughly every seven months \citep{kwa2025}. In the three years to March 2025, the price per token at a given level of performance fell by factors of 9 to 900 per year, depending on the benchmark and the level \citep{epoch2025inference}. Humans improve as well. They train, redesign their work and avoid errors. How fast can AI progress before human adaptation can no longer offset it? And when can humans win back a lost task?

This paper answers both questions. Its innovation is to derive, rather than assume, the speed at which humans catch up with AI from equilibrium investment by both sides in a contest for the task. How this speed varies with the cost gap governs how much AI progress humans can withstand. The contribution to economics is a dynamic theory of whether automation lasts. It establishes when a one-period assignment rule is enough to settle who keeps or regains a task, when a loss is permanent, and when identical rules permit opposite outcomes.

Current costs alone cannot answer these questions, because the cost gap between a human and an AI agent is itself an outcome of investment. When the two are close in cost, a small improvement can decide who performs the task, and both sides have strong incentives to invest. When one is far ahead, a small improvement changes little, and both sides invest less. The side that falls behind therefore loses part of its incentive to catch up. Whether humans keep pace with AI depends on how much ground they gain under these fading incentives and how much they lose to outside progress.

\paragraph{Innovation.} Models of technology gaps often specify how fast a laggard catches up as a function of its distance from the leader \citep{nelson1966,verspagen1991,benhabib2005}. Here, this speed is the equilibrium outcome of a contest in which both sides invest. In every period, a human side and an AI side choose costly efforts to lower their own risk-adjusted costs of performing the task, and the task goes to the agent with the lower cost. This is the one-period effort-and-allocation game of the Human--AI Task Allocation (HAT) model of \citet{banerjee2026hat}. We let its cost reductions persist while AI progress from outside the contest shifts relative costs in favor of the AI agent by $\delta$ in every period. Let $x$ be the cost gap at the end of a period, the human agent's cost minus the AI agent's. In equilibrium, the two sides' efforts together lower this gap by an amount $N(x)$, the \emph{net adaptation} of the human side, an equilibrium object determined by the contest's sensitivity to cost differences, the stakes, and the cost and effectiveness of adaptation on both sides. As in the one-dimensional race of \citet{harris1987}, competition intensifies as the gap narrows. Here, both sides' incentives are strongest when costs are tied and vanish as the gap grows. What decides whether humans keep pace with AI, however, is net adaptation, the difference between the two sides' cost reductions, which can be greatest away from a tie.

\paragraph{Contribution to economics.} Static models of task assignment explain who performs a task at given costs. Our dynamic theory explains whether the assignment lasts. Its three contributions show what static assignment, that is, the complete one-period rule for every initial cost gap, reveals about the long run, what it cannot reveal (Table~\ref{tab:reveals}) and why history matters.

\begin{table}[t!]
\centering
\caption{What the one-period assignment rule reveals about the long run (Theorem~\ref{thm:retention}) and what it does not (Corollary~\ref{cor:rule}). The threshold is the largest cost disadvantage that humans can overcome in one contest, here taken to be positive. AI progress is sustained, free of shocks and measured per round.}
\label{tab:reveals}
\small
\renewcommand{\arraystretch}{1.2}
\begin{tcolorbox}[enhanced, sharp corners, boxrule=0pt, colback=white, frame hidden]
\centering
\rowcolors{1}{gray!20}{gray!0}
\begin{tabular}{>{\raggedright\arraybackslash}p{3.95cm}>{\raggedright\arraybackslash}p{5.6cm}>{\raggedright\arraybackslash}p{3.9cm}}
\toprule
\textbf{AI progress} & \textbf{Revealed} & \textbf{Not revealed in general} \\
\midrule
Slower than the threshold & Every incumbent keeps the task. & Who regains the task \\
Equal to the threshold & Whoever holds the task keeps it. & --- \\
Faster than the threshold & No displaced human regains the task. & Who keeps the task \\
\bottomrule
\end{tabular}
\end{tcolorbox}
\end{table}

\emph{First, static task assignment reveals a speed limit for AI progress.} In a single contest, the human agent is selected if and only if its initial cost disadvantage is at most $\gd=N(0)$, the net adaptation in a tied contest. We take $\gd$ to be positive throughout this introduction. With short-lived decision makers, it is then also a \emph{speed limit} for AI progress, measured per round of adaptation (Theorem~\ref{thm:retention}). If $\delta\le\gd$, every human agent who holds the task keeps it. If $\delta\ge\gd$, no human agent who has lost the task regains it. The reason is that an incumbent begins each period at most $\delta$ behind, whereas a displaced human agent begins it more than $\delta$ behind, so the contest that settles one-time substitution also settles every later period. The argument needs only the same threshold rule in every period and a start from the last realized gap plus $\delta$, whatever stakes and technologies lie behind the threshold.

\emph{Second, static task assignment cannot in general reveal which incumbents survive faster progress or which displaced humans recover under slower progress.} Two tasks that are assigned identically at every initial cost gap in a single contest can have opposite long-run outcomes from the same initial realized cost gap and under the same AI progress (Corollary~\ref{cor:rule}). They differ in how investment responds away from parity. Among incumbents, the highest rate that at least one can withstand, the \emph{critical rate}, is the largest net adaptation at any gap, $\bar g=\max_xN(x)$. It equals the speed limit if and only if net adaptation is maximized at cost parity. When cost reductions respond to incentives with constant elasticities and effort caps do not bind, it does so whenever the elasticity is at least as large on the human side as on the AI side (Proposition~\ref{prop:coincide}). When it peaks elsewhere, progress between the two rates spares incumbents with a sufficient lead and displaces all others for good, although all face the same technology and incentives.

\emph{Third, persistent cost reductions and fading incentives make automation path dependent.} In other models, history matters because of increasing returns, switching costs or sunk costs of entry \citep{arthur1989,farrell2007,baldwin1989}. Here, it matters because the cost gap carries over and a wider gap weakens the incentives to close it. If $0<\delta<\gd$ and net adaptation is strictly larger the closer the contest, the gap has a stable steady state, in which the human agent keeps a constant cost advantage, and a tipping point, beyond which it falls ever further behind (Theorem~\ref{thm:longrun}). One large AI improvement that carries the gap past the tipping point displaces humans for good, although the same improvement, spread over enough periods, would never have displaced them (Proposition~\ref{prop:shock}). This timing effect separates the mechanism from models in which only the total improvement matters. In the linear--quadratic case, the incentives that keep a task do not depend on the size of the lead, whereas those that win it back grow exponentially with the gap (Proposition~\ref{prop:statics}). Timing can thus decide whether displacement lasts.

\paragraph{Further results.} Human roles can also be less secure than they look. In the linear--quadratic case, if progress is only slightly faster than the critical rate, costs stay close for a long time before the AI agent pulls away (Proposition~\ref{prop:timing}). Even below the speed limit, continuing AI progress can end a human role for good if the capacity to lower costs is finite, adaptation gains depreciate or shocks recur (Propositions~\ref{prop:depreciation} and~\ref{prop:capacity} and Theorem~\ref{thm:shocks}). Under recurring shocks, however, the first loss of a task can precede the final one by a long time if the human side keeps adapting (Proposition~\ref{prop:duration} and Corollary~\ref{cor:return}).

\paragraph{Relation to HAT, scope and outline.} The effort-and-allocation game, its equilibrium threshold and its allocation rule come from HAT. HAT also lets AI costs fall over time, but with human costs fixed (Corollary~6 there). The dynamics, in which both sides keep adapting, are new. The main analysis assumes short-lived decision makers. In the constant-gap equilibria between patient sides that we study, the highest sustainable rate is larger under the conditions stated there, but still finite (Section~\ref{sec:foresight}). We study one task and take AI progress, the stakes and the allocation rule as given. The baseline results concern task assignment, not employment, wages or welfare. Section~\ref{sec:related} discusses related work, Section~\ref{sec:model} the model, Section~\ref{sec:dynamics} the results and Section~\ref{sec:discussion} their implications. Section~\ref{sec:conclusion} concludes. The appendices contain proofs, extensions, numerical methods and a summary of HAT.

\section{Related Work}
\label{sec:related}

\paragraph{Automation, tasks and skills.} Task-based models explain which tasks machines take over and how automation and new tasks together shape the demand for labor \citep{autor2003,acemoglu2018,acemoglu2019}. Education and technology have been described as being in a race \citep{goldin2008}, and human capital is itself an investment \citep{benporath1967} that can depreciate when a career is interrupted \citep{mincer1982}. Recent work asks how AI affects the acquisition and loss of skill \citep{garicano2025,caosun2026}, the learning that sustains collective knowledge \citep{acemoglu2026}, the incentives of workers who train their AI replacements \citep{ganslandry2026} and the risk of a human-capital trap \citep{afrouzi2026}. Others study what the pace of change means for wages \citep{korinek2024}, when the capacity to retrain is limited \citep{levyyeyati2026} and when humans must find new moves against an AI that learns them \citep{vakilinia2026}. We take a complementary, task-level view, following one task that a human and an AI agent can both perform and asking how investment by both sides determines who holds it over time.

\paragraph{Technology gaps and critical rates.} In the second model of \citet{nelson1966}, catch-up is proportional to the relative gap, so any positive level of human capital lets the follower's growth converge to the frontier's constant rate. If catch-up is bounded, the follower can match only a limited rate and may fall behind for good \citep{verspagen1991,benhabib2005}. The closest parallel to our steady states is in \citet{verspagen1991}, where a stable and an unstable technology gap merge and vanish as the leader's advantage in research rises relative to the follower's capacity to learn. Similar limits arise for evolution in a changing environment \citep{osmond2017,klausmeier2020} and for systems driven at a steady rate \citep{ashwin2012}. Critical rates and tipping points are thus familiar. We derive the force that opposes progress from the equilibrium investment of two competing sides. This allows us to show when the highest sustainable rate of progress, if there is one, equals the threshold of the one-period assignment problem and when it exceeds that threshold. It also shows what static assignment cannot reveal: tasks with identical one-period rules can have opposite long-run outcomes.

\paragraph{Contests and dynamic rivalry.} Effort incentives in our stage game take the difference form of \citet{hirshleifer1989}. A lead by either side weakens the incentives of both, as in the one-dimensional race of \citet{harris1987}, where efforts rise as the competitors draw closer. This is related to the discouragement effect in dynamic contests \citep{konrad2012}. Models of dynamic rivalry ask whether leaders extend their lead or laggards catch up \citep{harris1987,budd1993,athey2001}. Close rivalry can spur innovation \citep{aghion2001,aghion2005}, although a firm may instead invest when it is sufficiently far ahead or when it is behind \citep{horner2004}. In other dynamic contests, efforts or investments build up assets \citep{grossmann2011} or human capital \citep{keskin2019}. We add an outside force that moves the gap in one direction and ask how strong it can be before rivalry no longer holds it.

\paragraph{Path dependence.} In models of technology adoption, history matters because of increasing returns \citep{arthur1989} or because of switching costs and network effects \citep{farrell2007}. In models of trade, it matters because entry costs are sunk \citep{baldwin1989}. In our model, switching between agents is costless and adoption has no increasing returns. A one-time improvement can have a lasting effect on the assignment because the wider gap weakens the incentives to close it.

\paragraph{Competition between humans and AI.} \citet{yao2024creators} study how human creators compete with generative AI in a generalized Tullock contest, and \citet{esmaeili2026creation} the strategy over time of a human contributor whose AI competitor learns from human output. We build on HAT, a theory of how organizations allocate tasks between human and AI agents. It includes a one-period game in which both sides lower their costs before the task is assigned, which determines who is selected at given initial costs. We ask what happens when the task must be defended against continuing AI progress.

\section{The Model}
\label{sec:model}

We repeat the stage game of HAT over time. We use this name both for the model and for the paper that introduces it \citep{banerjee2026hat}, whose title refers to its main result, the Human--AI Substitution Principle. This section summarizes what we take from HAT, so that the present paper can be read on its own, and adds the dynamics. Numbers of sections and results marked ``there'' refer to HAT. Appendix~\ref{app:hat} describes the setting behind the game, compares the notation and lists every result of HAT that we use.

\paragraph{Costs and assignment.} An agent that performs a task has a direct cost $C$ per unit of time and a risk $R\ge0$. HAT combines the two in the \emph{risk-adjusted cost}
\begin{equation}
\widetilde C=C+\lambda R,
\label{eq:riskadjusted}
\end{equation}
where $\lambda\ge0$ is the organization's sensitivity to risk, which converts risk into units of cost. For human agents, risk covers errors, absenteeism and turnover. For AI agents, it covers reliability, compliance and reputation. The organization minimizes total risk-adjusted cost. Moving a share of a task from one agent to another changes the total by that share times the difference between their risk-adjusted costs. Unless there are further constraints, it is therefore optimal to assign the whole task to the agent with the lower risk-adjusted cost (Theorems~5 and~6 there). We follow one task over time and compare one human agent, $H$, with one AI agent, $A$.

\paragraph{Adaptation.} Before the task is assigned, both sides can lower their own risk-adjusted costs (Theorem~16 there). The human side does so through upskilling, task redesign and process improvement, and the AI side through capability improvement, fine-tuning, monitoring and compliance controls. The decision maker on the AI side is the provider, the developer or the organizational unit that is responsible for the AI agent and benefits from its use. The AI agent itself needs no economic preferences (Section~5.6 there).

\subsection{The Stage Game}
\label{sec:stage}

In each period $t=0,1,2,\dots$, the two sides play the effort-and-allocation game of HAT. They enter the period with risk-adjusted costs $\widetilde C_H^0$ and $\widetilde C_A^0$, and $y=\widetilde C_H^0-\widetilde C_A^0$ denotes the \emph{initial cost gap}. Each side $i\in\{H,A\}$ chooses an adaptation effort $u_i\in U_i=[0,\bar u_i]$. Effort costs $\varphi_i(u_i)$ and lowers the side's own risk-adjusted cost to $\widetilde C_i=\widetilde C_i^0-h_i(u_i)$. The reduction $h_i(u_i)$ is net of any change in the agent's direct cost. The \emph{realized cost gap} is
\begin{equation}
x=\widetilde C_H-\widetilde C_A=y-h_H(u_H)+h_A(u_A).
\label{eq:gap}
\end{equation}
By the allocation rule, the organization then assigns the task to the agent with the lower realized risk-adjusted cost: to the human agent if $x<0$ and to the AI agent if $x>0$. If $x=0$, both assignments minimize cost; for definiteness, we then assign the task to the human agent, so the AI agent is selected if and only if $x>0$. This convention matters only for statements about exact ties. In the baseline dynamics, it affects neither efforts nor the path of the gap.

Efforts are chosen before the assignment. As in HAT, the selection prospects of the human side are measured by the logit contest-success function of \citet{hirshleifer1989},
\begin{equation}
p(x)=\frac{e^{-\rho\widetilde C_H}}{e^{-\rho\widetilde C_H}+e^{-\rho\widetilde C_A}}=\frac1{1+e^{\rho x}},
\label{eq:csf}
\end{equation}
where $\rho>0$ is the sensitivity of the contest to cost differences. Those of the AI side are $1-p(x)$. If the stakes of the two sides are $B_H,B_A>0$, payoffs are
\begin{equation}
\Pi_H=B_H\,p(x)-\varphi_H(u_H),\qquad \Pi_A=B_A\,[1-p(x)]-\varphi_A(u_A).
\label{eq:payoffs}
\end{equation}

\paragraph{What the contest rewards.} The task that we follow is assigned as a whole, by a deterministic comparison of realized costs, whereas the rewards for effort change smoothly with the cost gap. The rewards are the stakes of the current decision makers, $B_H$ and $B_A$, not the total private or social value of the task, and $p(x)$ is the share of its stakes that the human side can expect. Two readings lead to~\eqref{eq:payoffs}. In the first, the two sides compete in the same period for many similar tasks, such as claims or customer requests, which suit the two agents to different degrees. A task with characteristic $\xi$ has the realized cost gap $x+\xi$ and goes to the cheaper agent, where $\xi$ follows a logistic distribution with mean zero and scale $1/\rho$ across tasks. The task that we follow is the reference task with $\xi=0$, whose gap is $x$. The human side wins the share $p(x)$ of all these tasks, and $\rho$ measures how similar they are. The dynamics below therefore also describe how this share changes over time.

In the second reading, $B_H$ and $B_A$ are prizes, such as bonuses or follow-up contracts, that depend on a noisy measure of relative performance, as in the rank-order tournaments of \citet{lazear1981}. HAT motivates $p(x)$ by a related random-utility argument \citep{mcfadden1974}, in which the organization assesses realized costs with independent type-I extreme-value errors of scale $1/\rho$ (Section~5.6 there). In every case, an agent is \emph{selected} if the task that we follow is assigned to it, and $p(x)$ does not describe a division of this task. The side that is behind keeps some incentive to adapt, which fades as the gap widens. As $\rho$ grows without bound, $p(x)$ approaches the deterministic assignment at every nonzero gap, while it stays at $\tfrac12$ at a tie.

If a side lowers its own cost slightly, its selection prospects rise at the rate $\rho\,q(x)$, where
\begin{equation}
q(x)=p(x)\,[1-p(x)]=\frac{1}{4\cosh^2(\rho x/2)}
\label{eq:closeness}
\end{equation}
is the \emph{closeness} of the contest. It is largest, at $q=\tfrac14$, when realized costs are tied, and falls to zero as either side pulls ahead. The marginal incentive to adapt is therefore strongest when realized costs are tied and fades as either side pulls ahead.

\begin{styledassumption}{Stage Game}{stage}
For $i\in\{H,A\}$, $h_i$ is continuous, nondecreasing and concave with $h_i(0)=0$, and $\varphi_i$ is continuous, strictly increasing and strictly convex with $\varphi_i(0)=0$. For every $y\in\R$ and every rival effort, each side's payoff is strictly quasiconcave in its own effort.
\end{styledassumption}

For the \emph{linear--quadratic specification} of HAT (Theorem~17 there), $h_i(u)=\kappa_iu$ and $\varphi_i(u)=\tfrac12c_iu^2$ with $\kappa_i,c_i>0$. The \emph{adaptation index} $\theta_i=B_i\kappa_i^2/c_i$ of side $i$ combines its stakes with the effectiveness and the cost of its adaptation. In this case we require
\begin{equation}
\rho^2\max\{\theta_H,\theta_A\}\le6\sqrt3,\qquad \bar u_i>\frac{\rho B_i\kappa_i}{4c_i}\quad(i=H,A).
\label{eq:lq}
\end{equation}
The first condition makes each payoff strictly concave in the side's own effort, even if it holds with equality, because $q(x)\,|1-2p(x)|\le1/(6\sqrt3)$ for every $x$, with equality at only two gaps. It therefore implies Assumption~\ref{ass:stage}. The second condition keeps the effort caps from binding. Lemma~\ref{lem:stage} then gives a unique pure-strategy equilibrium at every initial gap.

For $q\in[0,\tfrac14]$, let $\hat u_i(q)$ be the unique maximizer of $\rho B_iq\,h_i(u)-\varphi_i(u)$ over $U_i$, and let $r_i(q)=h_i(\hat u_i(q))$ be the resulting cost reduction. Define
\begin{equation}
n(q)=r_H(q)-r_A(q),\qquad N(x)=n(q(x)),\qquad \gd=N(0)=n(\tfrac14),\qquad G(x)=x+N(x).
\label{eq:N}
\end{equation}
We call $N(x)$ the \emph{net adaptation} of the human side. It is the amount by which the two sides' efforts together lower the cost gap in a period that ends at realized gap $x$.

The following lemma describes the equilibrium of the stage game. HAT establishes existence of a pure-strategy equilibrium under own-effort quasiconcavity and assigns the task to the agent with the lower realized risk-adjusted cost (Theorem~16 there). It also establishes uniqueness and the threshold under stated curvature conditions (Corollary~8 and Theorem~17 there). We state these results under Assumption~\ref{ass:stage}, together with the properties of $G$ and $N$ that we need, and prove them in Appendix~\ref{app:proofs}.

\begin{styledlemma}{Stage Equilibrium}{stage}
Let Assumption~\ref{ass:stage} hold. For every initial gap $y$, the effort game has exactly one pure-strategy Nash equilibrium. Its realized gap is the unique solution $x$ of $G(x)=y$, and its efforts are $\hat u_H(q(x))$ and $\hat u_A(q(x))$. The function $G$ is continuous, strictly increasing and onto $\R$. The functions $r_H$ and $r_A$ are continuous and nondecreasing with $r_i(0)=0$; $N$ is continuous, even and bounded, and $N(x)\to0$ as $|x|\to\infty$. In the linear--quadratic case, $r_i(q)=\rho\theta_iq$ and
\begin{equation}
N(x)=\gd\sech^2(\rho x/2),\qquad \gd=\frac\rho4\,(\theta_H-\theta_A).
\label{eq:Nlq}
\end{equation}
\end{styledlemma}

\noindent
\textbf{Interpretation.} Since $G(0)=\gd$, the AI agent is selected exactly when $y>\gd$. The value $\gd$ is therefore the equilibrium substitution threshold of HAT (Corollary~8 and Theorem~17 there). We call it the \emph{one-period threshold}, because it governs the assignment within a single period. If neither side could adapt, the threshold would be zero. If $0<y<\gd$, the AI agent is cheaper at the start of the period, but the human agent is selected, because the human side adapts more. Two features of the lemma drive the dynamics below. Adaptation incentives depend on the realized gap only through the closeness of the contest, and they vanish when either side is far ahead.

\subsection{Accumulating Adaptation and AI Progress}
\label{sec:accumulation}

\begin{figure}[htbp!]
\centering
\includegraphics[width=\textwidth]{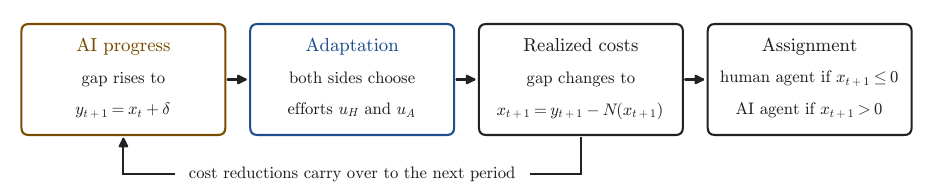}
\caption{Timing of period $t+1$. Here $x_t$ is the realized cost gap of period $t$, $\delta$ is AI progress and $N$ is the net adaptation of the human side.}
\label{fig:timing}
\end{figure}

HAT studies the stage game once. We let it repeat while costs evolve. Adaptation gains accumulate, and AI progress lowers the cost of the AI agent from outside the contest, for example through cheaper training, more deployments of the same model, lower operating costs or lower risk. Figure~\ref{fig:timing} shows the sequence of events.

\begin{styledassumption}{Dynamics}{dynamics}
\begin{enumerate}[label=(\roman*)]
\item \emph{Persistence.} Cost reductions achieved in a period carry over to all later periods.
\item \emph{AI progress.} Between consecutive periods, the AI agent's risk-adjusted cost falls by $\delta\ge0$ relative to the human agent's, for reasons unrelated to the two sides' efforts.
\item \emph{Continued adaptation.} Both sides choose efforts in every period, whether or not they were selected in the previous one.
\item \emph{Period-by-period choice.} The efforts in each period form the equilibrium of that period's stage game.
\item \emph{Constant environment.} The primitives of the stage game are the same in every period.
\end{enumerate}
\end{styledassumption}

Let $x_t$ be the realized gap in period $t$. The initial gap in period $t+1$ is $y_{t+1}=x_t+\delta$, so by Lemma~\ref{lem:stage} the realized gap follows
\begin{equation}
x_{t+1}+N(x_{t+1})=x_t+\delta,\qquad t=0,1,2,\dots,
\label{eq:law}
\end{equation}
from a given $x_0$. The change in the gap, $x_{t+1}-x_t=\delta-N(x_{t+1})$, is AI progress minus the net adaptation of the human side. Since $G$ is strictly increasing, \eqref{eq:law} determines $x_{t+1}$ uniquely.

A human agent who holds the task, $x_t\le0$, is an \emph{incumbent}, and one who does not, $x_t>0$, is \emph{displaced}. We say that the human role is \emph{sustained} if the human agent is selected in all but finitely many periods, and that substitution is \emph{permanent} if the AI agent is selected in all but finitely many periods. The \emph{critical rate} is the highest $\delta\ge0$ at which the human role can be sustained from some $x_0$, if there is such a rate. These terms refer to the assignment of the modeled task. Permanent substitution implies neither permanent unemployment nor the end of an occupation, and a displaced worker may be assigned to other tasks.

\subsection{Interpretation of the Assumptions}
\label{sec:reading}

\paragraph{Short-lived decision makers.} Assumption~\ref{ass:dynamics}(iv) describes a sequence of decision makers whose horizon is one period, such as managers with annual budgets, successive procurement rounds or teams that change from project to project. Each of them inherits the costs that earlier decisions have left behind but does not take into account that a cost reduction also helps its successors. The assumption makes every period the game that HAT analyzes, so what is new comes from the accumulation of gains and from outside progress, not from a different game. It is not the reason why a critical rate exists. In the constant-gap equilibria between patient sides that we study, the highest sustainable rate is larger under the stated conditions, but still finite (Section~\ref{sec:foresight}).

\paragraph{Continued adaptation.} Assumption~\ref{ass:dynamics}(iii) requires that a side that has lost the task remains eligible for the rewards of the current contest and keeps choosing its effort accordingly. This is plausible for the provider of an AI agent and less so for displaced workers. Section~\ref{sec:withdrawal} drops it for the human side.

\paragraph{Levels or logarithms.} HAT compares risk-adjusted costs in levels. Costs cannot fall by a constant amount forever, so sustained progress is more natural in proportional terms. The model can also be read in \emph{logarithms}, with $x=\ln(\widetilde C_H/\widetilde C_A)$ and with adaptation gains and AI progress measured as reductions in log costs. A reduction of $a$ in log cost lowers the cost itself by the proportion $1-e^{-a}$, so costs stay positive however large the accumulated reductions are. The cost ranking, the allocation rule and the dynamic equations stay the same, but their economic content changes. AI progress lowers the AI agent's cost relative to the human agent's by the same proportion in every period, about $10\%$ if $\delta=0.1$, effort buys proportional cost reductions, and the contest-success function~\eqref{eq:csf} becomes $p=\widetilde C_H^{-\rho}/(\widetilde C_H^{-\rho}+\widetilde C_A^{-\rho})$, the ratio form of \citet{tullock1980} with exponent $\rho$. Section~\ref{sec:limits} studies limits to accumulation.

\paragraph{Running example.} We illustrate the results with the example that HAT uses for its Theorem~17: $\rho=1$, $B_H=8$, $B_A=2$, $\kappa_i=c_i=1$, $\bar u_H=3$ and $\bar u_A=1$. Then $\theta_H=8$, $\theta_A=2$, $\gd=1.5$, and~\eqref{eq:lq} holds. At the initial gap $y=0.5$, the AI agent is cheaper at the start, but the human agent is selected: equilibrium efforts are $u_H\approx1.72$ and $u_A\approx0.43$, and the realized gap is $x\approx-0.79$.

\section{Dynamics of Human--AI Substitution}
\label{sec:dynamics}

This section derives the dynamics of human--AI substitution. Section~\ref{sec:progress} studies sustained AI progress and contains the main results. Section~\ref{sec:limits} studies limits to the accumulation of adaptation gains, Section~\ref{sec:shocks} adds recurring shocks, and Section~\ref{sec:foresight} covers gradual adjustment and patient decision makers. Assumptions~\ref{ass:stage} and~\ref{ass:dynamics} hold throughout unless a result states otherwise.

\subsection{Sustained AI Progress}
\label{sec:progress}

\subsubsection{Retention, Recovery and the Critical Rate}

When does an incumbent human agent keep the task, and when does a displaced one win it back? The answer depends on net adaptation between the current gap and a tie: on its maximum in the first case and on its minimum in the second.

\begin{styledtheorem}{Retention and Recovery}{retention}
Let Assumptions~\ref{ass:stage} and~\ref{ass:dynamics} hold. From every $x_0$, either the human role is sustained or substitution is permanent.
\begin{enumerate}[label=(\roman*)]
\item If $x_0\le0$, the human role is sustained if and only if $\delta\le\max_{x_0\le z\le0}N(z)$. In that case, the human agent is selected in every period.
\item If $x_0>0$, the human role is sustained if and only if $\delta<\min_{0\le z\le x_0}N(z)$. Otherwise, the AI agent is selected in every period.
\item The human role is sustained from every $x_0\le0$ if and only if $\delta\le\gd$. Substitution is permanent from every $x_0>0$ if and only if $\delta\ge\gd$.
\item Suppose that $\bar g=\max_xN(x)>0$. If $\delta\le\bar g$, the human role is sustained from some $x_0$. If $\delta>\bar g$, substitution is permanent from every $x_0$. The critical rate is therefore $\bar g$. It satisfies $\bar g\ge\gd$, with equality if and only if $N$ attains its maximum at a tie.
\end{enumerate}
\end{styledtheorem}

\noindent
\textbf{Interpretation.} Part~(iii) gives the one-period threshold a second meaning. In HAT, $\gd$ is the largest initial cost disadvantage that human adaptation can eliminate within a single period, taking the AI side's own adaptation into account. Here, it is also a speed limit: the highest rate of AI progress at which every incumbent keeps the task, and the lowest at which no displaced human agent recovers. An incumbent begins the next period at most $\delta$ behind, and a displaced human agent begins it more than $\delta$ behind. If $\delta\le\gd$, the incumbent wins the next contest, and by the same argument every later one. If $\delta\ge\gd$, the displaced human agent loses the next contest and every later one. This argument uses only two facts: the human agent is selected up to the same threshold of the initial gap in every period, and each period starts from the last realized gap plus $\delta$. Part~(iii) therefore holds for every stage game with these two properties, whatever the form of the contest. Parts~(i) and~(ii) also need that $G$ is continuous, strictly increasing and onto $\R$. If $\gd<0$, no rate of AI progress is slow enough to protect every incumbent, and no displaced human agent recovers.

\begin{figure}[htbp!]
\centering
\includegraphics[width=\textwidth]{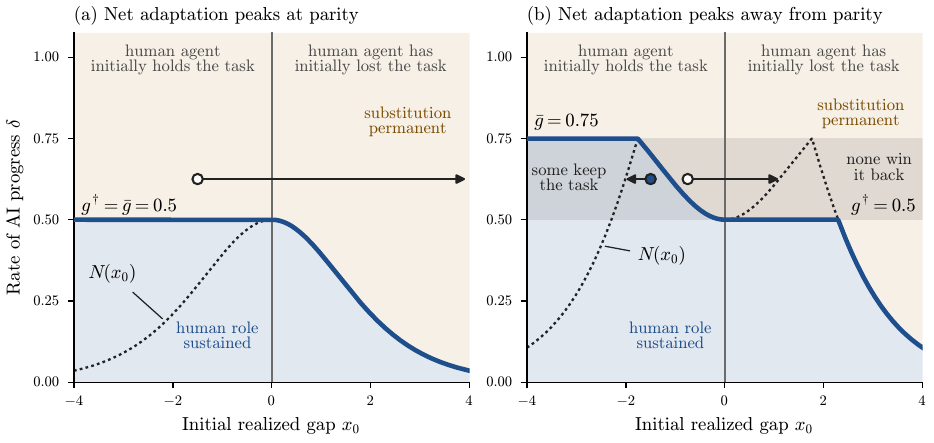}
\caption{Who holds the task in the long run, by initial realized gap $x_0$ and rate of AI progress $\delta$, for two tasks that every single contest assigns identically, since $\gd=0.5$ for both. The human role is sustained below the solid line, and substitution is permanent above it. The line is $\max_{x_0\le z\le0}N(z)$ for $x_0\le0$, where the human role is also sustained on it, and $\min_{0\le z\le x_0}N(z)$ for $x_0>0$, where substitution is also permanent on it. Net adaptation $N$ is dotted where it differs from the line. (a)~Running example with stakes $B_H=4$ instead of $8$. (b)~Running example with the human side's effort capped at $\bar u_H=1$; in the gray band, $\gd<\delta\le\bar g$, some incumbents keep the task and no displaced human agent recovers. At $\delta=0.625$, the human agent loses the task for good from $x_0=-1.5$ in~(a) and from $x_0=-0.75$ in~(b) (open circles) but keeps it from $x_0=-1.5$ in~(b) (filled circle). Arrows point toward the long-run gap, which is infinite in~(a).}
\label{fig:outcomes}
\end{figure}

Parts~(i) and~(ii) complete the picture and show that retention is easier than recovery. An incumbent keeps the task if net adaptation offsets AI progress at a single gap between its position and a tie, because the gap cannot move past that point. A displaced human agent recovers only if net adaptation exceeds AI progress at every gap between a tie and its position. In Figure~\ref{fig:outcomes}a, the rate that a human agent can withstand is thus the same for every incumbent but falls with the gap after a loss.

By part~(iv), if $\bar g>0$, rates of AI progress fall into three ranges. Up to $\gd$, every incumbent keeps the task. Between $\gd$ and $\bar g$, only incumbents with a sufficient lead do, and every loss is final. The same technology, incentives and rate of AI progress then sustain some human roles and end others, depending only on the initial gap. Beyond $\bar g$, substitution is permanent from every starting point. Figure~\ref{fig:outcomes} illustrates the theorem for two tasks with the same one-period threshold. The middle range is empty in panel~(a) but not in panel~(b). The next result shows when each case arises.

\begin{styledproposition}{When the Two Rates Coincide}{coincide}
Let Assumption~\ref{ass:stage} hold with $\gd>0$.
\begin{enumerate}[label=(\roman*)]
\item If $n$ has a negative left derivative at $q=\tfrac14$, then $\bar g>\gd$.
\item Suppose that $h_i(u)=\kappa_iu$ and $\varphi_i(u)=c_iu^{1+1/\gamma_i}/(1+1/\gamma_i)$ with $\kappa_i,c_i,\gamma_i>0$. Let $\bar r_i=\kappa_i\,[\rho B_i\kappa_i/(4c_i)]^{\gamma_i}$, and let $\bar u_i\ge\bar r_i/\kappa_i$, so that the effort caps do not bind. Then $r_i(q)=\bar r_i\,(4q)^{\gamma_i}$ and $\gd=\bar r_H-\bar r_A$. The two rates coincide if and only if $\gamma_H\bar r_H\ge\gamma_A\bar r_A$, which holds whenever $\gamma_H\ge\gamma_A$. Otherwise,
\[
\bar g=\bar r_H\Big(1-\frac{\gamma_H}{\gamma_A}\Big)\Big(\frac{\gamma_H\bar r_H}{\gamma_A\bar r_A}\Big)^{\gamma_H/(\gamma_A-\gamma_H)}>\gd .
\]
These functions satisfy Assumption~\ref{ass:stage} if $\rho\,\gamma_i\bar r_i<\sqrt{1+2\gamma_i}\,\big(1+\tfrac1{2\gamma_i}\big)^{\gamma_i}$ for $i=H,A$.
\end{enumerate}
\end{styledproposition}

\noindent
\textbf{Interpretation.} Each side's incentives are strongest at a tie, but the human side's lead in adaptation need not be largest there. By part~(i), it is larger away from a tie if a slight weakening of incentives at a tie lowers the AI side's cost reduction by more than the human side's. In part~(ii), $\gamma_i$ is the elasticity of side $i$'s cost reduction with respect to its incentives, for example with respect to its stakes $B_i$. The two rates coincide whenever human adaptation is at least as elastic as AI adaptation, and hence in the linear--quadratic case, where both elasticities equal one. If AI adaptation is more elastic, they can differ. With $\rho=1$, $\bar r_H=2$, $\gamma_H=\tfrac12$, $\bar r_A=\tfrac32$ and $\gamma_A=1$, for example, $\gd=\tfrac12$ and $\bar g=\tfrac23$.

The two rates also differ if the human side's effort reaches its limit in close contests and the AI side's does not. Take the running example with $\bar u_H=1$ instead of $3$ (Figure~\ref{fig:outcomes}b). This violates the second condition in~\eqref{eq:lq}, so the cap binds in close contests and~\eqref{eq:Nlq} does not apply, but Theorem~\ref{thm:retention} does, because Assumption~\ref{ass:stage} still holds. Now $N(x)=\min\{8q(x),1\}-2q(x)$, so $\gd=0.5$ and $\bar g=0.75$, and net adaptation is largest at gaps of about $\pm1.76$. At $\delta=0.625$, an incumbent keeps the task if and only if its lead is at least $\ln3\approx1.10$. From $x_0=-1.5$, the gap approaches about $-2.01$. From $x_0=-0.75$, it becomes positive in period $8$ and approaches $\ln3$. The task is then lost for good.

A single contest assigns the task to the human agent if and only if $y\le\gd$. Two tasks with the same threshold are therefore assigned identically at every initial gap. Theorem~\ref{thm:retention}(iii) states what this one-period rule reveals about the long run: every incumbent is safe if $\delta\le\gd$, and every loss is final if $\delta\ge\gd$. The next result states what it does not reveal.

\begin{styledcorollary}{Limits of the One-Period Rule}{rule}
For every $g>0$ and every $\delta>0$ with $\delta\ne g$, there are two stage games that satisfy Assumption~\ref{ass:stage}, have the same one-period threshold $\gd=g$ and, under Assumption~\ref{ass:dynamics}, differ in the long-run allocation: the human role is sustained in one, and substitution is permanent in the other. This difference can be obtained both from a common realized starting gap $x_0$ and from a common initial cost gap $y_0$. For the common realized gap, if $\delta>g$ it can be chosen with $x_0<0$, and if $\delta<g$ with $x_0>0$.
\end{styledcorollary}

\noindent
\textbf{Interpretation.} Static assignment thus does not in general show which incumbents withstand progress above the threshold or which displaced humans recover from progress below it. Both depend on how investment responds to incentives away from parity. Since both tasks start from the same $x_0$, their next contest has the same initial gap, $x_0+\delta$, and assigns them identically. In Figure~\ref{fig:outcomes}, the human side's effort is capped in panel~(b). In panel~(a), the cap does not bind, but the human side's stakes are half as large, $B_H=4$, so $N(x)=2q(x)$ and $\gd=\bar g=0.5$. At $\delta=0.625$ and $x_0=-1.5$, the human agent keeps the task in panel~(b) but loses it for good in period~$9$ in panel~(a). At this gap, the capped human side still invests as much as at parity, but the one with lower stakes about $40\%$ less. Hence $N(x_0)$ is about $0.70$ in panel~(b), above AI progress, but only $0.30$ in panel~(a), below it, so the gaps move in opposite directions. Recovery differs too. At $\delta=0.45$ and $x_0=1$, the human agent regains the task in period~$14$ in panel~(b) but never in panel~(a).

\subsubsection{Long-Run Allocation}

Theorem~\ref{thm:retention} shows who holds the task in the long run. The path of the gap depends on the shape of net adaptation. We now assume that the human side's lead in adaptation is larger the closer the contest.

\begin{styledassumption}{Human Adaptation Advantage}{advantage}
The function $n$ is strictly increasing on $[0,\tfrac14]$.
\end{styledassumption}

Since $n(0)=0$, the assumption implies $\gd>0$, and since net adaptation is then largest at a tie, the critical rate is $\bar g=\gd$. In the linear--quadratic case, the assumption is equivalent to $\theta_H>\theta_A$. We study this case in the rest of this section. If instead $n\le0$, as in the linear--quadratic case with $\theta_H\le\theta_A$, the gap rises by at least $\delta$ in every period, and substitution is permanent for every $\delta>0$ and every $x_0$.

Under Assumption~\ref{ass:advantage}, $N$ falls from $\gd$ to $0$ as $|x|$ grows. For $0<\delta<\gd$, let $\xh(\delta)>0$ be the unique positive solution of $N(x)=\delta$.

\begin{styledtheorem}{Long-Run Allocation}{longrun}
Let Assumptions~\ref{ass:stage}--\ref{ass:advantage} hold. Every path of~\eqref{eq:law} is monotone, so the selected agent changes at most once.
\begin{enumerate}[label=(\roman*)]
\item If $\delta>\gd$, then $x_t\to\infty$ and substitution is permanent, from every $x_0$.
\item If $\delta=\gd$, the only steady state is $x=0$. If $x_0=0$, the gap stays at $0$; if $x_0<0$, it rises toward $0$ without reaching it. In both cases, the human agent is selected in every period. If $x_0>0$, $x_t\to\infty$ and substitution is permanent.
\item If $0<\delta<\gd$, the steady states are $-\xh(\delta)$ and $\xh(\delta)$. If $x_0<\xh(\delta)$, $x_t\to-\xh(\delta)$ and the human role is sustained. If $x_0=\xh(\delta)$, the gap stays at $\xh(\delta)$; if $x_0>\xh(\delta)$, $x_t\to\infty$. In both of these cases, the AI agent is selected in every period.
\item If $\delta=0$, then $x_t\to-\infty$ and the human role is sustained, from every $x_0$.
\end{enumerate}
In the linear--quadratic case,
\begin{equation}
\xh(\delta)=\frac2\rho\arcosh\sqrt{\frac{\gd}{\delta}},
\label{eq:xhat}
\end{equation}
and the two steady states merge at $\delta=\gd$ in a nondegenerate saddle-node (fold) bifurcation.
\end{styledtheorem}

\begin{figure}[htbp!]
\centering
\includegraphics[width=\textwidth]{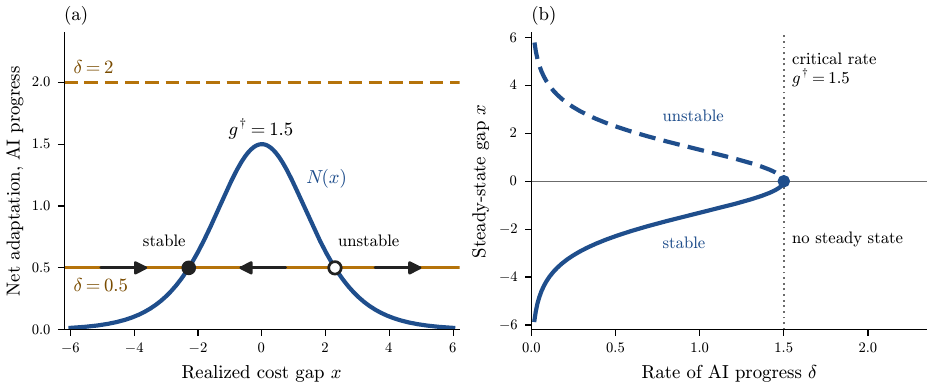}
\caption{Net human adaptation can offset AI progress only up to the rate $\gd$. (a)~Net adaptation $N(x)$ by realized cost gap $x$, with two rates of AI progress; arrows show the direction of change when $\delta=0.5$. (b)~Steady-state gaps by rate of progress; the solid branch is stable and the dashed branch unstable. Running example: $\rho=1$, $\theta_H=8$, $\theta_A=2$, $\gd=1.5$.}
\label{fig:steady}
\end{figure}

\noindent
\textbf{Interpretation.} Whether the human role survives progress below the critical rate depends on history. The steady state $-\xh$ is stable. There the human agent is cheaper by $\xh$, the contest is just close enough for net human adaptation to match AI progress, and the ranking persists although both agents' costs keep falling. The steady state $\xh$ is unstable and acts as a tipping point. Beyond it the human side is so far behind that its net adaptation falls short of AI progress. The gap then widens, and incentives weaken further. Figure~\ref{fig:steady} shows both. If the two sides compete for many similar tasks (Section~\ref{sec:stage}), the human share $p(x_t)$ of these tasks settles at a constant level above one half in the stable steady state, about $91\%$ in the running example with $\delta=0.5$, and it falls to zero if the gap diverges. Pairs of a stable and an unstable steady state that merge in this way also arise in models of technology gaps \citep{verspagen1991} and of evolution \citep{osmond2017,klausmeier2020}; see Section~\ref{sec:related}.

Theorem~\ref{thm:longrun}(iii) also shows that an assignment to the AI agent need not last. If $0<x_0<\xh$, the AI agent is selected first, but the human side regains the task and keeps it. This differs from the irreversibility of automation in HAT (Corollary~6 there). In that result, the task does not return to the human agent once an AI agent is strictly cheaper, because AI costs never rise, human costs stay fixed and switching is costless. Here, the human side keeps lowering its own cost, so the task can return.

\subsubsection{What Sustains or Restores a Human Role}

Two quantities protect an incumbent, the critical rate and the tipping point. The next result shows, in the linear--quadratic case, what moves them and what it takes to keep the task or to win it back.

\begin{styledproposition}{Comparative Statics}{statics}
Consider the linear--quadratic case with $\theta_H>\theta_A$.
\begin{enumerate}[label=(\roman*)]
\item For $0<\delta<\gd$, $\xh(\delta)$ is strictly increasing in $\theta_H$ and strictly decreasing in $\theta_A$ and in $\delta$.
\item Fix $\theta_H$, $\theta_A$, $\delta>0$ and the effort technologies, let $z^*\approx0.772$ be the positive solution of $z\tanh z=\tfrac12$, and let $\rho^*=4\delta\cosh^2z^*/(\theta_H-\theta_A)$, the sensitivity at which $\gd=\delta\cosh^2z^*\approx1.72\,\delta$. On the values $\rho>4\delta/(\theta_H-\theta_A)$ that satisfy~\eqref{eq:lq}, $\xh(\delta)$ increases in $\rho$ up to $\rho^*$ and decreases beyond it. If $\rho^*$ exceeds all these values, $\xh(\delta)$ increases in $\rho$ on the whole admissible range.
\item The human role can be sustained from some $x_0$ if and only if $\theta_H\ge\theta_A+4\delta/\rho$, that is,
\[
B_H\ \ge\ \frac{c_H}{\kappa_H^2}\Big(\theta_A+\frac{4\delta}{\rho}\Big).
\]
If the effort caps are large enough not to bind, this is compatible with the curvature condition in~\eqref{eq:lq} if and only if $\rho^2\theta_A+4\rho\delta\le6\sqrt3$. In particular, it is not if $\rho\delta\ge3\sqrt3/2\approx2.6$.
\item Let $\delta>0$. From a given $x_0\le0$, the human role is sustained if and only if $\theta_H\ge\theta_A+4\delta/\rho$. From a given $x_0>0$, it is sustained if and only if $\theta_H>\theta_A+(4\delta/\rho)\cosh^2(\rho x_0/2)$.
\end{enumerate}
\end{styledproposition}

\noindent
\textbf{Interpretation.} Part~(i) says that stronger human adaptation incentives do two things at once: they raise the human agent's long-run cost advantage and they move the tipping point further away. Part~(ii) concerns the sensitivity of the effort-stage contest to differences in realized costs. A more sensitive contest strengthens adaptation when costs are close, but it also makes incentives fade faster as one side falls behind. The tipping point is therefore farthest away at an intermediate sensitivity, provided that this sensitivity is admissible. In the running example with $\delta=0.5$ it is: the maximum is at $\rho^*\approx0.57$, whereas~\eqref{eq:lq} allows values up to $1.14$. \citet{wang2010} finds a related optimum for the accuracy of a contest between sufficiently unequal contestants. Part~(iii) turns the critical rate into a minimum incentive. The stakes of the human side must cover the AI side's own adaptation, through $\theta_A$, and AI progress, through $4\delta/\rho$. The requirement is proportional to $c_H/\kappa_H^2$, so a one-percent improvement in the effectiveness of training lowers it about twice as much as a one-percent reduction in the cost of training. There is also a limit to what incentives can do. If AI progress per period is large relative to $1/\rho$, no stakes $B_H$ sustain the human role within the range in which a pure-strategy equilibrium exists at every gap.

Part~(iv) separates the incentives that sustain a human role from those that restore it. For an incumbent, the requirement does not depend on the size of its lead. For a displaced human agent, it grows exponentially with the gap. In the running example with $\delta=0.5$, an adaptation index of $4$ sustains every incumbent, whereas recovery takes more than $4.54$ from a gap of $1$ and more than $6.76$ from a gap of $2$. An index of $6$ would thus restore the task in the first case but not in the second.

\subsubsection{How Long the Transition Takes}

The results so far say who holds the task in the long run, but not how long the transition takes.

\begin{styledproposition}{Timing}{timing}
Let Assumptions~\ref{ass:stage}--\ref{ass:advantage} hold.
\begin{enumerate}[label=(\roman*)]
\item Let $\delta>\gd$ and $x_0<0$. The first period $T$ in which the AI agent is selected satisfies
\[
\frac{|x_0|}{\delta}<T\le\frac{|x_0|}{\delta-\gd}+1.
\]
\item In the linear--quadratic case, for every fixed $x_0<0$,
\[
\lim_{\delta\downarrow\gd}\ \sqrt{\delta-\gd}\;T=\frac{\pi}{\rho\sqrt{\gd}}.
\]
\item Let $0\le\delta<\gd$ and $0<x_0<\xh(\delta)$, with $\xh(0)=\infty$. The first period $T'$ in which the human agent is selected satisfies
\[
T'\le1+\int_0^{x_0}\frac{dx}{N(x)-\delta}.
\]
In the linear--quadratic case with $\delta=0$, the bound equals $1+x_0/(2\gd)+\sinh(\rho x_0)/(2\rho\gd)$.
\end{enumerate}
\end{styledproposition}

\noindent
\textbf{Interpretation.} By part~(ii), the date of substitution is delayed without bound as progress approaches the critical rate from above, because the gap lingers near a tie, where net human adaptation almost offsets progress. This inverse-square-root law is typical of the bottleneck near a fold bifurcation \citep{pomeau1980,strogatz2024}. In the running example, suppose the gap starts at $-2.29$, the stable steady state for $\delta=0.5$, and progress speeds up permanently. The AI agent is first selected after $4$ periods if $\delta=2$, after $9$ if $\delta=1.6$ and after $28$ if $\delta=1.51$, although all three rates imply permanent substitution (Figure~\ref{fig:paths}a). A long spell in which human and AI costs stay close is therefore not evidence that the human role is secure. Part~(iii) describes recovery from a loss when progress is slow enough. The time needed can grow exponentially in the initial disadvantage, because a side that is far behind has little incentive to adapt.

\subsubsection{One-Time and Gradual Improvements}

Suppose that the gap is at the stable steady state $-\xh$ and that a one-time shock $e$, such as a jump in AI capability, is added to the initial gap of a single period. The shock occurs once and is not reversed. Later periods inherit its effect on the gap and add only the usual progress $\delta$.

\begin{styledproposition}{One-Time Shocks}{shock}
Let Assumptions~\ref{ass:stage}--\ref{ass:advantage} hold with $0<\delta<\gd$, and let $x_0=-\xh$ and $G(x_1)=x_0+\delta+e$, with~\eqref{eq:law} for $t\ge1$. Then $\xh+\gd-\delta<2\xh$, and:
\begin{enumerate}[label=(\roman*)]
\item if $e\le\xh+\gd-\delta$, the AI agent is never selected;
\item if $\xh+\gd-\delta<e<2\xh$, the AI agent is selected for finitely many periods, after which the human role is sustained;
\item if $e\ge2\xh$, the AI agent is selected in every later period;
\item if a total of $e>0$ is instead added in equal parts over $m\ge e/(\gd-\delta)$ consecutive periods, the AI agent is never selected.
\end{enumerate}
In the linear--quadratic case, $2\xh=(4/\rho)\arcosh\sqrt{\gd/\delta}$.
\end{styledproposition}

\begin{figure}[htbp!]
\centering
\includegraphics[width=\textwidth]{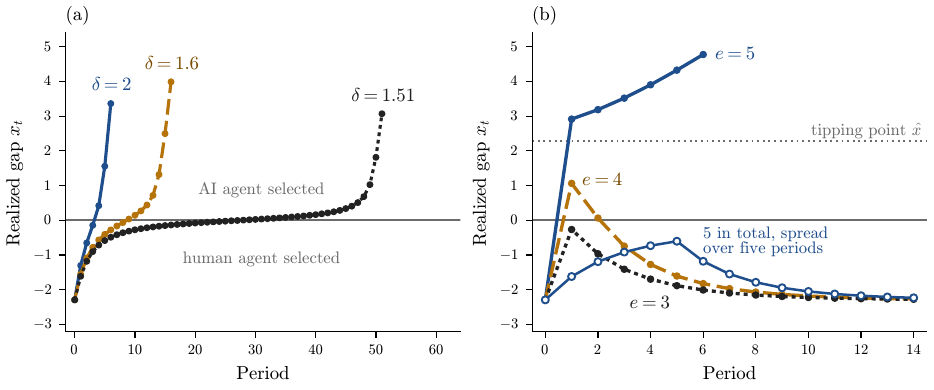}
\caption{Progress just above the critical rate looks stable for a long time, and one large improvement can end the human role for good although the same improvement in steps does not. (a)~Realized gap after a permanent change in the rate of progress in period~1, starting from the stable steady state for $\delta=0.5$. (b)~Realized gap after a one-time shock $e$ in period~1 and, with open markers, after a total of $5$ spread evenly over periods~1 to~5, with $\delta=0.5$. The AI agent is selected when the gap is positive. Parameters as in Figure~\ref{fig:steady}.}
\label{fig:paths}
\end{figure}

\noindent
\textbf{Interpretation.} One large improvement in AI can therefore end the human role for good, but only if it carries the gap to the tipping point or beyond. After a smaller one, adaptation brings the gap back to $-\xh$. Large shocks also have lasting effects in models of hysteresis in trade \citep{baldwin1989}, although the shock itself is reversed there. In the running example with $\delta=0.5$, the human agent keeps the task after shocks up to $3.29$, loses it temporarily after shocks between $3.29$ and $4.58$, and loses it for good after larger ones (Figure~\ref{fig:paths}b). By part~(iv), an improvement of any size leaves the human role intact if it arrives slowly enough. An improvement of $5$ is decisive if it arrives at once, but it never displaces the human agent if it is spread evenly over five periods. This path dependence needs no cost of switching between agents. It arises because a larger gap weakens the incentives that would close it.

\subsubsection{How Fast Costs Fall under Contested and Settled Allocation}

The long-run allocation also affects how fast costs fall. Let $\hat q$ be the closeness of the contest at the steady states, that is, $n(\hat q)=\delta$.

\begin{styledproposition}{Cost Reduction}{growth}
Let Assumptions~\ref{ass:stage}--\ref{ass:advantage} hold with $0<\delta<\gd$, and suppose that the exogenous progress $\delta$ is entirely a fall in the AI agent's cost. On every path that converges to a steady state, the risk-adjusted cost of the selected agent falls by $\delta+r_A(\hat q)$ per period in the long run. On every path with $x_t\to\infty$, it falls by $\delta$ per period in the long run. In the linear--quadratic case, the two rates are $\delta\,\theta_H/(\theta_H-\theta_A)$ and $\delta$.
\end{styledproposition}

\noindent
\textbf{Interpretation.} By Theorem~\ref{thm:longrun}(iii), these are the only two cases. At either steady state, the closeness of the contest is constant, and net human adaptation offsets AI progress in every period. If $r_A(\hat q)>0$, as in the linear--quadratic case, both sides keep lowering their costs although the assignment does not change, and the cost of the selected agent falls faster than AI progress alone would lower it. As the gap diverges, the incentives of both sides to adapt vanish, and cost falls only at the exogenous rate. The difference, $r_A(\hat q)$ per period, is the adaptation of the AI side that human competition induces. In the running example with $\delta=0.5$, the selected agent's cost falls by $0.67$ per period at either steady state and, in the limit, by $0.5$ per period when the gap diverges. What speeds up cost reduction is thus sustained competition rather than human assignment as such: at the unstable steady state $\xh$, the AI agent always holds the task, but the human side still puts the AI side under pressure to adapt. Close rivalry also spurs innovation in \citet{aghion2001}, and \citet{lewis2002} study how a buyer can manage competition between suppliers that learn by doing.

If $r_A(\hat q)>0$ and costs are measured in levels without a lower bound, the difference between the two cost paths grows linearly: for large $t$, the selected agent's cost in period $t$ is lower by about $r_A(\hat q)\,t$ on a path that converges to a steady state than on a path with $x_t\to\infty$. Without discounting, the cumulative saving grows with the square of time and eventually exceeds any additional adaptation expenditure that is bounded per period. This need not hold if costs are bounded below or measured in logarithms, because the total saving can then be finite. Section~\ref{sec:discussion} returns to this comparison.

\subsection{Limits to Accumulation}
\label{sec:limits}

\subsubsection{Depreciation of Adaptation Gains}

Skills and process improvements can become obsolete. Suppose that a fraction $d\in(0,1]$ of the accumulated net adaptation is lost between periods. Let $b_0$ be the initial gap in period $0$ and $S_t$ the stock of net adaptation at the end of period $t$, with $S_{-1}=0$. Then
\begin{equation}
S_t=(1-d)\,S_{t-1}+N(x_t),\qquad x_t=b_0+\delta t-S_t,
\label{eq:depreciation}
\end{equation}
which gives $x_{t+1}+N(x_{t+1})=x_t+\delta+d\,S_t$. Depreciation acts like additional AI progress that grows with the stock of past adaptation.

\begin{styledproposition}{Depreciation}{depreciation}
Let Assumptions~\ref{ass:stage}--\ref{ass:advantage} hold with Assumption~\ref{ass:dynamics}(i) replaced by~\eqref{eq:depreciation}, and let $\delta>0$.
\begin{enumerate}[label=(\roman*)]
\item The AI agent is selected in every period $t>(\gd/d-b_0)/\delta$. Substitution is therefore permanent for every $d>0$.
\item If $\delta<\gd$ and $b_0<\gd$, the first period $T_d$ in which the AI agent is selected satisfies
\[
\lim_{d\to0}\,d\,T_d=\frac{\gd}{\delta}-1.
\]
\end{enumerate}
\end{styledproposition}

\noindent
\textbf{Interpretation.} A permanently sustained human role is thus a limiting case. Against progress that never ends, any depreciation of adaptation gains, however slow, makes substitution permanent in the end. If $\delta<\gd$ and the human agent is strictly cheaper after the first round of adaptation, that is, if $b_0<\gd$, slow depreciation nevertheless buys time in inverse proportion to $d$, and more of it the further progress is below the critical rate. In the running example with $\delta=0.5$ and $b_0=0.5$, the AI agent is first selected in period $23$ if $d=10\%$, in period $45$ if $d=5\%$, in period $106$ if $d=2\%$ and in period $208$ if $d=1\%$. Learning and forgetting also interact in the dynamic oligopoly of \citet{besanko2010}, where no outside progress favors one side.

\subsubsection{Bounded Capacity for Cost Reduction}

Skills and work processes can be improved only so far, and AI progress may come to an end. The following result covers both limits.

\begin{styledproposition}{Bounded Capacity}{capacity}
Let Assumption~\ref{ass:dynamics}(i)--(ii) hold, let the cost reductions of both sides be nonnegative, and let $y_0$ be the initial gap in period~$0$.
\begin{enumerate}[label=(\roman*)]
\item If the human side's total cost reduction over all periods cannot exceed $\bar R<\infty$ and $\delta>0$, the AI agent is selected in every period $t>(\bar R-y_0)/\delta$, whatever efforts the two sides choose.
\item In the linear--quadratic case under Assumptions~\ref{ass:stage}--\ref{ass:advantage} with $0<\delta<\gd$, suppose that the gap is at the stable steady state $-\xh(\delta)$. The human side then lowers its cost by $\delta\,\theta_H/(\theta_H-\theta_A)$ per period, so a remaining capacity $R$ lasts for $\lfloor R\,(\theta_H-\theta_A)/(\delta\,\theta_H)\rfloor$ complete periods.
\item Under Assumptions~\ref{ass:stage}--\ref{ass:advantage}, with no limit on accumulation, if exogenous AI progress ends after finitely many periods, the human role is sustained from every $x_0$.
\item If exogenous AI progress ends when the realized gap is $x>0$ and the human side can lower its cost by less than $x$ from then on, the AI agent is selected in every later period, whatever efforts the two sides choose.
\end{enumerate}
\end{styledproposition}

\noindent
\textbf{Interpretation.} What matters in the long run is which limit binds first: the human side's capacity to lower its cost, or the AI agent's exogenous progress. In \citet{korinek2024}, too, the long run depends on a limit, there on how complex human tasks can become. If human capacity runs out while progress continues, substitution is permanent. If progress ends first and human adaptation is not limited, the side with the stronger adaptation incentives eventually prevails, whatever the gap at that date. If both are limited, the outcome also depends on the gap that remains when progress ends and on the capacity that is left to close it. Part~(ii) shows that holding the task uses up capacity faster than AI progress alone would suggest, because the human side must also match the AI side's own adaptation.

\subsubsection{Withdrawal after Losing the Task}
\label{sec:withdrawal}

Assumption~\ref{ass:dynamics}(iii) lets the human side keep adapting after it has lost the task. Displaced workers may instead stop training for it.

\begin{styledproposition}{Withdrawal}{withdrawal}
Let Assumptions~\ref{ass:stage}--\ref{ass:advantage} hold with $0<\delta<\gd$, except that the human side makes no effort in any period after the first one in which the AI agent is selected, while the AI side continues to choose its best response. If $x_0\le0$, the path is the same as in Theorem~\ref{thm:longrun}(iii) and the human role is sustained. If $x_0>0$, the AI agent is selected in every period.
\end{styledproposition}

\noindent
\textbf{Interpretation.} Withdrawal moves the tipping point from $\xh$ to $0$, so the first loss of the task is also the final one. Complete withdrawal is an extreme case. In the linear--quadratic case, if the loss of the task permanently lowers $\theta_H$, but to a value that still exceeds $\theta_A+4\delta/\rho$, the tipping point moves only part of the way to $0$, by Proposition~\ref{prop:statics}. Loss of skill out of work likewise makes temporary shocks persistent in \citet{pissarides1992}. Under continued adaptation, a one-time shock ends the human role for good if $e\ge2\xh$. Under withdrawal, it does so as soon as $e>\xh+\gd-\delta$. In the running example with $\delta=0.5$, the critical size falls from $4.58$ to $3.29$. The difference is the additional size of shock that the human role withstands if displaced workers keep training. It is not a monetary gain. Such support changes the long-run allocation only when $0<x<\xh$, that is, when the human side has lost the task but is not yet too far behind.

\subsection{Recurring Shocks}
\label{sec:shocks}

\subsubsection{When Does a Human Role Survive Recurring Shocks?}

Technological, organizational and risk-related shocks recur. Suppose that the realized gap follows
\begin{equation}
x_{t+1}+N(x_{t+1})=x_t+\delta+\varepsilon_{t+1},\qquad t=0,1,2,\dots,
\label{eq:shocks}
\end{equation}
where $\varepsilon_1,\varepsilon_2,\dots$ are independent and identically distributed with mean zero and are observed before efforts are chosen. A positive shock favors the AI agent. Let $\bar\varepsilon=\operatorname{ess\,sup}\varepsilon_t\in(0,\infty]$ denote the largest possible adverse shock to the human side. It is finite if the shocks are bounded above and infinite otherwise, as for Gaussian shocks. We do not require the shocks to have finite variance: the proof of part~(iii) below uses only that a random walk whose independent and identically distributed steps have mean zero is recurrent \citep{chung1951}.

\begin{styledtheorem}{Recurring Shocks}{shocks}
Let Assumptions~\ref{ass:stage}--\ref{ass:advantage} hold with~\eqref{eq:law} replaced by~\eqref{eq:shocks}.
\begin{enumerate}[label=(\roman*)]
\item If $\delta+\bar\varepsilon\le\gd$ and $x_0\le0$, then almost surely the AI agent is never selected. If $\delta+\bar\varepsilon<\gd$, the human role is almost surely sustained from every $x_0<\xh(\delta+\bar\varepsilon)$.
\item If $\delta>0$ and $\delta+\bar\varepsilon>\gd$, then almost surely $x_t\to\infty$ and substitution is permanent, from every $x_0$.
\item If $\delta=0$, then almost surely the human agent is selected in infinitely many periods, from every $x_0$.
\end{enumerate}
\end{styledtheorem}

\noindent
\textbf{Interpretation.} For $0<\delta<\gd$, the slack $\gd-\delta$ is therefore the largest upper bound on recurring adverse shocks under which a human agent who holds the task is certain to keep it. If $\delta>0$ and shocks beyond the slack are possible, however rare, substitution is certain in the long run. Long runs of adverse shocks keep occurring, and each of them is an opportunity for the gap to escape for good. A single crossing of the tipping point need not be final, because favorable shocks can still bring the gap back, but under sustained progress one of the crossings eventually is. Recurrence matters more than size in this respect. If $0<\delta<\gd$, a single shock can exceed the slack by almost $2\xh-(\gd-\delta)$ without ending the human role, by Proposition~\ref{prop:shock}. Part~(iii) shows that sustained progress is what makes the loss permanent. Without it, even unbounded shocks cannot end the human role for good: almost surely, the human agent is selected infinitely often, although interruptions can be long. Related conditions for survival and extinction under random shocks are known for renewable resources \citep{mitra2006}.

With unbounded shocks, such as Gaussian ones, no human role is permanent when $\delta>0$. The relevant question is then how long it lasts.

\subsubsection{Dates of Loss and One-Period Risk}

Let $T_{\mathrm{first}}=\inf\{t:x_t>0\}$ be the period in which the human agent first loses the task, and let $T_{\mathrm{final}}=1+\sup\{t:x_t\le0\}$ be the period of the \emph{final loss}, from which on the AI agent is selected in every period. Either can be infinite: $T_{\mathrm{first}}=\infty$ if the AI agent is never selected, and $T_{\mathrm{final}}=\infty$ if the human agent is selected infinitely often. If the human agent is never selected, $T_{\mathrm{final}}=0$. In these terms, $T_{\mathrm{final}}$ is almost surely finite in Theorem~\ref{thm:shocks}(ii) and almost surely infinite in Theorem~\ref{thm:shocks}(iii).

\begin{styledproposition}{Monotone Effects and One-Period Risk}{risk}
Let Assumptions~\ref{ass:stage}--\ref{ass:advantage} hold with~\eqref{eq:law} replaced by~\eqref{eq:shocks}.
\begin{enumerate}[label=(\roman*)]
\item For every realization of the shocks and every $t$, $x_t$ is nondecreasing in $x_0$ and $\delta$ and, in the linear--quadratic case with $\rho$ fixed, nonincreasing in $\theta_H$ and nondecreasing in $\theta_A$. Hence $T_{\mathrm{first}}$ and $T_{\mathrm{final}}$ are weakly larger if $\theta_H$ is higher or if $\theta_A$, $\delta$ or $x_0$ is lower.
\item If the shocks are Gaussian with standard deviation $\sigma$, the probability that the AI agent is selected in period $t+1$, given $x_t$, is $\Phi\big((x_t+\delta-\gd)/\sigma\big)$, where $\Phi$ is the standard normal distribution function.
\end{enumerate}
\end{styledproposition}

\noindent
\textbf{Interpretation.} Part~(ii) uses the allocation margin of HAT (Corollary~9 there), the distance between the initial gap and $\gd$. The selected agent stays the same as long as the difference between the two changes by less than this margin. With expected initial gap $y=x_t+\delta<\gd$, the AI agent is selected only if the shock exceeds the margin $\gd-y$. At the initial gap $y=0.5$ of the running example, the margin is $1$, so a Gaussian shock with standard deviation $0.5$ reverses the allocation with probability $1-\Phi(2)\approx2.3\%$. At the stable steady state $-\xh$, the margin is $\xh+\gd-\delta$, which is $3.29$ in the running example with $\delta=0.5$. A shock with standard deviation $1$ then reverses the allocation with a probability of only $0.05\%$ per period. Small one-period risks nevertheless accumulate.

\subsubsection{How Long Does a Human Role Last?}
\label{sec:duration}

For shocks with finite variance, sharp answers are available when the changes in each period are small relative to $1/\rho$. Consider the linear--quadratic case with $0<\delta<\gd$. The gap is then close to a diffusion process with the potential
\begin{equation}
U(x)=\frac{2\gd}\rho\tanh\frac{\rho x}2-\delta x ,
\label{eq:potential}
\end{equation}
whose derivative is $U'(x)=N(x)-\delta$. The potential has a local minimum at the stable steady state $-\xh$ and a local maximum at the tipping point $\xh$.

\begin{styledproposition}{Expected Duration}{duration}
Consider the linear--quadratic case with $\theta_H>\theta_A$ and shocks with variance $\sigma^2\in(0,\infty)$.
\begin{enumerate}[label=(\roman*)]
\item For $k=1,2,\dots$, let $x^{(k)}$ follow~\eqref{eq:shocks} from $x_0$ with $\delta$, $\theta_H$, $\theta_A$ and $\varepsilon_t$ replaced by $\delta/k$, $\theta_H/k$, $\theta_A/k$ and $\varepsilon_t/\sqrt k$. As $k\to\infty$, the process $s\mapsto x^{(k)}_{\lfloor ks\rfloor}$ converges in distribution in the Skorokhod space $D([0,S])$ with the $J_1$ topology, for every $S<\infty$, to the solution of
\begin{equation}
dX_s=[\delta-N(X_s)]\,ds+\sigma\,d\mathcal W_s,\qquad X_0=x_0,
\label{eq:sde}
\end{equation}
where $\mathcal W$ is a standard Brownian motion.
\item Let $\delta>0$ and $\tau_b=\inf\{s:X_s\ge b\}$ with $b>x_0$. Then
\[
\E\,\tau_b=\frac2{\sigma^2}\int_{x_0}^{b}\int_{-\infty}^{y}\exp\Big\{\frac2{\sigma^2}\,[U(y)-U(z)]\Big\}\,dz\,dy<\infty .
\]
\item Let $0<\delta<\gd$, $X_0=-\xh$, $\nu=\rho\delta\sqrt{1-\delta/\gd}$ and
\begin{equation}
K=U(\xh)-U(-\xh)=\frac4\rho\left[\sqrt{\gd(\gd-\delta)}-\delta\arcosh\sqrt{\frac{\gd}{\delta}}\,\right]>0 .
\label{eq:barrier}
\end{equation}
As $\sigma\to0$,
\[
\E\,\tau_0\sim\frac{\sqrt\pi\,\sigma}{(\gd-\delta)\sqrt\nu}\,e^{K/\sigma^2}
\qquad\text{and}\qquad
\E\,\tau_b\sim\frac{2\pi}\nu\,e^{2K/\sigma^2}\quad\text{for every }b>\xh .
\]
Moreover, $\partial K/\partial\gd=(4/\rho)\sqrt{1-\delta/\gd}$ and $\partial K/\partial\delta=-2\xh$.
\end{enumerate}
\end{styledproposition}

\noindent
\textbf{Interpretation.} Part~(ii) is a standard first-passage formula \citep[Chapter~15]{karlin1981}, and the second formula in part~(iii) is Kramers's law in one dimension \citep{kramers1940,berglund2013}, here with the barrier in closed form. A diffusion that starts below zero visits positive values immediately after it reaches zero. The time $\tau_0$ is therefore almost surely the infimum of the times at which the AI agent is selected, that is, the date of the first loss. The time $\tau_b$ with $b>\xh$ is a first-passage time, not the date of a permanent loss, because later shocks can still bring the gap back. The following corollary covers both the probability of such a return and the date of the final loss.

\begin{styledcorollary}{Return and Final Loss}{return}
Consider the diffusion~\eqref{eq:sde} with $\delta>0$.
\begin{enumerate}[label=(\roman*)]
\item From $X_0=x\ge0$, the gap ever returns to zero with probability
\begin{equation}
\chi(x)=\frac{\int_x^\infty e^{2U(z)/\sigma^2}\,dz}{\int_0^\infty e^{2U(z)/\sigma^2}\,dz}.
\label{eq:return}
\end{equation}
If $\delta<\gd$, then, as $\sigma\to0$, $\chi(x)\to1$ for $0\le x<\xh$, $\chi(\xh)\to\tfrac12$ and $\chi(x)\to0$ for $x>\xh$.
\item Let $X_0=x_0\le0$, let $\tau_{\mathrm{final}}=\sup\{s:X_s\le0\}$, the last time at which the human agent is selected, be the date of the final loss of the task, and set $\chi(x)=1$ for $x<0$. Then
\[
\E\,\tau_{\mathrm{final}}=\frac2{\sigma^2}\int_{x_0}^{\infty}\int_{-\infty}^{y}\chi(z)\exp\Big\{\frac2{\sigma^2}\,[U(y)-U(z)]\Big\}\,dz\,dy<\infty .
\]
If $\delta<\gd$ and $x_0=-\xh$, then $\E\,\tau_{\mathrm{final}}\sim(2\pi/\nu)\,e^{2K/\sigma^2}$ as $\sigma\to0$.
\end{enumerate}
\end{styledcorollary}

\noindent
\textbf{Interpretation.} Part~(i) gives the tipping point a meaning under recurring shocks. As the size of the shocks tends to zero, the probability that the human agent regains the task tends to one from every fixed positive gap below $\xh$ and to zero from every fixed gap above $\xh$. The limits are not uniform near $\xh$: at a given size of shocks, the probability of a return falls gradually as the gap passes the tipping point.

Two further conclusions follow. First, losing the task once and losing it for good happen on different time scales. On an exponential scale, the expected date of the first loss grows like $e^{K/\sigma^2}$ as shocks become small, and that of the final loss like $e^{2K/\sigma^2}$, with twice the leading exponential rate. The same holds for the expected time to reach any fixed gap beyond the tipping point. If the human side withdraws after the first loss, the shorter time scale is the one that matters. This is immediate if the human agent ceases to be eligible for the task. If it only stops adapting, as in Proposition~\ref{prop:withdrawal}, the first loss need not be final, because a favorable shock can still bring the task back. But in the diffusion, the gap then rises at least as fast as a Brownian motion with drift $\delta$, so the expected time from the first to the final loss is at most $\sigma^2/\delta^2$ (Appendix~\ref{app:proofs}). This bound is not established for the discrete-time model. Second, adaptation incentives have an exponential effect on duration. The barrier $K$ rises with $\gd$, so a modest increase in human adaptation incentives lengthens the expected duration by a large factor, and faster AI progress shortens it in the same way. Exponential time scales of this kind are typical of systems that leave a stable state only through a rare sequence of shocks \citep{freidlin2012}. Similarly, rare mutations select the risk-dominant equilibrium in symmetric two-by-two coordination games \citep{kandori1993}.

\begin{table}[htbp!]
\centering
\caption{Expected periods of the first and of the final loss of the task, and probability that the human agent regains the task after the first loss, by human adaptation index. Discrete-time model with Gaussian shocks, $\sigma=1$, $\rho=1$, $\theta_A=2$ and $\delta=0.5$, starting from the stable steady state $-\xh$.}
\label{tab:duration}
\small
\renewcommand{\arraystretch}{1.2}
\begin{tcolorbox}[enhanced, sharp corners, boxrule=0pt, colback=white, frame hidden]
\centering
\rowcolors{1}{gray!20}{gray!0}
\begin{tabular}{cccccc}
\toprule
$\boldsymbol{\theta_H}$ & $\boldsymbol{\gd}$ & $\boldsymbol{\xh}$ & \textbf{First loss} & \textbf{Final loss} & \textbf{Regained after first loss} \\
\midrule
7 & 1.25 & 2.06 & 87 & 692 & 0.89 \\
8 & 1.50 & 2.29 & 232 & 2{,}854 & 0.93 \\
9 & 1.75 & 2.48 & 703 & 12{,}266 & 0.95 \\
10 & 2.00 & 2.63 & 2{,}387 & 52{,}184 & 0.96 \\
\bottomrule
\end{tabular}
\end{tcolorbox}
\end{table}

\begin{figure}[htbp!]
\centering
\includegraphics[width=\textwidth]{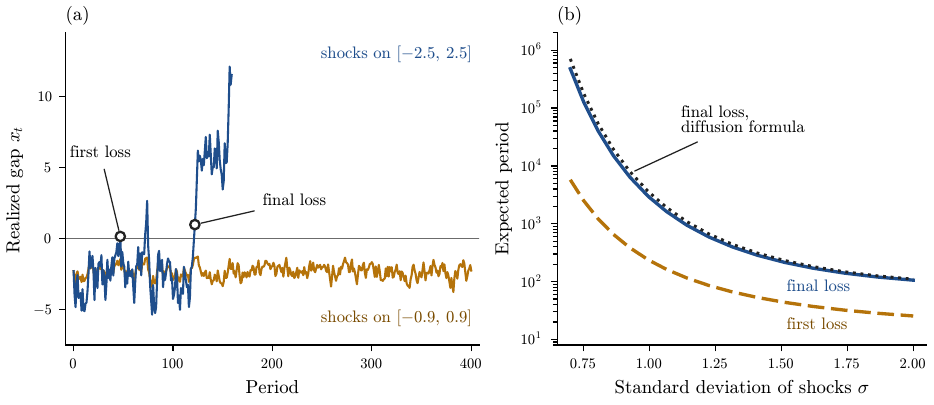}
\caption{Under sustained AI progress, recurring shocks beyond the slack eventually end the human role, but it can last very long when shocks are small. (a)~One simulated path of the realized gap with uniform shocks on $[-0.9,0.9]$, within the slack $\gd-\delta=1$, and one with uniform shocks on $[-2.5,2.5]$, beyond it. Within the 400 simulated periods, the second path first loses the task in period 47 and does so for the last time in period 122. (b)~Expected periods of the first and of the final loss in the discrete-time model, by standard deviation of Gaussian shocks; the dotted line is the diffusion formula for the final loss in Corollary~\ref{cor:return}(ii). Parameters as in Figure~\ref{fig:steady}, with $\delta=0.5$.}
\label{fig:duration}
\end{figure}

These formulas and their small-noise limits concern the diffusion. Proposition~\ref{prop:duration}(i) establishes convergence on compact time intervals, which does not by itself imply that expected durations converge or that the discrete-time model~\eqref{eq:shocks} has the same small-noise behavior. Table~\ref{tab:duration} and Figure~\ref{fig:duration} therefore report values computed for the discrete-time model itself (Appendix~\ref{app:numerical}). With $\sigma=1$, raising the human adaptation index from $8$ to $9$ triples the expected period of the first loss, from about $232$ to $703$, and more than quadruples that of the final loss, from about $2{,}850$ to $12{,}270$. After the first loss, the human agent regains the task with probability $0.93$ in the running example and with probability between $0.89$ and $0.96$ across the table. In these examples, a first loss is thus usually temporary as long as the human side keeps adapting. The diffusion formulas are only a rough guide here, because the steps are not small. For the running example they put the final loss at about $3{,}450$ rather than $2{,}850$ periods, and the first loss at $44$ rather than $232$ periods, mainly because in the discrete-time model both sides respond to a shock before the task is assigned.

\subsection{Adjustment and Foresight}
\label{sec:foresight}

Assumption~\ref{ass:dynamics}(iv) combines two simplifications. Efforts settle at the stage equilibrium within each period, and each decision maker looks only at the current period. Appendix~\ref{app:foresight} relaxes them one at a time.

\paragraph{Adjustment within a period.} Suppose that payoffs are smooth and strongly concave in own effort. If both sides move gradually in the direction of higher payoffs or toward their best responses, efforts converge to the stage equilibrium from every starting point, whatever the adjustment speeds of the two sides (Theorem~\ref{thm:gradual}). The reason is the zero-sum structure of the contest, in which one side's response to a disturbance works against the other's. If both sides instead revise their efforts at the same dates and jump all the way to their best responses, they can overreact to each other. Efforts can then cycle with period four although the equilibrium is unique (Theorem~\ref{thm:discrete}). Assumption~\ref{ass:dynamics}(iv) thus requires that adjustment be gradual enough, and the period long enough, for efforts to settle.

\paragraph{Patient decision makers.} A patient side values a cost reduction more, because it also helps in later contests. We study open-loop equilibria with a constant gap, in which each side commits to its efforts in advance. In the linear--quadratic case and under a curvature condition that limits the discount factor $\beta$, such an equilibrium in which the human agent is selected in every period exists if and only if $0<\delta\le\gd/(1-\beta)$ (Proposition~\ref{prop:patience}). In these equilibria, patience thus raises the highest sustainable rate of AI progress by the factor $1/(1-\beta)$, but a finite limit remains. If $\beta$ is close to one, no such equilibrium exists in which efforts stay below their caps, because the side that is behind does better by not adapting at all. Commitment in advance is a benchmark: if strategies can respond to the current gap, both the speed limit and the tipping point may differ.

\section{Discussion}
\label{sec:discussion}

\paragraph{Speed and position.} AI progress and the speed limit are both measured per round of adaptation. What matters is whether AI gains more between two rounds than the human side can gain on the AI side within one. This comparison separates two kinds of intervention. One class shifts the speed limit. In the linear--quadratic case, $\gd=\rho(\theta_H-\theta_A)/4$ rises with the stakes of the human side and with the effectiveness of its adaptation, and it falls with the cost of human adaptation and with the corresponding incentives of the AI side. A second shifts the current gap but leaves the rate of AI progress, the stakes, and the technology and cost of adaptation unchanged, so it affects efforts only through the closeness of the contest. Examples are a one-time training program that lowers human costs for good and a tax that adds a fixed wedge to the cost of using the AI agent. If AI progress exceeds the critical rate, or if no such rate exists, interventions of the second kind buy time but do not change who performs the task in the long run. Otherwise, they can be decisive, because the outcome can depend on the gap (Theorem~\ref{thm:retention}).

\paragraph{Timing of support.} Under positive AI progress in the linear--quadratic case, keeping a task takes weaker incentives than winning it back. The adaptation index that sustains a human role is $\theta_A+4\delta/\rho$, whereas restoring the role from a gap $x>0$ takes more than $\theta_A+(4\delta/\rho)\cosh^2(\rho x/2)$ (Proposition~\ref{prop:statics}(iv)). The second requirement grows exponentially with the gap. The same improvement in adaptation incentives can therefore prevent a displacement today and be too weak to reverse it tomorrow. Under Assumption~\ref{ass:advantage} with $0<\delta<\gd$, keeping displaced workers in training after a loss changes the long-run allocation only while the gap is short of the tipping point (Proposition~\ref{prop:withdrawal}).

\paragraph{Measurement.} The model can be confronted with repeated measures of both agents' risk-adjusted costs for the same task, including those of the agent that does not hold it. A period is one round of adaptation and assignment, such as an annual training or procurement cycle. If costs are measured before and after each round, the change within a round gives net adaptation, $N(x_t)=y_t-x_t$. Without shocks, the change between rounds gives outside progress, $\delta=y_{t+1}-x_t$. With recurring shocks of mean zero, this change also contains the shock, and $\delta$ is its mean. A round that ends in a tie reveals $\gd$, and because $N$ is continuous, rounds that end close to a tie approximate it. If a critical rate exists, the threshold equals it if and only if net adaptation peaks at parity; checking this requires rounds that end away from parity. Rounds that cover only a limited range of gaps identify net adaptation only on that range, so the largest value observed is generally only a lower bound on the critical rate, if one exists.

Yet even one round can settle the outcome. Without shocks, an incumbent keeps the task for good if net adaptation is at least $\delta$ at some gap between its own and a tie, and a displaced human agent never regains it if net adaptation is at most $\delta$ at some such gap (Theorem~\ref{thm:retention}). Initial gaps and assignments reveal the one-period threshold only if the gaps vary enough around it. Even the complete one-period assignment rule, which identifies a positive threshold, does not identify the critical rate without further restrictions on net adaptation (Corollary~\ref{cor:rule} and Figure~\ref{fig:outcomes}). If costs fall proportionally, they should be measured in logarithms. Without shocks, $1-e^{-\delta}$ is then the proportional fall in the AI agent's relative cost between rounds. Neither benchmark scores nor prices of AI services measure $\delta$. They leave out integration, supervision and risk, and reflect the AI side's own investment, which is part of $N$, not $\delta$.

\paragraph{Testable implications.} Four implications can be taken to such data. First, both sides' incentives to invest are strongest when realized costs are tied, that is, when the initial gap equals $\gd$ and not, in general, when it is zero. If effort caps do not bind and efforts respond to incentives, investment on both sides peaks there. Because the gap depends on investment, a test requires cost changes that come from outside the contest, such as releases of general-purpose models. Second, an AI improvement that is large enough to displace humans for good when it arrives at once can leave their role intact when it is spread over enough rounds. A test has to compare cases with the same total improvement and the same initial realized cost gap. Third, in the linear--quadratic case with a positive threshold, if AI progress is only slightly faster than the critical rate, costs stay close for a long time before the task changes hands, so a stable assignment need not be a secure one. Fourth, holding fundamentals fixed, a larger cost disadvantage weakly lowers the probability that displaced humans regain the task under continued adaptation. Human roles that still exist when the data end are censored observations, not evidence of permanence.

\paragraph{Cost savings and welfare.} Our analysis describes who performs a task, not who should. Human competition has a benefit that the assignment does not show. Suppose that Assumption~\ref{ass:advantage} holds with $0<\delta<\gd$ and that $\delta$ is a fall in the AI agent's cost. If competition induces the AI side to invest at a steady state, the cost of the selected agent then falls faster in the long run than on a path on which the gap diverges, even if the AI agent performs the task (Proposition~\ref{prop:growth}). In the short-lived baseline, neither side takes the full future savings into account when it chooses its effort, and a comparison of current costs does not reveal them. Against this benefit stand the costs of adaptation, which the allocation rule leaves out and which fall on the two sides rather than on the organization. Whether the benefit exceeds these costs depends on how long costs can keep falling and on discounting. A welfare analysis would also have to account for who bears the costs of adaptation and for the value of the work itself.

\paragraph{Scope.} The speed limit in Theorem~\ref{thm:retention}(iii) needs only that the same threshold rule applies in every period and that each period starts from the last realized gap plus $\delta$. Where net adaptation peaks and whether there is a tipping point depend on the contest that rewards effort, and other reward schemes could lead to other dynamics. In the main analysis, decision makers are short-lived. If the one-period threshold is positive, patience can raise the highest sustainable rate. Our results for patient sides, however, cover only equilibria with a constant gap in which each side commits to its efforts in advance; such equilibria with efforts below their caps need not exist for discount factors close to one (Section~\ref{sec:foresight}). AI progress is exogenous, although AI agents may learn from the humans with whom they compete \citep{esmaeili2026creation} or who train them \citep{ganslandry2026}. The agent labels are immaterial to the formal results. Under the same assumptions, they cover other contests in which two sides invest in lasting cost reductions while outside progress favors one of them, for example between domestic and foreign suppliers. Finally, we study one task. Tasks differ in $\gd$ and in the AI progress that they face, so they would change hands at different dates, and substitution in the aggregate could look gradual even if every single task switches abruptly. Links between tasks, such as shared training budgets or skills that carry over, and the creation of new tasks would have to be added before the results could speak to employment or wages.

\section{Conclusion}
\label{sec:conclusion}

The innovation of this paper is to derive how fast humans can catch up with AI from both sides' equilibrium investments in a contest for a task, rather than to assume it. Each side's incentives to invest are strongest when costs are tied and fade as either side pulls ahead. Yet the difference between their cost reductions, which is the ground that humans gain on AI, can be greatest away from a tie. This difference, not the strength of either side's incentives, determines how much AI progress humans can withstand.

The contribution to economics is a dynamic theory of whether automation lasts. It establishes what static task assignment can and cannot reveal about the long run, and why history matters. First, with short-lived decision makers, a positive threshold for one-time substitution is also a speed limit for AI progress: the highest rate at which every incumbent keeps the task and the lowest at which no displaced human recovers. Second, even from the same initial realized cost gap and under the same AI progress, tasks with identical one-period assignment rules can differ in who keeps the task above this limit and in who regains it below. The speed limit equals the critical rate, the highest rate that at least one incumbent can withstand, if and only if net human adaptation peaks at cost parity. Third, persistent cost reductions and fading incentives make automation path dependent, even without switching costs or increasing returns to adoption. Below the speed limit, an improvement that arrives at once can displace humans for good, although the same improvement, spread over enough periods, would not. Under recurring shocks, the first loss of a task can precede the final one by a long time if displaced humans keep adapting. The mechanism is not specific to AI. Under the same assumptions, it applies to other contests in which two sides invest in lasting cost reductions while outside progress favors one of them.

Neither today's costs, nor a forecast of falling AI prices, nor even complete knowledge of who would win a single contest at every cost gap need reveal whether humans can keep pace with AI. The analysis assumes short-lived decision makers, exogenous AI progress and a single task. The answer depends on how net adaptation varies with the cost gap, which can be measured from changes in the cost gap within rounds of adaptation. Policy faces an asymmetry: because winning a task back is harder than keeping it, support for human adaptation can prevent a loss today and be too weak to reverse it tomorrow.


\section*{Authors' Contributions and Responsibility Statement}
BB directed the research. All authors contributed to drafting and revising the manuscript. All authors reviewed and approved the manuscript. The authors employed calculators, language editing software, Internet search engines, and AI tools during the production of this manuscript. The authors maintain ultimate responsibility for the published work. The views, opinions, and conclusions expressed in this manuscript are solely those of the authors and do not reflect the policy, position, or endorsement of any affiliated institution, funding agency, or organization. The authors declare no competing financial or non-financial interests.

\bibliographystyle{abbrvnat}
\bibliography{hat_dynamics}

\newpage
\clearpage
\thispagestyle{empty} 
\vspace*{\fill}
\begin{center}
    \textit{This page is intentionally left blank.}
\end{center}
\vspace*{\fill}
\clearpage

\newpage

\appendix
\section{Appendix: Proofs of Theorems, Propositions and Corollaries}
\label{app:proofs}
\makeatletter
\setcounter{tcb@cnt@styledlemma}{0}
\setcounter{tcb@cnt@styledtheorem}{0}
\setcounter{tcb@cnt@styledproposition}{0}
\setcounter{tcb@cnt@styledcorollary}{0}
\def\theHtcb@cnt@styledlemma{A\arabic{tcb@cnt@styledlemma}}
\def\theHtcb@cnt@styledtheorem{A\arabic{tcb@cnt@styledtheorem}}
\def\theHtcb@cnt@styledproposition{A\arabic{tcb@cnt@styledproposition}}
\def\theHtcb@cnt@styledcorollary{A\arabic{tcb@cnt@styledcorollary}}
\makeatother

This appendix restates every lemma, theorem, proposition and corollary of Sections~\ref{sec:model} and~\ref{sec:dynamics} under the number it has there and proves it directly below the statement. The results follow the order of the text. Equations of a restated result keep their numbers. The results of Section~\ref{sec:foresight} are stated and proved in Appendix~\ref{app:foresight}.

\begin{styledlemma}{Stage Equilibrium}{app:stage}
Let Assumption~\ref{ass:stage} hold. For every initial gap $y$, the effort game has exactly one pure-strategy Nash equilibrium. Its realized gap is the unique solution $x$ of $G(x)=y$, and its efforts are $\hat u_H(q(x))$ and $\hat u_A(q(x))$. The function $G$ is continuous, strictly increasing and onto $\R$. The functions $r_H$ and $r_A$ are continuous and nondecreasing with $r_i(0)=0$; $N$ is continuous, even and bounded, and $N(x)\to0$ as $|x|\to\infty$. In the linear--quadratic case, $r_i(q)=\rho\theta_iq$ and
\begin{equation*}
N(x)=\gd\sech^2(\rho x/2),\qquad \gd=\frac\rho4\,(\theta_H-\theta_A).
\tag{\ref{eq:Nlq}}
\end{equation*}
\end{styledlemma}

\begin{proof}
\emph{Uniqueness.} An equilibrium exists because effort sets are compact intervals and payoffs are continuous and quasiconcave in own effort \citep{debreu1952,fan1952,glicksberg1952}. Let
\begin{equation}
\Lambda(u_H,u_A)=p(x)-\frac{\varphi_H(u_H)}{B_H}+\frac{\varphi_A(u_A)}{B_A},
\label{eq:W}
\end{equation}
with $x$ given by~\eqref{eq:gap}. Since $\Pi_H/B_H=\Lambda-\varphi_A(u_A)/B_A$ and $\Pi_A/B_A=1-\varphi_H(u_H)/B_H-\Lambda$, an effort pair is an equilibrium if and only if it is a saddle point of $\Lambda$, maximal in $u_H$ and minimal in $u_A$. If $(u_H,u_A)$ and $(v_H,v_A)$ are saddle points, so are $(u_H,v_A)$ and $(v_H,u_A)$, by the standard interchange argument. Strict quasiconcavity makes best responses unique, so $u_H=v_H$, both being best responses to $u_A$, and likewise $u_A=v_A$.

\emph{Efforts as functions of the realized gap.} Let $(u_H^*,u_A^*)$ be the equilibrium at $y$ and $x$ its realized gap. We claim that $u_H^*$ maximizes $F(u)=\rho B_Hq(x)h_H(u)-\varphi_H(u)$ over $U_H$. Suppose instead that $F(v)>F(u_H^*)$. For $t\in(0,1]$, let $u_t=u_H^*+t(v-u_H^*)$ and $\Delta=h_H(v)-h_H(u_H^*)$. Concavity of $h_H$ and convexity of $\varphi_H$ give $h_H(u_t)-h_H(u_H^*)\ge t\Delta$ and $\varphi_H(u_t)-\varphi_H(u_H^*)\le t[\varphi_H(v)-\varphi_H(u_H^*)]$. Since $p$ is decreasing with $p'=-\rho q$,
\[
\Pi_H(u_t,u_A^*)-\Pi_H(u_H^*,u_A^*)\ge B_H[p(x-t\Delta)-p(x)]-t[\varphi_H(v)-\varphi_H(u_H^*)]=t[F(v)-F(u_H^*)]+o(t),
\]
which is positive for small $t$, a contradiction. Because $F$ is strictly concave, $u_H^*=\hat u_H(q(x))$. The same argument gives $u_A^*=\hat u_A(q(x))$. Hence $y=G(x)$.

\emph{Properties of $G$.} Let $x(y)$ denote the realized gap at $y$. Since $G(x(y))=y$, the map $y\mapsto x(y)$ is one-to-one. It is continuous, because limits of equilibria along a convergent sequence of initial gaps are equilibria at the limit and the equilibrium is unique. Moreover, $|x(y)-y|\le h_H(\bar u_H)+h_A(\bar u_A)$, so $x(y)\to\pm\infty$ as $y\to\pm\infty$. A continuous one-to-one function on $\R$ with this property is strictly increasing and onto, so $G$, its inverse, is continuous, strictly increasing and onto $\R$.

\emph{Properties of $r_i$ and $N$.} The maximizer $\hat u_i(q)$ is unique, hence continuous in $q$ by the maximum theorem, and $\hat u_i(0)=0$ because $\varphi_i$ is strictly increasing. If $q<q'$, adding the optimality inequalities for $\hat u_i(q)$ and $\hat u_i(q')$ gives $\rho B_i(q'-q)[r_i(q')-r_i(q)]\ge0$. Thus $r_i$ is continuous and nondecreasing with $r_i(0)=0$. The properties of $N=n\circ q$ follow because $q$ is even, continuous and tends to $0$ as $|x|\to\infty$. In the linear--quadratic case, $\hat u_i(q)=\rho B_i\kappa_iq/c_i$, which is below $\bar u_i$ by~\eqref{eq:lq}, so $r_i(q)=\rho\theta_iq$ and, by~\eqref{eq:closeness}, $N(x)=\rho(\theta_H-\theta_A)q(x)=\gd\sech^2(\rho x/2)$.
\end{proof}

\begin{styledtheorem}{Retention and Recovery}{app:retention}
Let Assumptions~\ref{ass:stage} and~\ref{ass:dynamics} hold. From every $x_0$, either the human role is sustained or substitution is permanent.
\begin{enumerate}[label=(\roman*)]
\item If $x_0\le0$, the human role is sustained if and only if $\delta\le\max_{x_0\le z\le0}N(z)$. In that case, the human agent is selected in every period.
\item If $x_0>0$, the human role is sustained if and only if $\delta<\min_{0\le z\le x_0}N(z)$. Otherwise, the AI agent is selected in every period.
\item The human role is sustained from every $x_0\le0$ if and only if $\delta\le\gd$. Substitution is permanent from every $x_0>0$ if and only if $\delta\ge\gd$.
\item Suppose that $\bar g=\max_xN(x)>0$. If $\delta\le\bar g$, the human role is sustained from some $x_0$. If $\delta>\bar g$, substitution is permanent from every $x_0$. The critical rate is therefore $\bar g$. It satisfies $\bar g\ge\gd$, with equality if and only if $N$ attains its maximum at a tie.
\end{enumerate}
\end{styledtheorem}

\begin{proof}
Let $F(x)=G^{-1}(x+\delta)$, so that $x_{t+1}=F(x_t)$. By Lemma~\ref{lem:stage}, $F$ is continuous and strictly increasing, so every path is monotone. Since $F(x)>x$ if and only if $x+\delta>G(x)$, the sign of $F(x)-x$ is that of $\delta-N(x)$.

\emph{Part~(i).} Let $x_0\le0$. If $\delta\le\max_{x_0\le z\le0}N(z)$, there is $z\in[x_0,0]$ with $N(z)\ge\delta$, so $F(z)\le z$. Since $F$ is increasing and $x_0\le z$, induction gives $x_t\le z\le0$ for every $t$, and the human agent is selected in every period. If $\delta>\max_{x_0\le z\le0}N(z)$, then $F(z)-z$ is positive on $[x_0,0]$ and, by continuity, at least some $\epsilon>0$ there. The path is then increasing and rises by at least $\epsilon$ in every period that starts from a gap in $[x_0,0]$. After finitely many periods, it is above zero and stays there, so substitution is permanent.

\emph{Part~(ii).} Let $x_0>0$. If $\delta<\min_{0\le z\le x_0}N(z)$, then $z-F(z)$ is at least some $\epsilon>0$ on $[0,x_0]$. The path is then decreasing and falls by at least $\epsilon$ in every period that starts from a gap in $[0,x_0]$. After finitely many periods, it is below zero and stays there, so the human role is sustained. If $\delta\ge\min_{0\le z\le x_0}N(z)$, there is $z\in[0,x_0]$ with $N(z)\le\delta$, so $F(z)\ge z$. If $z>0$, induction gives $x_t\ge z>0$ for every $t$. If $z=0$, then $x_t>0$ implies $x_{t+1}=F(x_t)>F(0)\ge0$, because $F$ is strictly increasing. In both cases, the AI agent is selected in every period.

\emph{Part~(iii).} Both intervals contain $0$, where $N(0)=\gd$. If $\delta\le\gd$, the condition in part~(i) therefore holds for every $x_0\le0$, and if $\delta\ge\gd$, the condition in part~(ii) fails for every $x_0>0$. Conversely, if $\delta>\gd$, the condition in part~(i) fails at $x_0=0$, and if $\delta<\gd$, the condition in part~(ii) holds for small $x_0>0$, because $N$ is continuous.

\emph{Part~(iv).} The maximum exists because $N$ is continuous, takes a positive value and tends to $0$ as $|x|\to\infty$. If $\delta\le\bar g$, there is $z\le0$ with $N(z)=\bar g\ge\delta$, because $N$ is even, and part~(i) shows that the human role is sustained from $x_0=z$. If $\delta>\bar g$, then $\delta$ exceeds the maximum in part~(i) for every $x_0\le0$ and the minimum in part~(ii) for every $x_0>0$, so substitution is permanent from every $x_0$. Finally, $\bar g\ge N(0)=\gd$, with equality if and only if $N$ attains its maximum at $0$.
\end{proof}

\begin{styledproposition}{When the Two Rates Coincide}{app:coincide}
Let Assumption~\ref{ass:stage} hold with $\gd>0$.
\begin{enumerate}[label=(\roman*)]
\item If $n$ has a negative left derivative at $q=\tfrac14$, then $\bar g>\gd$.
\item Suppose that $h_i(u)=\kappa_iu$ and $\varphi_i(u)=c_iu^{1+1/\gamma_i}/(1+1/\gamma_i)$ with $\kappa_i,c_i,\gamma_i>0$. Let $\bar r_i=\kappa_i\,[\rho B_i\kappa_i/(4c_i)]^{\gamma_i}$, and let $\bar u_i\ge\bar r_i/\kappa_i$, so that the effort caps do not bind. Then $r_i(q)=\bar r_i\,(4q)^{\gamma_i}$ and $\gd=\bar r_H-\bar r_A$. The two rates coincide if and only if $\gamma_H\bar r_H\ge\gamma_A\bar r_A$, which holds whenever $\gamma_H\ge\gamma_A$. Otherwise,
\[
\bar g=\bar r_H\Big(1-\frac{\gamma_H}{\gamma_A}\Big)\Big(\frac{\gamma_H\bar r_H}{\gamma_A\bar r_A}\Big)^{\gamma_H/(\gamma_A-\gamma_H)}>\gd .
\]
These functions satisfy Assumption~\ref{ass:stage} if $\rho\,\gamma_i\bar r_i<\sqrt{1+2\gamma_i}\,\big(1+\tfrac1{2\gamma_i}\big)^{\gamma_i}$ for $i=H,A$.
\end{enumerate}
\end{styledproposition}

\begin{proof}
\emph{Part~(i).} If the left derivative of $n$ at $\tfrac14$ is negative, $n(q)>n(\tfrac14)=\gd$ for $q$ slightly below $\tfrac14$. Every $q\in(0,\tfrac14]$ equals $q(x)$ for some $x$, so $\bar g>\gd$.

\emph{Part~(ii).} The first-order condition for $\hat u_i(q)$ is $\rho B_i\kappa_iq=c_iu^{1/\gamma_i}$, which gives $r_i(q)=\kappa_i(\rho B_i\kappa_iq/c_i)^{\gamma_i}=\bar r_i(4q)^{\gamma_i}$. The effort $\hat u_i(q)$ is at most $\bar r_i/\kappa_i\le\bar u_i$. Let $s=4q\in[0,1]$ and $m(s)=\bar r_Hs^{\gamma_H}-\bar r_As^{\gamma_A}$. Then $m(0)=0$, $m(1)=\gd>0$, $\bar g=\max_{0\le s\le1}m(s)$ and, for $s>0$,
\[
s\,m'(s)=\gamma_H\bar r_Hs^{\gamma_H}-\gamma_A\bar r_As^{\gamma_A}.
\]
If $\gamma_H=\gamma_A$, $m$ is proportional to $s^{\gamma_H}$ and increasing. If $\gamma_H>\gamma_A$, $m'$ is negative for small $s$ and changes its sign at most once, so $m$ has no maximum inside $(0,1)$ and is largest at $s=1$. In both cases, $\bar g=\gd$, and $\gamma_H\bar r_H\ge\gamma_A\bar r_A$ holds because $\bar r_H>\bar r_A$. If $\gamma_H<\gamma_A$, $m'(s)$ is positive for $s<s^*$ and negative for $s>s^*$, where $s^*=[\gamma_H\bar r_H/(\gamma_A\bar r_A)]^{1/(\gamma_A-\gamma_H)}$. The maximum over $[0,1]$ is therefore at $s=1$ if and only if $s^*\ge1$, that is, $\gamma_H\bar r_H\ge\gamma_A\bar r_A$. If $s^*<1$, the maximum is
\[
m(s^*)=\bar r_H(s^*)^{\gamma_H}\Big[1-\frac{\bar r_A}{\bar r_H}(s^*)^{\gamma_A-\gamma_H}\Big]=\bar r_H(s^*)^{\gamma_H}\Big(1-\frac{\gamma_H}{\gamma_A}\Big),
\]
and it exceeds $m(1)=\gd$.

It remains to verify Assumption~\ref{ass:stage}. The conditions on $h_i$ and $\varphi_i$ hold. For given $a=y+h_A(u_A)$, write the human side's payoff as a function of its cost reduction $r=\kappa_Hu_H$: $\Pi_H=B_Hp(a-r)-\psi(r)$ with $\psi'(r)=\tfrac14\rho B_H(r/\bar r_H)^{1/\gamma_H}$. Its derivative $\rho B_Hq(x)-\psi'(r)$, with $x=a-r$, is positive at $r=0$. Where it vanishes, $r=\bar r_H[4q(x)]^{\gamma_H}$, and since $\psi''(r)=\psi'(r)/(\gamma_Hr)$ and $q'(x)=-\rho q(x)[1-2p(x)]$, the second derivative is
\[
\rho B_Hq(x)\Big\{\rho\,[1-2p(x)]-\frac1{\gamma_Hr}\Big\}.
\]
Let $w=|1-2p(x)|$, so that $4q(x)=1-w^2$. Then $\rho\gamma_Hr\,|1-2p(x)|=\rho\gamma_H\bar r_H\,w(1-w^2)^{\gamma_H}$. The factor $w(1-w^2)^{\gamma}$ is largest at $w^2=1/(1+2\gamma)$, where it equals $(1+2\gamma)^{-1/2}\big(1+\tfrac1{2\gamma}\big)^{-\gamma}$. Under the stated condition, the second derivative is therefore negative wherever the first derivative vanishes. The payoff then has at most one stationary point, before which it increases and after which it decreases, so it is strictly quasiconcave in $r$ and hence in $u_H$. The same argument applies to the AI side.
\end{proof}

\begin{styledcorollary}{Limits of the One-Period Rule}{app:rule}
For every $g>0$ and every $\delta>0$ with $\delta\ne g$, there are two stage games that satisfy Assumption~\ref{ass:stage}, have the same one-period threshold $\gd=g$ and, under Assumption~\ref{ass:dynamics}, differ in the long-run allocation: the human role is sustained in one, and substitution is permanent in the other. This difference can be obtained both from a common realized starting gap $x_0$ and from a common initial cost gap $y_0$. For the common realized gap, if $\delta>g$ it can be chosen with $x_0<0$, and if $\delta<g$ with $x_0>0$.
\end{styledcorollary}

\begin{proof}
Let $h_i(u)=u$ and $\varphi_i(u)=\tfrac12u^2$, so that $\theta_i=B_i$ and $r_i(q)=\min\{\rho\theta_iq,\bar u_i\}$. The first condition in~\eqref{eq:lq} implies Assumption~\ref{ass:stage}, whether or not the effort caps bind.

\emph{Case $\delta>g$.} For the first game, fix $a>\delta-g$, choose $m>g+a$ so large that $(g+a)(1-a/m)>\delta$, which is possible because $g+a>\delta$, and choose $\rho$ so small that $4\rho m\le6\sqrt3$. Let $\rho\theta_A=4a$, $\rho\theta_H=4m$, $\bar u_A>a$ and $\bar u_H=g+a$. Then the first condition in~\eqref{eq:lq} holds, $N(x)=\min\{4m\,q(x),\,g+a\}-4a\,q(x)$ and $\gd=N(0)=g$. At the gap $x_0<0$ with $4q(x_0)=(g+a)/m<1$, which exists because $4q$ maps $(-\infty,0]$ onto $(0,1]$, $N(x_0)=(g+a)(1-a/m)>\delta$, so the human role is sustained from $x_0$ by Theorem~\ref{thm:retention}(i). In the second game, no cap binds and $\rho(\theta_H-\theta_A)=4g$, with $\rho$ and $\theta_A$ small enough for~\eqref{eq:lq}. By Lemma~\ref{lem:stage}, $\bar g=\gd=g<\delta$, so substitution is permanent from every gap by Theorem~\ref{thm:retention}(iv). To obtain the same outcome from a common initial cost gap, let $G_1$ be the equilibrium map in the first game and set $y_0=G_1(x_0)$. Since $G_1$ is strictly increasing and $G_1(0)=g$, $y_0<g$. Starting both games from $y_0$ gives the same initial assignment. The first game realizes $x_0$ and sustains the human role, whereas substitution is permanent in the second from every realized gap.

\emph{Case $\delta<g$.} In both games, no cap binds and $\rho_i(\theta_{H,i}-\theta_{A,i})=4g$, with $\rho_i$ and $\theta_{A,i}$ small enough for~\eqref{eq:lq} and $\rho_1\ne\rho_2$. By Lemma~\ref{lem:stage}, $\gd=g$ and $N_i(x)=g\sech^2(\rho_i x/2)$ in game $i$. Let $\hat x_i(\delta)=(2/\rho_i)\arcosh\sqrt{g/\delta}$. By Theorem~\ref{thm:retention}(ii), the human role is sustained from a realized gap $x_0>0$ if and only if $x_0<\hat x_i(\delta)$. This bound decreases in $\rho_i$, so a common realized gap strictly between the two bounds has the stated property. We can also choose both values of $\rho_i$ small enough that $\hat x_i(\delta)+\delta>g$. Let $G_i(x)=x+N_i(x)$ be the equilibrium map in game $i$, and choose a common initial gap $y_0>g$ strictly between $G_1(\hat x_1)$ and $G_2(\hat x_2)$. Since $G_i(\hat x_i)=\hat x_i+\delta$ and each $G_i$ is strictly increasing, the realized gaps $G_i^{-1}(y_0)$ lie on opposite sides of their respective thresholds $\hat x_i$. The game whose realized gap lies below its threshold sustains the human role; in the other, substitution is permanent.
\end{proof}

\begin{styledtheorem}{Long-Run Allocation}{app:longrun}
Let Assumptions~\ref{ass:stage}--\ref{ass:advantage} hold. Every path of~\eqref{eq:law} is monotone, so the selected agent changes at most once.
\begin{enumerate}[label=(\roman*)]
\item If $\delta>\gd$, then $x_t\to\infty$ and substitution is permanent, from every $x_0$.
\item If $\delta=\gd$, the only steady state is $x=0$. If $x_0=0$, the gap stays at $0$; if $x_0<0$, it rises toward $0$ without reaching it. In both cases, the human agent is selected in every period. If $x_0>0$, $x_t\to\infty$ and substitution is permanent.
\item If $0<\delta<\gd$, the steady states are $-\xh(\delta)$ and $\xh(\delta)$. If $x_0<\xh(\delta)$, $x_t\to-\xh(\delta)$ and the human role is sustained. If $x_0=\xh(\delta)$, the gap stays at $\xh(\delta)$; if $x_0>\xh(\delta)$, $x_t\to\infty$. In both of these cases, the AI agent is selected in every period.
\item If $\delta=0$, then $x_t\to-\infty$ and the human role is sustained, from every $x_0$.
\end{enumerate}
In the linear--quadratic case,
\begin{equation*}
\xh(\delta)=\frac2\rho\arcosh\sqrt{\frac{\gd}{\delta}},
\tag{\ref{eq:xhat}}
\end{equation*}
and the two steady states merge at $\delta=\gd$ in a nondegenerate saddle-node (fold) bifurcation.
\end{styledtheorem}

\begin{proof}
Let $F(x)=G^{-1}(x+\delta)$, so that $x_{t+1}=F(x_t)$. By Lemma~\ref{lem:stage}, $F$ is continuous and strictly increasing. Since $F(x)>x$ if and only if $x+\delta>G(x)$, the sign of $F(x)-x$ is that of $\delta-N(x)$, and the steady states are the solutions of $N(x)=\delta$. Because $F$ is increasing, every path is monotone, and it converges to a steady state or diverges to $\pm\infty$. By Assumption~\ref{ass:advantage} and the properties of $q$, $N$ is strictly decreasing in $|x|$ from $N(0)=\gd$ to $0$.

\emph{Part~(i).} If $\delta>\gd$, then $x_{t+1}-x_t\ge\delta-\gd>0$.

\emph{Part~(ii).} If $\delta=\gd$, $F(x)>x$ for $x\ne0$ and $F(0)=0$, so the gap stays at $0$ if $x_0=0$. Paths from $x_0<0$ increase and stay below $F(0)=0$, so they converge to $0$. Paths from $x_0>0$ increase and have no steady state to converge to.

\emph{Part~(iii).} If $0<\delta<\gd$, then $F(x)>x$ for $|x|>\xh$ and $F(x)<x$ for $|x|<\xh$. Since $F$ is increasing and $\pm\xh$ are fixed points, paths from $x_0<\xh$ converge monotonically to $-\xh<0$, and paths from $x_0>\xh$ increase without bound.

\emph{Part~(iv).} If $\delta=0$, $F(x)<x$ for every $x$, so $x_t$ decreases without bound.

In the linear--quadratic case, $N(x)=\delta$ reads $\cosh^2(\rho x/2)=\gd/\delta$, which gives~\eqref{eq:xhat}. For the bifurcation, write $F(x,\delta)$. At $(0,\gd)$, $F=0$. Differentiating $G(F(x,\delta))=x+\delta$ and using $N'(0)=0$ and $N''(0)=-\rho^2\gd/2$ gives $\partial F/\partial x=1$, $\partial F/\partial\delta=1\ne0$ and $\partial^2F/\partial x^2=-N''(0)=\rho^2\gd/2\ne0$. These are the nondegeneracy conditions of the fold bifurcation of maps \citep[Chapter~4]{kuznetsov2004}.
\end{proof}

\begin{styledproposition}{Comparative Statics}{app:statics}
Consider the linear--quadratic case with $\theta_H>\theta_A$.
\begin{enumerate}[label=(\roman*)]
\item For $0<\delta<\gd$, $\xh(\delta)$ is strictly increasing in $\theta_H$ and strictly decreasing in $\theta_A$ and in $\delta$.
\item Fix $\theta_H$, $\theta_A$, $\delta>0$ and the effort technologies, let $z^*\approx0.772$ be the positive solution of $z\tanh z=\tfrac12$, and let $\rho^*=4\delta\cosh^2z^*/(\theta_H-\theta_A)$, the sensitivity at which $\gd=\delta\cosh^2z^*\approx1.72\,\delta$. On the values $\rho>4\delta/(\theta_H-\theta_A)$ that satisfy~\eqref{eq:lq}, $\xh(\delta)$ increases in $\rho$ up to $\rho^*$ and decreases beyond it. If $\rho^*$ exceeds all these values, $\xh(\delta)$ increases in $\rho$ on the whole admissible range.
\item The human role can be sustained from some $x_0$ if and only if $\theta_H\ge\theta_A+4\delta/\rho$, that is,
\[
B_H\ \ge\ \frac{c_H}{\kappa_H^2}\Big(\theta_A+\frac{4\delta}{\rho}\Big).
\]
If the effort caps are large enough not to bind, this is compatible with the curvature condition in~\eqref{eq:lq} if and only if $\rho^2\theta_A+4\rho\delta\le6\sqrt3$. In particular, it is not if $\rho\delta\ge3\sqrt3/2\approx2.6$.
\item Let $\delta>0$. From a given $x_0\le0$, the human role is sustained if and only if $\theta_H\ge\theta_A+4\delta/\rho$. From a given $x_0>0$, it is sustained if and only if $\theta_H>\theta_A+(4\delta/\rho)\cosh^2(\rho x_0/2)$.
\end{enumerate}
\end{styledproposition}

\begin{proof}
\emph{Part~(i)} follows from~\eqref{eq:xhat} and $\gd=\rho(\theta_H-\theta_A)/4$.

\emph{Part~(ii).} Let $z=\arcosh\sqrt{\gd/\delta}$, so that $\rho=4\delta\cosh^2z/(\theta_H-\theta_A)$ is increasing in $z>0$. Then $\xh=2z/\rho=\frac{\theta_H-\theta_A}{2\delta}\,z/\cosh^2z$, whose derivative in $z$ has the sign of $1-2z\tanh z$. This expression is positive up to $z^*$ and negative beyond it, and $z^*$ corresponds to $\rho^*$, where $\gd/\delta=\cosh^2z^*\approx1.7235$. The values of $\rho$ that satisfy $\rho>4\delta/(\theta_H-\theta_A)$ and~\eqref{eq:lq} form an interval, because the conditions in~\eqref{eq:lq} are upper bounds on $\rho$, so $\xh$ is increasing on all of it if $\rho^*$ lies above it.

\emph{Part~(iii).} By Theorem~\ref{thm:longrun}, the human role can be sustained from some $x_0$ if and only if $\delta\le\gd$, that is, $\theta_H\ge\theta_A+4\delta/\rho$. Some $\theta_H$ satisfies both this inequality and $\rho^2\theta_H\le6\sqrt3$ if and only if $\rho^2\theta_A+4\rho\delta\le6\sqrt3$, which requires $\rho\delta<3\sqrt3/2$ because $\theta_A>0$.

\emph{Part~(iv).} Since $\theta_H>\theta_A$, $N(x)=\gd\sech^2(\rho x/2)$ is strictly decreasing in $|x|$. The maximum in Theorem~\ref{thm:retention}(i) is therefore $\gd$, and the minimum in Theorem~\ref{thm:retention}(ii) is $\gd\sech^2(\rho x_0/2)$. Inserting $\gd=\rho(\theta_H-\theta_A)/4$ gives the two conditions.
\end{proof}

\begin{styledproposition}{Timing}{app:timing}
Let Assumptions~\ref{ass:stage}--\ref{ass:advantage} hold.
\begin{enumerate}[label=(\roman*)]
\item Let $\delta>\gd$ and $x_0<0$. The first period $T$ in which the AI agent is selected satisfies
\[
\frac{|x_0|}{\delta}<T\le\frac{|x_0|}{\delta-\gd}+1.
\]
\item In the linear--quadratic case, for every fixed $x_0<0$,
\[
\lim_{\delta\downarrow\gd}\ \sqrt{\delta-\gd}\;T=\frac{\pi}{\rho\sqrt{\gd}}.
\]
\item Let $0\le\delta<\gd$ and $0<x_0<\xh(\delta)$, with $\xh(0)=\infty$. The first period $T'$ in which the human agent is selected satisfies
\[
T'\le1+\int_0^{x_0}\frac{dx}{N(x)-\delta}.
\]
In the linear--quadratic case with $\delta=0$, the bound equals $1+x_0/(2\gd)+\sinh(\rho x_0)/(2\rho\gd)$.
\end{enumerate}
\end{styledproposition}

\begin{proof}
\emph{Part~(i).} By~\eqref{eq:law} and $0<N\le\gd$, $x_0+t(\delta-\gd)\le x_t<x_0+t\delta$ for $t\ge1$. The upper bound is positive only if $t>|x_0|/\delta$, and the lower bound is positive if $t>|x_0|/(\delta-\gd)$.

\emph{Part~(ii).} Let $\epsilon=\delta-\gd>0$ and $f(x)=\delta-N(x)=\epsilon+\gd\tanh^2(\rho x/2)$, so that $x_{t+1}-x_t=f(x_{t+1})$. On $(-\infty,0]$, $f$ is decreasing. For periods with $x_{t+1}\le0$, therefore, $\int_{x_t}^{x_{t+1}}dx/f(x)\le(x_{t+1}-x_t)/f(x_{t+1})=1$, and summing gives $T-1\ge\int_{x_0}^{x_{T-1}}dx/f(x)$. Since $x_{T-1}\le0<x_T$, we have $G(x_T)=x_{T-1}+\delta\le\delta$, so $x_T\le G^{-1}(\delta)=O(\epsilon)$ and $|x_{T-1}|\le f(x_T)=O(\epsilon)$. Since $f\ge\epsilon$, $\int_{x_{T-1}}^0dx/f(x)=O(1)$, and hence $T\ge\int_{x_0}^0dx/f(x)-O(1)$.

For an upper bound, fix $r\in(0,|x_0|)$ and let $m_r=\max_{[-r,0]}|f'|$, which does not depend on $\epsilon$ and tends to $0$ as $r\to0$. Periods with $x_t<-r$ raise the gap by at least $\gd\tanh^2(\rho r/2)$ each, except possibly the last of them, so their number is bounded independently of $\epsilon$. For periods with $-r\le x_t<x_{t+1}\le0$, $f(x_t)-f(x_{t+1})\le m_r(x_{t+1}-x_t)=m_rf(x_{t+1})$, so $\int_{x_t}^{x_{t+1}}dx/f(x)\ge f(x_{t+1})/f(x_t)\ge1/(1+m_r)$. Hence $T\le(1+m_r)\int_{-r}^0dx/f(x)+O(1)$. Substituting $x=\sqrt\epsilon\,w$ and using dominated convergence, for every $r>0$,
\[
\sqrt\epsilon\int_{-r}^0\frac{dx}{\epsilon+\gd\tanh^2(\rho x/2)}\ \longrightarrow\ \int_{-\infty}^0\frac{dw}{1+\gd\rho^2w^2/4}=\frac{\pi}{\rho\sqrt{\gd}},
\]
while the integral from $x_0$ to $-r$ stays bounded. Letting $\epsilon\to0$ and then $r\to0$ gives the limit.

\emph{Part~(iii).} On $[0,x_0]$, $N(x)-\delta$ is positive and decreasing. For periods with $x_{t+1}\ge0$, $x_t-x_{t+1}=N(x_{t+1})-\delta\ge N(x)-\delta$ for $x\in[x_{t+1},x_t]$, so $\int_{x_{t+1}}^{x_t}dx/[N(x)-\delta]\ge1$. The number of such periods is therefore at most $\int_0^{x_0}dx/[N(x)-\delta]$, and $T'$ exceeds it by at most one. In the linear--quadratic case with $\delta=0$, the integral is $(1/\gd)\int_0^{x_0}\cosh^2(\rho x/2)\,dx$.
\end{proof}

\begin{styledproposition}{One-Time Shocks}{app:shock}
Let Assumptions~\ref{ass:stage}--\ref{ass:advantage} hold with $0<\delta<\gd$, and let $x_0=-\xh$ and $G(x_1)=x_0+\delta+e$, with~\eqref{eq:law} for $t\ge1$. Then $\xh+\gd-\delta<2\xh$, and:
\begin{enumerate}[label=(\roman*)]
\item if $e\le\xh+\gd-\delta$, the AI agent is never selected;
\item if $\xh+\gd-\delta<e<2\xh$, the AI agent is selected for finitely many periods, after which the human role is sustained;
\item if $e\ge2\xh$, the AI agent is selected in every later period;
\item if a total of $e>0$ is instead added in equal parts over $m\ge e/(\gd-\delta)$ consecutive periods, the AI agent is never selected.
\end{enumerate}
In the linear--quadratic case, $2\xh=(4/\rho)\arcosh\sqrt{\gd/\delta}$.
\end{styledproposition}

\begin{proof}
Since $G(0)=\gd$, $G(\xh)=\xh+\delta$ and $G(x_1)=-\xh+\delta+e$, monotonicity of $G$ implies that $x_1\le0$ if and only if $e\le\xh+\gd-\delta$ and that $x_1<\xh$ if and only if $e<2\xh$. From $G(0)<G(\xh)$ we obtain $\gd<\xh+\delta$, hence $\xh+\gd-\delta<2\xh$. By the proof of Theorem~\ref{thm:longrun}(iii), a path with $x_1\le0$ never exceeds $0$, a path with $0<x_1<\xh$ decreases monotonically to $-\xh$, and a path with $x_1\ge\xh$ is nondecreasing. For~(iv), $m\ge e/(\gd-\delta)$ gives $\delta+e/m\le\gd$. If $x_t\le0$, then $G(x_{t+1})\le\delta+e/m\le\gd=G(0)$, so $x_{t+1}\le0$, during the $m$ periods and also afterwards, when nothing is added to $\delta$. Since $x_0=-\xh<0$, the claim follows by induction.
\end{proof}

\begin{styledproposition}{Cost Reduction}{app:growth}
Let Assumptions~\ref{ass:stage}--\ref{ass:advantage} hold with $0<\delta<\gd$, and suppose that the exogenous progress $\delta$ is entirely a fall in the AI agent's cost. On every path that converges to a steady state, the risk-adjusted cost of the selected agent falls by $\delta+r_A(\hat q)$ per period in the long run. On every path with $x_t\to\infty$, it falls by $\delta$ per period in the long run. In the linear--quadratic case, the two rates are $\delta\,\theta_H/(\theta_H-\theta_A)$ and $\delta$.
\end{styledproposition}

\begin{proof}
In period $t$, the human agent's cost falls by $r_H(q(x_t))$ and the AI agent's cost by $\delta+r_A(q(x_t))$. If $x_t$ converges to $-\xh$ or stays at $\xh$, then $q(x_t)\to\hat q$, and both agents' costs fall at the same rate in the limit, because $r_H(\hat q)=n(\hat q)+r_A(\hat q)=\delta+r_A(\hat q)$. If $x_t\to\infty$, then $q(x_t)\to0$ and $r_A(q(x_t))\to0$. In the linear--quadratic case, $n(\hat q)=\rho(\theta_H-\theta_A)\hat q=\delta$ gives $r_H(\hat q)=\rho\theta_H\hat q=\delta\theta_H/(\theta_H-\theta_A)$.
\end{proof}

\begin{styledproposition}{Depreciation}{app:depreciation}
Let Assumptions~\ref{ass:stage}--\ref{ass:advantage} hold with Assumption~\ref{ass:dynamics}(i) replaced by~\eqref{eq:depreciation}, and let $\delta>0$.
\begin{enumerate}[label=(\roman*)]
\item The AI agent is selected in every period $t>(\gd/d-b_0)/\delta$. Substitution is therefore permanent for every $d>0$.
\item If $\delta<\gd$ and $b_0<\gd$, the first period $T_d$ in which the AI agent is selected satisfies
\[
\lim_{d\to0}\,d\,T_d=\frac{\gd}{\delta}-1.
\]
\end{enumerate}
\end{styledproposition}

\begin{proof}
By Assumption~\ref{ass:advantage}, $0<N\le\gd$, so $0\le S_t\le\gd\sum_{s\ge0}(1-d)^s=\gd/d$ and $x_t\ge b_0+\delta t-\gd/d$, which proves~(i).

For (ii), $G(x_0)=b_0<\gd=G(0)$ gives $x_0<0$. Let $\underline x=\min\{x_0,-\xh(\delta)\}$. Then $x_t\ge\underline x$ for all $t$, by induction: $G(x_{t+1})=x_t+\delta+dS_t\ge\underline x+\delta\ge\underline x+N(\underline x)=G(\underline x)$, because $N(\underline x)\le\delta$.

\emph{Lower bound.} If $x_{t-1}\le0$ and $\delta+dS_{t-1}\le\gd$, then $G(x_t)\le\gd=G(0)$, so $x_t\le0$. Since $S_{t-1}=b_0+\delta(t-1)-x_{t-1}\le b_0+\delta(t-1)-\underline x$, this applies as long as $b_0+\delta(t-1)-\underline x\le(\gd-\delta)/d$. Hence $T_d\ge[(\gd-\delta)/d-b_0+\underline x]/\delta$ and $\liminf_{d\to0}d\,T_d\ge(\gd-\delta)/\delta$.

\emph{Upper bound.} Fix $\zeta>0$. As long as $x_t\le0$, $S_t=b_0+\delta t-x_t\ge b_0+\delta t$. For $t\ge t_\zeta=[(\gd-\delta+\zeta)/d-b_0]/\delta$, therefore, $x_{t+1}-x_t=\delta+dS_t-N(x_{t+1})\ge\zeta$, and the gap, which is at least $\underline x$, becomes positive after at most $|\underline x|/\zeta+1$ further periods. Hence $\limsup_{d\to0}d\,T_d\le(\gd-\delta+\zeta)/\delta$ for every $\zeta>0$.
\end{proof}

\begin{styledproposition}{Bounded Capacity}{app:capacity}
Let Assumption~\ref{ass:dynamics}(i)--(ii) hold, let the cost reductions of both sides be nonnegative, and let $y_0$ be the initial gap in period~$0$.
\begin{enumerate}[label=(\roman*)]
\item If the human side's total cost reduction over all periods cannot exceed $\bar R<\infty$ and $\delta>0$, the AI agent is selected in every period $t>(\bar R-y_0)/\delta$, whatever efforts the two sides choose.
\item In the linear--quadratic case under Assumptions~\ref{ass:stage}--\ref{ass:advantage} with $0<\delta<\gd$, suppose that the gap is at the stable steady state $-\xh(\delta)$. The human side then lowers its cost by $\delta\,\theta_H/(\theta_H-\theta_A)$ per period, so a remaining capacity $R$ lasts for $\lfloor R\,(\theta_H-\theta_A)/(\delta\,\theta_H)\rfloor$ complete periods.
\item Under Assumptions~\ref{ass:stage}--\ref{ass:advantage}, with no limit on accumulation, if exogenous AI progress ends after finitely many periods, the human role is sustained from every $x_0$.
\item If exogenous AI progress ends when the realized gap is $x>0$ and the human side can lower its cost by less than $x$ from then on, the AI agent is selected in every later period, whatever efforts the two sides choose.
\end{enumerate}
\end{styledproposition}

\begin{proof}
\emph{Part~(i).} The realized gap in period $t$ is $y_0+\delta t$ minus the human side's and plus the AI side's cumulative cost reductions. The latter are nonnegative, so the gap is at least $y_0+\delta t-\bar R$.

\emph{Part~(ii)} follows from the proof of Proposition~\ref{prop:growth}.

\emph{Part~(iii).} Once $\delta=0$, Theorem~\ref{thm:longrun}(iv) applies from the gap reached at that date.

\emph{Part~(iv).} From then on, the gap is at least $x$ minus the human side's further cost reductions, which is positive.
\end{proof}

\begin{styledproposition}{Withdrawal}{app:withdrawal}
Let Assumptions~\ref{ass:stage}--\ref{ass:advantage} hold with $0<\delta<\gd$, except that the human side makes no effort in any period after the first one in which the AI agent is selected, while the AI side continues to choose its best response. If $x_0\le0$, the path is the same as in Theorem~\ref{thm:longrun}(iii) and the human role is sustained. If $x_0>0$, the AI agent is selected in every period.
\end{styledproposition}

\begin{proof}
If $x_0\le0$, the path of~\eqref{eq:law} never becomes positive, by the proof of Theorem~\ref{thm:longrun}(iii), so the human side never withdraws. If $x_0>0$, the human side is passive from period $1$ on, and $x_{t+1}=x_t+\delta+h_A(u_{A,t+1})\ge x_t+\delta>0$.
\end{proof}

\begin{styledtheorem}{Recurring Shocks}{app:shocks}
Let Assumptions~\ref{ass:stage}--\ref{ass:advantage} hold with~\eqref{eq:law} replaced by~\eqref{eq:shocks}.
\begin{enumerate}[label=(\roman*)]
\item If $\delta+\bar\varepsilon\le\gd$ and $x_0\le0$, then almost surely the AI agent is never selected. If $\delta+\bar\varepsilon<\gd$, the human role is almost surely sustained from every $x_0<\xh(\delta+\bar\varepsilon)$.
\item If $\delta>0$ and $\delta+\bar\varepsilon>\gd$, then almost surely $x_t\to\infty$ and substitution is permanent, from every $x_0$.
\item If $\delta=0$, then almost surely the human agent is selected in infinitely many periods, from every $x_0$.
\end{enumerate}
\end{styledtheorem}

\begin{proof}
\emph{Part~(i).} If $x_t\le0$, then almost surely $G(x_{t+1})\le\delta+\bar\varepsilon\le\gd=G(0)$, so $x_{t+1}\le0$. For the second claim, let $\delta'=\delta+\bar\varepsilon<\gd$ and let $(z_t)$ be the path of~\eqref{eq:law} from $z_0=x_0$ with $\delta'$ in place of $\delta$. Since $G$ is increasing, induction gives $x_t\le z_t$ almost surely, and $z_t\to-\xh(\delta')<0$ by Theorem~\ref{thm:longrun}(iii).

\emph{Part~(ii).} \emph{Step 1: escape has positive probability.} Since $\delta+\bar\varepsilon>\gd$, there are $a,\pi_0>0$ with $\Pr(\delta+\varepsilon_t\ge\gd+a)\ge\pi_0$. In a period with such a shock, $x_{t+1}-x_t=\delta+\varepsilon_{t+1}-N(x_{t+1})\ge a$. Choose $\ell>0$ with $N(x)\le\delta/2$ for $|x|\ge\ell$. The random walk $Z_k=\sum_{i\le k}(\delta/2+\varepsilon_i)$ has positive drift, so $\inf_kZ_k>-\infty$ almost surely, and there is $c>0$ with $\Pr(\inf_{k\ge0}Z_k\ge-c)\ge\tfrac12$. Let $L=\ell+c$. If $x_t\ge L$ and the shocks after $t$ satisfy $\inf_kZ_k\ge-c$, then $x_{t+k}\ge L+Z_k$ for all $k$, by induction: for $z=L+Z_{k+1}\ge\ell$,
\[
G(z)\le z+\delta/2=L+Z_k+\delta+\varepsilon_{t+k+1}\le x_{t+k}+\delta+\varepsilon_{t+k+1}=G(x_{t+k+1}).
\]
Hence $x_{t+k}\to\infty$. From any $x_t\ge-\ell$, $j=\lceil(L+\ell)/a\rceil$ consecutive shocks of the above kind bring the gap to at least $L$. The probability $\psi(x)$ that the gap diverges to $\infty$ from $x$ therefore satisfies $\psi(x)\ge\pi_0^j/2$ for all $x\ge-\ell$.

\emph{Step 2: the gap returns.} Almost surely, $x_t\ge-\ell$ for infinitely many $t$. Otherwise, from some date on, $x_{t+1}\ge x_t+\delta/2+\varepsilon_{t+1}$, and the gap would diverge to $\infty$ by the law of large numbers, a contradiction.

\emph{Step 3: conclusion.} Let $\mathcal F_t$ be the information generated by the shocks up to $t$. By the Markov property and L\'evy's zero--one law, $\psi(x_t)=\Pr(x_s\to\infty\mid\mathcal F_t)$ converges almost surely to the indicator of $\{x_s\to\infty\}$. By Steps~1 and~2, $\psi(x_t)\ge\pi_0^j/2$ infinitely often, so the indicator equals $1$ almost surely.

\emph{Part~(iii).} With $\delta=0$ and $N\ge0$, \eqref{eq:shocks} gives $x_t\le x_0+\sum_{s\le t}\varepsilon_s$. The sum is a nondegenerate random walk with mean zero. Such a walk is recurrent, whether or not its steps have finite variance \citep{chung1951}, so its lower limit is $-\infty$ almost surely, and $x_t<0$ for infinitely many $t$.
\end{proof}

\begin{styledproposition}{Monotone Effects and One-Period Risk}{app:risk}
Let Assumptions~\ref{ass:stage}--\ref{ass:advantage} hold with~\eqref{eq:law} replaced by~\eqref{eq:shocks}.
\begin{enumerate}[label=(\roman*)]
\item For every realization of the shocks and every $t$, $x_t$ is nondecreasing in $x_0$ and $\delta$ and, in the linear--quadratic case with $\rho$ fixed, nonincreasing in $\theta_H$ and nondecreasing in $\theta_A$. Hence $T_{\mathrm{first}}$ and $T_{\mathrm{final}}$ are weakly larger if $\theta_H$ is higher or if $\theta_A$, $\delta$ or $x_0$ is lower.
\item If the shocks are Gaussian with standard deviation $\sigma$, the probability that the AI agent is selected in period $t+1$, given $x_t$, is $\Phi\big((x_t+\delta-\gd)/\sigma\big)$, where $\Phi$ is the standard normal distribution function.
\end{enumerate}
\end{styledproposition}

\begin{proof}
\emph{Part~(i).} By~\eqref{eq:shocks}, $x_{t+1}=G^{-1}(x_t+\delta+\varepsilon_{t+1})$. The right-hand side is increasing in $x_t$ and $\delta$. In the linear--quadratic case it is nonincreasing in $\theta_H$ and nondecreasing in $\theta_A$, because a pointwise larger $N$ raises $G$ and lowers $G^{-1}$. Induction on $t$ gives the claim for $x_t$, and the claims for the two dates follow.

\emph{Part~(ii).} The AI agent is selected if and only if $x_{t+1}>0$, that is, $x_t+\delta+\varepsilon_{t+1}>G(0)=\gd$.
\end{proof}

\begin{styledproposition}{Expected Duration}{app:duration}
Consider the linear--quadratic case with $\theta_H>\theta_A$ and shocks with variance $\sigma^2\in(0,\infty)$.
\begin{enumerate}[label=(\roman*)]
\item For $k=1,2,\dots$, let $x^{(k)}$ follow~\eqref{eq:shocks} from $x_0$ with $\delta$, $\theta_H$, $\theta_A$ and $\varepsilon_t$ replaced by $\delta/k$, $\theta_H/k$, $\theta_A/k$ and $\varepsilon_t/\sqrt k$. As $k\to\infty$, the process $s\mapsto x^{(k)}_{\lfloor ks\rfloor}$ converges in distribution in the Skorokhod space $D([0,S])$ with the $J_1$ topology, for every $S<\infty$, to the solution of
\begin{equation*}
dX_s=[\delta-N(X_s)]\,ds+\sigma\,d\mathcal W_s,\qquad X_0=x_0,
\tag{\ref{eq:sde}}
\end{equation*}
where $\mathcal W$ is a standard Brownian motion.
\item Let $\delta>0$ and $\tau_b=\inf\{s:X_s\ge b\}$ with $b>x_0$. Then
\[
\E\,\tau_b=\frac2{\sigma^2}\int_{x_0}^{b}\int_{-\infty}^{y}\exp\Big\{\frac2{\sigma^2}\,[U(y)-U(z)]\Big\}\,dz\,dy<\infty .
\]
\item Let $0<\delta<\gd$, $X_0=-\xh$, $\nu=\rho\delta\sqrt{1-\delta/\gd}$ and
\begin{equation*}
K=U(\xh)-U(-\xh)=\frac4\rho\left[\sqrt{\gd(\gd-\delta)}-\delta\arcosh\sqrt{\frac{\gd}{\delta}}\,\right]>0 .
\tag{\ref{eq:barrier}}
\end{equation*}
As $\sigma\to0$,
\[
\E\,\tau_0\sim\frac{\sqrt\pi\,\sigma}{(\gd-\delta)\sqrt\nu}\,e^{K/\sigma^2}
\qquad\text{and}\qquad
\E\,\tau_b\sim\frac{2\pi}\nu\,e^{2K/\sigma^2}\quad\text{for every }b>\xh .
\]
Moreover, $\partial K/\partial\gd=(4/\rho)\sqrt{1-\delta/\gd}$ and $\partial K/\partial\delta=-2\xh$.
\end{enumerate}
\end{styledproposition}

\begin{proof}
\emph{Part~(i).} The recursion is $x^{(k)}_j=x_0+\frac1k\sum_{i=1}^j[\delta-N(x^{(k)}_i)]+M^{(k)}_{j/k}$ with $M^{(k)}_s=k^{-1/2}\sum_{i\le ks}\varepsilon_i$. Let $\Psi$ map a path $w$ to the solution of $X_s=x_0+\int_0^s[\delta-N(X_v)]\,dv+w_s$. Since $N$ is bounded and Lipschitz continuous, $\Psi$ is Lipschitz continuous in the supremum norm on compact intervals, by Gronwall's inequality. The process $X^{(k)}_s=x^{(k)}_{\lfloor ks\rfloor}$ satisfies the same integral equation with $w=M^{(k)}$ up to an error of order $1/k$, because the sum over $i=1,\dots,j$ and the integral, which corresponds to the sum over $i=0,\dots,j-1$, differ only by boundary terms. Hence $X^{(k)}-\Psi(M^{(k)})\to0$ uniformly on compact intervals. By Donsker's theorem, $M^{(k)}$ converges in distribution to $\sigma\mathcal W$ in $D([0,S])$ with the $J_1$ topology, for every $S<\infty$. The limit has continuous paths, and at a continuous path $J_1$ convergence is the same as uniform convergence, so $\Psi$ is continuous there. The claim follows from the continuous mapping theorem.

\emph{Part~(ii).} Let $V(x)$ denote the right-hand side with $x_0$ replaced by $x$. Differentiation shows that $\tfrac12\sigma^2V''+(\delta-N)V'=-1$ on $(-\infty,b]$ with $V(b)=0$; see also \citet[Chapter~15]{karlin1981}. Since $U'(z)\to-\delta<0$ as $z\to-\infty$, $V'$ is bounded. By It\^o's formula, $\E[s\wedge\tau_b]=V(x_0)-\E V(X_{s\wedge\tau_b})\le V(x_0)$, so $\E\tau_b\le V(x_0)<\infty$. Moreover, $0\le V(X_{s\wedge\tau_b})\le C\,(1+\sup_{v\le\tau_b}|X_v|)$ for a constant $C$, and the supremum is integrable because the drift is bounded, $\E\tau_b<\infty$ and $\E\sup_{v\le\tau_b}|\mathcal W_v|\le C'(\E\tau_b)^{1/2}$ for a constant $C'$. By dominated convergence, $\E V(X_{s\wedge\tau_b})\to V(b)=0$ as $s\to\infty$, so $\E\tau_b=V(x_0)$.

\emph{Part~(iii).} The function $U$ is odd, increasing on $[-\xh,\xh]$ and decreasing elsewhere, with $U''(\pm\xh)=N'(\pm\xh)=\mp\nu$, because $N'(x)=-\rho N(x)\tanh(\rho x/2)$ and $\tanh(\rho\xh/2)=\sqrt{1-\delta/\gd}$. We apply Laplace's method to the integral in~(ii) with $x_0=-\xh$. For $b>\xh$, the exponent $U(y)-U(z)$ has a unique maximum $K$ on $\{z\le y\le b,\ y\ge-\xh\}$, at the interior point $(z,y)=(-\xh,\xh)$, with second-order expansion $K-\tfrac\nu2(z+\xh)^2-\tfrac\nu2(y-\xh)^2$. The integral is therefore asymptotic to $(\pi\sigma^2/\nu)\,e^{2K/\sigma^2}$, and multiplication by $2/\sigma^2$ gives the second expression. For $b=0$, the maximum is $U(0)-U(-\xh)=K/2$, attained at $(z,y)=(-\xh,0)$ on the boundary, where $U'(0)=\gd-\delta>0$. The integral over $z$ contributes $\sigma\sqrt{\pi/\nu}$ and the integral over $y$ contributes $\sigma^2/[2(\gd-\delta)]$, which gives the first expression. The formula for $K$ follows from~\eqref{eq:potential} and~\eqref{eq:xhat}. Since $U'(\xh)=0$, the envelope theorem gives $\partial K/\partial\gd=(4/\rho)\tanh(\rho\xh/2)$ and $\partial K/\partial\delta=-2\xh$.
\end{proof}

\begin{styledcorollary}{Return and Final Loss}{app:return}
Consider the diffusion~\eqref{eq:sde} with $\delta>0$.
\begin{enumerate}[label=(\roman*)]
\item From $X_0=x\ge0$, the gap ever returns to zero with probability
\begin{equation*}
\chi(x)=\frac{\int_x^\infty e^{2U(z)/\sigma^2}\,dz}{\int_0^\infty e^{2U(z)/\sigma^2}\,dz}.
\tag{\ref{eq:return}}
\end{equation*}
If $\delta<\gd$, then, as $\sigma\to0$, $\chi(x)\to1$ for $0\le x<\xh$, $\chi(\xh)\to\tfrac12$ and $\chi(x)\to0$ for $x>\xh$.
\item Let $X_0=x_0\le0$, let $\tau_{\mathrm{final}}=\sup\{s:X_s\le0\}$, the last time at which the human agent is selected, be the date of the final loss of the task, and set $\chi(x)=1$ for $x<0$. Then
\[
\E\,\tau_{\mathrm{final}}=\frac2{\sigma^2}\int_{x_0}^{\infty}\int_{-\infty}^{y}\chi(z)\exp\Big\{\frac2{\sigma^2}\,[U(y)-U(z)]\Big\}\,dz\,dy<\infty .
\]
If $\delta<\gd$ and $x_0=-\xh$, then $\E\,\tau_{\mathrm{final}}\sim(2\pi/\nu)\,e^{2K/\sigma^2}$ as $\sigma\to0$.
\end{enumerate}
\end{styledcorollary}

\begin{proof}
Since $U(z)+\delta z$ is bounded and $\delta>0$, $e^{2U(z)/\sigma^2}$ is integrable at $+\infty$ but not at $-\infty$. Hence $X_s\to\infty$ almost surely \citep[Chapter~15]{karlin1981}, and $\tau_{\mathrm{final}}<\infty$.

\emph{Part~(i).} The function $\chi$ is bounded on $[0,\infty)$, with $\chi(0)=1$, $\chi(x)\to0$ as $x\to\infty$ and $\tfrac12\sigma^2\chi''+(\delta-N)\chi'=0$. By It\^o's formula, $\chi(X)$ stopped at the first visit to zero is a bounded martingale, and optional stopping gives the claim. As $\sigma\to0$, the mass of $e^{2U(z)/\sigma^2}$ on $[0,\infty)$ concentrates at the maximizer $\xh$ of $U$. By Laplace's method, each side of $\xh$ contributes $\tfrac12\sigma\sqrt{\pi/\nu}\;e^{2U(\xh)/\sigma^2}$ to leading order, which gives the three limits.

\emph{Part~(ii).} By the Markov property, $\Pr(\tau_{\mathrm{final}}>s)=\E\,\chi(X_s)$, so $\E\,\tau_{\mathrm{final}}=\E\int_0^\infty\chi(X_s)\,ds$. The argument in the proof of Proposition~\ref{prop:duration}(ii), with $-1$ on the right-hand side of the differential equation replaced by $-\chi$, gives
\[
\E\int_0^{\tau_b}\chi(X_s)\,ds=\frac2{\sigma^2}\int_{x_0}^{b}\int_{-\infty}^{y}\chi(z)\exp\Big\{\frac2{\sigma^2}\,[U(y)-U(z)]\Big\}\,dz\,dy ,
\]
and monotone convergence as $b\to\infty$ gives the formula. The integral is finite. For $y\ge z\ge0$, $U(y)-U(z)\le2\gd/\rho-\delta(y-z)$, so $\chi(z)\le C\,e^{2U(z)/\sigma^2}$ for $z\ge0$ and a constant $C$, and the inner integral is at most $C'(1+y)\,e^{2U(y)/\sigma^2}$ for $y\ge0$ and a constant $C'$, which is integrable.

For the asymptotics, let $x_0=-\xh$. The region $z\le0$, on which $\chi=1$, contributes $(\pi\sigma^2/\nu)\,e^{2K/\sigma^2}$ to the double integral to leading order, as in the proof of Proposition~\ref{prop:duration}(iii). The region $z\ge0$ contributes
\[
\int_0^\infty\chi(z)\int_z^\infty\exp\Big\{\frac2{\sigma^2}\,[U(y)-U(z)]\Big\}\,dy\,dz .
\]
Choose $y_1>\xh$ with $U'(y)\le-\delta/2$ for $y\ge y_1$. For $0\le z\le\xh$, $U(y)-U(z)\le U(\xh)-U(0)=K/2$ for every $y\ge z$. The part of the inner integral over $y\le y_1$ is therefore at most $y_1e^{K/\sigma^2}$, and the part over $y\ge y_1$ is at most $e^{K/\sigma^2}\int_{y_1}^\infty e^{-\delta(y-y_1)/\sigma^2}\,dy=(\sigma^2/\delta)\,e^{K/\sigma^2}$. For $z\ge\xh$, where $U$ is decreasing, the same division shows that the inner integral is at most $y_1+\sigma^2/\delta$. The integral $\int_{\xh}^\infty\chi(z)\,dz$ is also bounded as $\sigma\to0$, because $\chi\le1$ and, for $z\ge y_1$, $\chi(z)\le(\sigma^2/\delta)\,e^{-\delta(z-y_1)/\sigma^2}/(y_1-\xh)$. The region $z\ge0$ therefore contributes at most a multiple of $e^{K/\sigma^2}$, which is of smaller order. Multiplication by $2/\sigma^2$ gives the claim.
\end{proof}

\begin{proof}[Proof of the bound under withdrawal in Section~\ref{sec:duration}]
Suppose that the human side makes no effort after $\tau_0$, so that the drift of the gap is then $\delta+r_A(q(X_s))$. By the strong Markov property, $\mathcal W'_s=\mathcal W_{\tau_0+s}-\mathcal W_{\tau_0}$ is a standard Brownian motion. Since $X_{\tau_0}=0$ and $r_A\ge0$,
\[
X_{\tau_0+s}=\delta s+\sigma\mathcal W'_s+\int_0^sr_A\big(q(X_{\tau_0+v})\big)\,dv\ \ge\ Y_s:=\delta s+\sigma\mathcal W'_s .
\]
The human agent is therefore selected for the last time no later than the last visit of $Y$ to $(-\infty,0]$. From $Y_s=y>0$, $Y$ returns to zero with probability $e^{-2\delta y/\sigma^2}$, so the probability of a visit after time $s$ is $\Phi(-\delta\sqrt s/\sigma)+\E[e^{-2\delta Y_s/\sigma^2};Y_s>0]=2\Phi(-\delta\sqrt s/\sigma)$. Its integral over $s\ge0$ is $\sigma^2/\delta^2$.
\end{proof}

\section{Appendix: Adjustment and Foresight}
\label{app:foresight}

This appendix states and proves the results that Section~\ref{sec:foresight} summarizes.

\subsection{Adjustment Within a Period}
\label{sec:adjustment}

Assumption~\ref{ass:dynamics}(iv) treats each period as long enough for efforts to settle at the stage equilibrium. This subsection asks when they do. Lemma~\ref{lem:stage} shows that the equilibrium exists and is unique, and HAT also establishes local stability of its cost-minimizing allocation under small perturbations that preserve the strict ordering of risk-adjusted costs (Theorem~15 there). Neither result specifies an adjustment process, and uniqueness alone does not imply that displaced efforts return to equilibrium. Throughout this subsection, fix an initial gap $y$, let $u^*=(u_H^*,u_A^*)$ be the stage equilibrium, and let $BR_H(u_A)$ and $BR_A(u_H)$ denote the best responses.

\subsubsection{Gradual Adjustment}

Consider two adjustment processes in continuous time $s\ge0$, with adjustment speeds $\alpha_H,\alpha_A>0$. Under \emph{marginal adjustment}, each side changes its effort in proportion to its marginal payoff,
\begin{equation}
\dot u_i=\alpha_i\,\frac{\partial\Pi_i}{\partial u_i},
\label{eq:marginal}
\end{equation}
except that $\dot u_i=0$ when this would take $u_i$ outside $U_i$. This is a projected dynamical system on the rectangle $U_H\times U_A$ \citep{dupuis1993}. Under \emph{best-response adjustment}, each side moves toward its current best response,
\begin{equation}
\dot u_H=\alpha_H\,[BR_H(u_A)-u_H],\qquad \dot u_A=\alpha_A\,[BR_A(u_H)-u_A].
\label{eq:br}
\end{equation}

\begin{styledtheorem}{Gradual Adjustment}{gradual}
Let payoffs be twice continuously differentiable, and suppose that, for some $m>0$, $\partial^2\Pi_i/\partial u_i^2\le-m$ on $U_H\times U_A$ for $i=H,A$. In the linear--quadratic case, this holds if $\rho^2\max\{\theta_H,\theta_A\}<6\sqrt3$.
\begin{enumerate}[label=(\roman*)]
\item Under marginal adjustment, efforts converge to $u^*$ from every initial effort pair, and
\[
\sum_{i}\frac{(u_i(s)-u_i^*)^2}{\alpha_iB_i}\le e^{-2m\min\{\alpha_H,\alpha_A\}s}\sum_i\frac{(u_i(0)-u_i^*)^2}{\alpha_iB_i}.
\]
\item Under best-response adjustment, efforts converge to $u^*$ from every initial effort pair, and there is a constant $C$ such that, for all initial effort pairs,
\[
\sum_i(u_i(s)-u_i^*)^2\le C\,e^{-\min\{\alpha_H,\alpha_A\}s}.
\]
\end{enumerate}
Both statements hold for all adjustment speeds.
\end{styledtheorem}

\begin{proof}
In the linear--quadratic case,
\[
\frac{\partial^2\Pi_H}{\partial u_H^2}=c_H\{\rho^2\theta_H\,q(x)[1-2p(x)]-1\},\qquad \frac{\partial^2\Pi_A}{\partial u_A^2}=-c_A\{\rho^2\theta_A\,q(x)[1-2p(x)]+1\}.
\]
Since $|q(x)[1-2p(x)]|\le1/(6\sqrt3)$, the curvature condition holds with $m=\min_ic_i\,[1-\rho^2\theta_i/(6\sqrt3)]$.

\emph{Part~(i).} Marginal payoffs are Lipschitz continuous on the rectangle, so the projected system has a unique, absolutely continuous solution from every initial effort pair \citep{dupuis1993}. With $\Lambda$ from~\eqref{eq:W}, $\partial\Pi_H/\partial u_H=B_H\,\partial\Lambda/\partial u_H$ and $\partial\Pi_A/\partial u_A=-B_A\,\partial\Lambda/\partial u_A$. By assumption, $\Lambda$ is strongly concave in $u_H$ with modulus $m/B_H$ and strongly convex in $u_A$ with modulus $m/B_A$. Let $\Delta_i=u_i-u_i^*$ and $L=\tfrac12\sum_i\Delta_i^2/(\alpha_iB_i)$. When $\dot u_i$ is set to zero at a bound of $U_i$, $\Delta_i\,\partial\Pi_i/\partial u_i\ge0$, so for almost every~$s$
\[
\dot L\le\Delta_H\frac{\partial\Lambda}{\partial u_H}-\Delta_A\frac{\partial\Lambda}{\partial u_A}.
\]
By concavity in $u_H$ and convexity in $u_A$, the right-hand side is at most
\[
\Big[\Lambda(u)-\Lambda(u_H^*,u_A)-\frac{m\Delta_H^2}{2B_H}\Big]+\Big[\Lambda(u_H,u_A^*)-\Lambda(u)-\frac{m\Delta_A^2}{2B_A}\Big].
\]
Since $u^*$ is a saddle point, $\Lambda(u_H,u_A^*)\le \Lambda(u^*)-m\Delta_H^2/(2B_H)$ and $\Lambda(u_H^*,u_A)\ge \Lambda(u^*)+m\Delta_A^2/(2B_A)$. Hence $\dot L\le-m\sum_i\Delta_i^2/B_i\le-2m\min\{\alpha_H,\alpha_A\}L$, and the bound follows.

\emph{Part~(ii).} Strong concavity and bounded cross derivatives make best responses Lipschitz continuous, so~\eqref{eq:br} has a unique solution from every initial effort pair, and the solution stays in the rectangle because best responses do. Let
\[
\overline\Lambda(u_A)=\max_{v\in U_H}\Lambda(v,u_A),\qquad \underline\Lambda(u_H)=\min_{v\in U_A}\Lambda(u_H,v),\qquad \Lambda^*=\Lambda(u^*).
\]
Then $\underline\Lambda\le\Lambda^*\le\overline\Lambda$, and the weighted duality gap
\[
\Gamma(u)=\frac{\overline\Lambda(u_A)-\Lambda^*}{\alpha_A}+\frac{\Lambda^*-\underline\Lambda(u_H)}{\alpha_H}
\]
is nonnegative. Write $b_H=BR_H(u_A)$, $b_A=BR_A(u_H)$ and $w=\Lambda(b_H,b_A)$. By the envelope theorem and convexity of $\Lambda$ in $u_A$,
\[
\frac{d\overline\Lambda}{ds}=\alpha_A\,\frac{\partial\Lambda}{\partial u_A}(b_H,u_A)\,(b_A-u_A)\le\alpha_A\,[w-\overline\Lambda(u_A)],
\]
and likewise $d\underline\Lambda/ds\ge\alpha_H\,[w-\underline\Lambda(u_H)]$ by concavity in $u_H$. Hence
\[
\dot\Gamma\le-\big[\overline\Lambda(u_A)-\underline\Lambda(u_H)\big]\le-\min\{\alpha_H,\alpha_A\}\,\Gamma .
\]
The inequalities at the end of part~(i) give $\overline\Lambda(u_A)\ge\Lambda(u_H^*,u_A)\ge\Lambda^*+m\Delta_A^2/(2B_A)$ and $\underline\Lambda(u_H)\le\Lambda(u_H,u_A^*)\le\Lambda^*-m\Delta_H^2/(2B_H)$, so $\Gamma\ge\tfrac m2\sum_i\Delta_i^2/(\alpha_iB_i)$. Since $\Gamma$ is bounded on the rectangle, the stated bound follows.
\end{proof}

\noindent
\textbf{Interpretation.} The result reflects the structure of the contest. One side's gain in selection prospects is the other side's loss. Dividing each side's payoff by its stakes, and adding the rival's effort cost relative to the rival's stakes, changes no best response and makes the two payoffs sum to one. The effort game therefore has the best responses of a zero-sum game (Corollary~8 in HAT), in the sense of the strategically zero-sum games of \citet{moulin1978}. In such games one side's response to a disturbance works against the other's, and gradual adjustment brings efforts back. Part~(i) is close to the stability theorem of \citet{rosen1965} for concave games and to results on projected systems \citep{zhang1995}; it allows arbitrary speeds and gives an explicit rate. For equal speeds, convergence of best-response adjustment in concave--convex zero-sum games is due to \citet{hofbauer2006}. The proof of part~(ii) extends their Lyapunov function, the duality gap, to unequal speeds by weighting its two parts, as \citet{sayin2022} do for zero-sum stochastic games with finitely many actions. For Tullock contests, \citet{elkind2024} prove convergence at a common speed and leave constant unequal speeds open. Part~(ii) concerns our difference-form contest and does not settle that question.

\subsubsection{Discrete Adjustment and Overreaction}

Organizations often revise efforts at intervals, for example in annual plans. Suppose that revisions occur at dates $k=0,1,2,\dots$ within the period and that each side moves a fraction $\eta\in(0,1]$ of the way to its best response:
\begin{equation}
u_{H}^{k+1}=(1-\eta)\,u_{H}^{k}+\eta\,BR_H(u_{A}^{k}),\qquad
u_{A}^{k+1}=(1-\eta)\,u_{A}^{k}+\eta\,BR_A(u_{H}^{k}).
\label{eq:damped}
\end{equation}
With $\eta=1$, both sides re-optimize fully and simultaneously.

\begin{styledtheorem}{Discrete Adjustment}{discrete}
Consider the linear--quadratic case with $\rho^2\max\{\theta_H,\theta_A\}<6\sqrt3$, and let $\tilde\theta_i=\rho^2\theta_i/(6\sqrt3)\in(0,1)$. Let $x^*$ be the realized gap at the stage equilibrium, $\varsigma=q(x^*)\,[1-2p(x^*)]$, and
\begin{equation}
\omega^2=\frac{\rho^4\theta_H\theta_A\,\varsigma^2}{(1-\rho^2\theta_H\varsigma)(1+\rho^2\theta_A\varsigma)}.
\label{eq:omega}
\end{equation}
\begin{enumerate}[label=(\roman*)]
\item The equilibrium is locally asymptotically stable under~\eqref{eq:damped} if $\eta\,(1+\omega^2)<2$, and it is unstable if $\eta\,(1+\omega^2)>2$.
\item The maximum of $\omega^2$ over all initial gaps is
\[
\bar\omega^2=\frac{\tilde\theta_H\tilde\theta_A}{(1-\max\{\tilde\theta_H,\tilde\theta_A\})(1+\min\{\tilde\theta_H,\tilde\theta_A\})}.
\]
Hence the equilibrium is locally asymptotically stable at every initial gap if $\eta\,(1+\bar\omega^2)<2$.
\item If $\rho^2(\theta_H+\theta_A)<6\sqrt3$, efforts converge to the equilibrium from every initial effort pair, at every initial gap and for every $\eta\in(0,1]$.
\item If $\omega^2>1$, simultaneous full re-optimization ($\eta=1$) has a cycle of period four.
\end{enumerate}
\end{styledtheorem}

\begin{proof}
It is convenient to work with cost reductions $R_i=\kappa_iu_i$, which follow the same damped recursion. By Lemma~\ref{lem:stage}, best responses are interior and solve $R_H=\rho\theta_Hq(y-R_H+R_A)$ and $R_A=\rho\theta_Aq(y-R_H+R_A)$. Let $\varsigma(x)=q(x)[1-2p(x)]$, so that $q'(x)=-\rho\,\varsigma(x)$ and $|\varsigma(x)|\le1/(6\sqrt3)$, with both bounds attained. Implicit differentiation gives
\begin{equation}
\frac{dR_H}{dR_A}=-\frac{\rho^2\theta_H\varsigma}{1-\rho^2\theta_H\varsigma},\qquad
\frac{dR_A}{dR_H}=\frac{\rho^2\theta_A\varsigma}{1+\rho^2\theta_A\varsigma},
\label{eq:slopes}
\end{equation}
where the denominators are positive and $\varsigma$ is evaluated at the realized gap under the best response. At the equilibrium, the product of the two slopes is $-\omega^2$.

\emph{Part~(i).} The Jacobian of~\eqref{eq:damped} at the equilibrium has equal diagonal entries $1-\eta$ and off-diagonal entries with product $-\eta^2\omega^2$. Its eigenvalues are $1-\eta\pm i\eta\omega$, with squared modulus $1-2\eta+\eta^2(1+\omega^2)$, which is smaller than $1$ if $\eta(1+\omega^2)<2$ and larger than $1$ if $\eta(1+\omega^2)>2$.

\emph{Part~(ii).} Let $a=\rho^2\theta_H$ and $b=\rho^2\theta_A$. For $0<\varsigma\le1/(6\sqrt3)$, the derivative of $\varsigma^2/[(1-a\varsigma)(1+b\varsigma)]$ has the sign of $2+(b-a)\varsigma>0$, and the case $\varsigma<0$ is symmetric with $a$ and $b$ interchanged. Hence $\omega^2$ is increasing in $|\varsigma|$ on each side of zero, and its maximum is attained at $|\varsigma|=1/(6\sqrt3)$, where it equals the larger of $\tilde\theta_H\tilde\theta_A/[(1-\tilde\theta_H)(1+\tilde\theta_A)]$ and $\tilde\theta_H\tilde\theta_A/[(1+\tilde\theta_H)(1-\tilde\theta_A)]$. This is $\bar\omega^2$. It is attained at some initial gap because, by Lemma~\ref{lem:stage}, the realized gap takes every real value.

\emph{Part~(iii).} By~\eqref{eq:slopes}, the best responses in terms of cost reductions have Lipschitz constants $\ell_i=\tilde\theta_i/(1-\tilde\theta_i)$, and $\ell_H\ell_A<1$ if and only if $\tilde\theta_H+\tilde\theta_A<1$. In the norm $\|(R_H,R_A)\|=\max\{|R_H|/\sqrt{\ell_H},\,|R_A|/\sqrt{\ell_A}\}$, the map~\eqref{eq:damped} is a contraction with factor $1-\eta\,(1-\sqrt{\ell_H\ell_A})<1$, whose fixed point is the equilibrium.

\emph{Part~(iv).} Let $\mathcal T$ map $R_H\in[0,\rho\theta_H/4]$ to the human side's best response to the AI side's best response to $R_H$. It is continuous, its only fixed point is the equilibrium value $R_H^*$, and $\mathcal T'(R_H^*)=-\omega^2<-1$. Hence $(\mathcal T^2)'(R_H^*)=\omega^4>1$, so $\mathcal T^2(R)<R$ for $R$ slightly below $R_H^*$, whereas $\mathcal T^2(0)>0$ because best responses are positive. By continuity, $\mathcal T^2$ has a fixed point $R'\in(0,R_H^*)$, and $R''=\mathcal T(R')\neq R'$. Let $R_A'$ and $R_A''$ be the AI side's best responses to $R'$ and $R''$. The human side's best responses to $R_A'$ and $R_A''$ are $R''$ and $R'$, which differ, so $R_A'\neq R_A''$. Starting from $(R',R_A')$, simultaneous full re-optimization visits $(R'',R_A')$, $(R'',R_A'')$ and $(R',R_A'')$ and returns to $(R',R_A')$. These four pairs are distinct.
\end{proof}

\noindent
\textbf{Interpretation.} A unique equilibrium can therefore fail to be reached when both sides overreact to each other. Part~(i) limits the size of each revision: the more strongly best responses react at the equilibrium, as measured by $\omega^2$, the smaller the share of the distance to the best response that each side can safely close at once. At equality, the eigenvalues of the linearized process have modulus one, and the linearization alone does not determine stability. Stability conditions of this kind are known for oligopoly \citep{fisher1961} and for rent-seeking contests \citep{xu1999}. Part~(iii) gives a simple sufficient condition for convergence at any speed. It replaces the maximum of the two adaptation indices in the existence condition by their sum. The running example satisfies it, since $\rho^2(\theta_H+\theta_A)=10<6\sqrt3\approx10.39$. If instead both indices equal $10$, with $\rho=\kappa_i=c_i=1$ and $\bar u_H=\bar u_A=3$, the equilibrium is still unique, but at $y\approx1.317$ we have $\omega^2\approx12.5$. Iterated numerically, full re-optimization then settles into a cycle of period four through the effort pairs $(2.50,1.11)$, $(2.50,2.07)$, $(0.50,2.07)$ and $(0.50,1.11)$. The equilibrium is locally stable if each side closes less than about 15\% of the distance to its best response at each revision and unstable if each side closes more. Part~(iv) shows that such a cycle exists, not that other paths converge to it. Its proof uses the link between cycles of the composed best response and cycles under simultaneous moves \citep{bischi2000}.

\subsection{Patient Decision Makers}
\label{sec:patience}

Decision makers who look beyond the current period value a cost reduction more, because it also helps in later contests. We study this effect in open-loop equilibria, in which each side commits to a sequence of efforts \citep{dockner2000}. Such equilibria have been studied for contests in which efforts or investments build up assets or human capital \citep{grossmann2011,keskin2019}.

\begin{styledproposition}{Patience}{patience}
Consider the linear--quadratic case with $\theta_H>\theta_A$, and replace Assumption~\ref{ass:dynamics}(iv) as follows: before period~$1$, each side $i$ chooses its efforts in all periods $t\ge1$ to maximize $\sum_{t\ge1}\beta^{t-1}\Pi_{i,t}$ with $\beta\in(0,1)$, taking the other side's sequence as given. In parts~(i)--(iii), let $\bar u_i>\rho B_i\kappa_i/[4c_i(1-\beta)]$ for $i=H,A$, so that the effort caps do not bind.
\begin{enumerate}[label=(\roman*)]
\item If the realized gap is constant at $x_0$ along an open-loop Nash equilibrium, then both sides' efforts are constant, with $\kappa_iu_i=\rho\theta_iq(x_0)/(1-\beta)$, and
\begin{equation}
\delta=\frac{\gd}{1-\beta}\,\sech^2(\rho x_0/2).
\label{eq:patientgap}
\end{equation}
\item Conversely, if $\delta$ and $x_0$ satisfy~\eqref{eq:patientgap}, these efforts keep the gap at $x_0$, and they form an open-loop Nash equilibrium if
\begin{equation}
\rho^2\theta_H\,M(x_0)\le\big(1-\sqrt\beta\big)^2\quad\text{and}\quad\rho^2\theta_A\,M(-x_0)\le\big(1-\sqrt\beta\big)^2,
\label{eq:patience}
\end{equation}
where
\[
M(x)=\sup_{v\neq0}\frac{2\,[\,p(x-v)-p(x)-\rho q(x)v\,]}{(\rho v)^2}\le\frac1{6\sqrt3}.
\]
\item If $\rho^2\max\{\theta_H,\theta_A\}\le6\sqrt3\,(1-\sqrt\beta)^2$, then~\eqref{eq:patience} holds for every $x_0$. In that case, an open-loop Nash equilibrium with a constant gap in which the human agent is selected in every period exists, for some $x_0$, if and only if $0<\delta\le\gd/(1-\beta)$.
\item Let $\delta>0$. If $\beta$ is close enough to $1$, no open-loop Nash equilibrium in which both sides' efforts stay below their caps has a constant gap. If the caps do not vary with $\beta$, the same is true as soon as one side's efforts stay below its cap. Any constant gap then requires maximum effort by both sides in every period, and hence $\kappa_H\bar u_H-\kappa_A\bar u_A=\delta$.
\end{enumerate}
\end{styledproposition}

\begin{proof}
Let $R_{i,t}=\kappa_iu_{i,t}$. If side $i$ lowers its own cost by a further $v$ in total, its selection prospects are $p(x_0-v)$ for $i=H$ and $1-p(x_0+v)=p(-x_0-v)$ for $i=A$. In both cases they have the form $p(z-v)$, with $z=x_0$ or $z=-x_0$, and slope $\rho q(z)=\rho q(x_0)$ in $v$ at $v=0$.

\emph{Part~(i).} Along an equilibrium with constant gap $x_0$, the derivative of side $i$'s discounted payoff with respect to $R_{i,t}$ is $\beta^{t-1}B_i\,[\rho q(x_0)/(1-\beta)-R_{i,t}/\theta_i]$. It is positive at $R_{i,t}=0$ and, by the condition on $\bar u_i$, negative at $R_{i,t}=\kappa_i\bar u_i$. Since $\beta>0$, equilibrium efforts are therefore interior in every period and satisfy
\begin{equation}
R_{i,t}=R_i:=\frac{\rho\theta_iq(x_0)}{1-\beta}.
\label{eq:foc}
\end{equation}
The gap is constant only if $R_H-R_A=\delta$, that is, $\rho(\theta_H-\theta_A)q(x_0)=(1-\beta)\delta$, which is~\eqref{eq:patientgap}.

\emph{Part~(ii).} By~\eqref{eq:patientgap}, $R_H-R_A=\delta$, so the reductions $R_i$ keep the gap at $x_0$, and they are feasible by the condition on $\bar u_i$. Suppose that side $i$ deviates to $R_i+r_t$ in periods $t\ge1$, and let $v_t=\sum_{s\le t}r_s$. Since $R_i/\theta_i=\rho q(z)/(1-\beta)$ and $\sum_t\beta^{t-1}r_t=(1-\beta)\sum_t\beta^{t-1}v_t$, the change in its discounted payoff, divided by $B_i$, is
\begin{align*}
&\sum_{t\ge1}\beta^{t-1}\Big[p(z-v_t)-p(z)-\frac{(R_i+r_t)^2-R_i^2}{2\theta_i}\Big]\\
&\qquad=\sum_{t\ge1}\beta^{t-1}\Big[p(z-v_t)-p(z)-\rho q(z)v_t-\frac{r_t^2}{2\theta_i}\Big]
\le\frac12\sum_{t\ge1}\beta^{t-1}\Big[\rho^2M(z)\,v_t^2-\frac{r_t^2}{\theta_i}\Big].
\end{align*}
Since $\beta^{(t-1)/2}|v_t|\le\sum_{s\le t}\beta^{(t-s)/2}\,\beta^{(s-1)/2}|r_s|$, Young's inequality for convolutions with the sequence $\beta^{k/2}$, $k\ge0$, whose sum is $1/(1-\sqrt\beta)$, gives $\sum_t\beta^{t-1}v_t^2\le(1-\sqrt\beta)^{-2}\sum_t\beta^{t-1}r_t^2$. By~\eqref{eq:patience}, the change is not positive, so no deviation pays. The bound on $M$ holds because $v\mapsto p(x-v)$ has second derivative $\rho^2q\,(1-2p)\le\rho^2/(6\sqrt3)$, evaluated at $x-v$.

\emph{Part~(iii).} The first claim follows from the bound on $M$. For the second, the human agent is selected in every period if and only if $x_0\le0$, and $\sech^2(\rho x_0/2)$ takes every value in $(0,1]$ for $x_0\le0$.

\emph{Part~(iv).} Suppose that the gap is constant at $x_0$ along an open-loop Nash equilibrium. When the caps can bind, the derivative in~(i) implies that side $i$'s reduction is $R_i=\min\{\rho\theta_iq(x_0)/(1-\beta),\,\kappa_i\bar u_i\}$ in every period, and again $R_H-R_A=\delta$. Suppose that $R_i<\kappa_i\bar u_i$ for at least one side. As $\beta\to1$, $q(x_0)$ then tends to zero, whereas $R_H$ and $R_A$ stay bounded away from zero. Indeed, if both reductions are below their caps, then $R_i=\theta_i\delta/(\theta_H-\theta_A)$ and $\rho q(x_0)=(1-\beta)\,\delta/(\theta_H-\theta_A)$, whatever the caps are. If only one of them is and the caps are fixed, then $\rho q(x_0)<(1-\beta)\max_i\kappa_i\bar u_i/\theta_i$. Moreover, $R_H\ge\delta$ implies $\rho q(x_0)/(1-\beta)\ge\delta/\theta_H$, and hence $R_A\ge\min\{\theta_A\delta/\theta_H,\,\kappa_A\bar u_A\}$.

Now consider the side $i$ that is behind, or either side if $x_0=0$. Its selection prospects are $p(|x_0|)\le2q(x_0)$. For $\beta$ close to $1$, its payoff $B_i\,[p(|x_0|)-R_i^2/(2\theta_i)]$ is therefore negative in every period, although it could secure a positive payoff in every period by making no effort. This contradicts equilibrium. Hence both reductions are at their caps, and $R_H-R_A=\delta$ gives the last claim.

The exceptional case can occur. Let $\rho=\kappa_i=c_i=1$, $B_H=2$, $B_A=1$, $\bar u_H=0.6$, $\bar u_A=0.3$, $\delta=0.3$ and $x_0=0$. Then~\eqref{eq:lq} holds, and maximum effort by both sides keeps the gap at zero. Suppose that side $i$ lowers its effort by $r_t\in[0,\bar u_i]$ in period $t$, and let $r_0=0$ and $v_t=\sum_{s\le t}r_s$. Its selection prospects in period $t$ fall by $\ell(v_t)$, where $\ell(v)=\tfrac12-1/(1+e^v)$ is increasing and concave on $[0,\infty)$ with $\ell(0)=0$. Since $r_{t-1}+r_t\le1.2$, we have $\ell(v_t)\ge\ell(r_{t-1}+r_t)\ge0.22\,(r_{t-1}+r_t)$, so the discounted loss of selection prospects is at least $0.22\,(1+\beta)\sum_t\beta^{t-1}r_t$. The discounted saving in effort costs, divided by $B_i$, is at most $(\bar u_i/B_i)\sum_t\beta^{t-1}r_t=0.3\sum_t\beta^{t-1}r_t$. For $\beta\ge0.4$, no deviation pays, and maximum effort by both sides is an open-loop Nash equilibrium.
\end{proof}

\noindent
\textbf{Interpretation.} As $\beta\to0$, \eqref{eq:patientgap} and the conditions in part~(iii) and on the effort caps converge to those of the period-by-period model. The case $\beta=0$ itself is excluded, because efforts after the first period would then not affect the objective; repeated one-period decisions are described by Theorem~\ref{thm:longrun}. In the constant-gap equilibria of part~(iii), patience raises the highest sustainable rate of AI progress by the factor $1/(1-\beta)$, because the incentives of both sides, and with them the difference between the two, are scaled up by this factor. The curvature condition there is restrictive. It amounts to $\beta\le\big(1-\sqrt{\rho^2\max\{\theta_H,\theta_A\}/(6\sqrt3)}\,\big)^2$, which is about $0.015$ in the running example, and it is harder to satisfy the more patient the sides are. It is sufficient but not necessary: at a given steady state, \eqref{eq:patience} can hold for much larger $\beta$, as we show below. A critical rate of AI progress thus also arises in steady-state equilibria between forward-looking sides, but its value and the conditions under which such equilibria exist depend on patience. \citet{athey2001} also compare myopic firms with firms that commit to plans in advance. They ask when leaders invest more than laggards, and no outside progress moves the gap.

Part~(iv) shows the limit of this effect. More patient sides adapt more at any given gap, so their net adaptation matches a given rate of AI progress only at a wider gap. Each side's cost reduction in the steady state, $\theta_i\delta/(\theta_H-\theta_A)$ per period, does not change, but the selection prospects of the side that is behind tend to zero as $\beta\to1$. For $\beta$ close to $1$, that side does better by not adapting at all. Fixed effort caps do not restore the steady state, except in the special case in which maximum effort by both sides exactly offsets AI progress.

Other departures can pay at lower degrees of patience. Condition~\eqref{eq:patience} rules out all of them. The number $M(x)$ in it is the largest average curvature of a side's selection prospects as seen from its current position. We evaluate the condition in the running example at the steady state that favors the human agent ($x_0<0$), with the effort caps raised to $\bar u_H=6$ and $\bar u_A=1.5$ so that they do not bind. It holds for $0<\delta\le\gd$ if $\beta\le0.31$, and for $\delta=0.5$ if $\beta\le0.37$. With $\beta=0.2$, it also holds for $\delta=1.6$, so AI progress faster than $\gd=1.5$ is offset in equilibrium. With $\delta=0.5$ and $\beta=0.6$, by contrast, the AI side can raise its discounted payoff by $48\%$ through a temporary increase in effort by which it overtakes the human agent. In our computations, such deviations are profitable from $\beta\approx0.48$ up to $0.6$, the largest value examined. Between $0.37$ and $0.48$, we found no profitable deviation of either side, which is numerical evidence and not a proof (Appendix~\ref{app:numerical}).

The proposition concerns steady states only. It does not show that paths from other initial gaps converge to them, it does not rule out other equilibria that sustain the human role at higher rates, and it does not cover equilibria in which efforts respond to the current gap.

\section{Appendix: Numerical Methods}
\label{app:numerical}

\paragraph{Effort caps.} With $\bar u_H=3$ and $\bar u_A=1$, \eqref{eq:lq} holds for every value of $\theta_H$ used, so the caps bind neither in Table~\ref{tab:duration} nor in the figures, with the exception of Figure~\ref{fig:outcomes}b, where $\bar u_H=1$. The computations for patient sides use the other parameters of the running example with the caps raised to $\bar u_H=6$ and $\bar u_A=1.5$, which satisfy the condition in Proposition~\ref{prop:patience} for every $\beta\le0.6$, the largest value considered.

\paragraph{Outcomes (Figure~\ref{fig:outcomes}).} The solid line is computed on a grid with spacing $0.01$, as the running maximum of $N$ from a tie to the left and as its running minimum from a tie to the right.

\paragraph{Paths (Figures~\ref{fig:outcomes},~\ref{fig:paths} and~\ref{fig:duration}a).} Realized gaps solve $G(x)=v$, which we compute by bisection to machine precision. The two paths in Figure~\ref{fig:duration}a use the same $400$ draws from the uniform distribution on $[-1,1]$, multiplied by $0.9$ and by $2.5$ (NumPy generator \texttt{default\_rng} with seed $3$).

\paragraph{Dates of loss (Table~\ref{tab:duration} and Figure~\ref{fig:duration}b).} For Gaussian shocks with standard deviation $\sigma$, the next gap $z$, given the current gap $x$, has the density
\[
k(x,z)=\frac1\sigma\,\phi\Big(\frac{G(z)-x-\delta}\sigma\Big)\,G'(z),
\]
where $\phi$ is the standard normal density. Let $\chi(x)$ now denote the probability, in the discrete-time model, that the human agent is selected in the current or in a later period when the current gap is $x$. Then $\chi(x)=1$ for $x\le0$ and
\[
\chi(x)=\int_{-\infty}^0k(x,z)\,dz+\int_0^\infty k(x,z)\,\chi(z)\,dz\quad\text{for }x>0,\qquad \chi(x)\to0\ \text{ as }x\to\infty .
\]
For $x\le0$, the expected number of periods $D(x)$ until the first loss and the probability $P_{\mathrm{regain}}(x)$ that the task is regained after the first loss satisfy
\[
D(x)=1+\int_{-\infty}^0k(x,z)\,D(z)\,dz,\qquad
P_{\mathrm{regain}}(x)=\int_{-\infty}^0k(x,z)\,P_{\mathrm{regain}}(z)\,dz+\int_0^\infty k(x,z)\,\chi(z)\,dz .
\]
Since $T_{\mathrm{final}}>t$ if and only if the human agent is selected in period $t$ or later, $\E\,T_{\mathrm{final}}=\sum_{t\ge0}\E\,\chi(x_t)$, which is the value at $x_0$ of the solution of
\[
J(x)=\chi(x)+\int_{-\infty}^\infty k(x,z)\,J(z)\,dz,\qquad J(x)\to0\ \text{ as }x\to\infty .
\]
We solve these linear equations by the Nystr\"om method. The line is truncated to $[-\xh-50,\,2\xh+50]$ in the table, where $\sigma=1$, so that the omitted parts of the integrals are negligible at the points at which the solutions are evaluated. The interval is divided at zero, where $\chi$ and $J$ jump, and each part is divided into panels of width at most $0.8\,\sigma$ with $24$ Gauss--Legendre nodes, about $3{,}200$ nodes in all. With an interval that is longer by $10$ on each side and panels of width $0.5\,\sigma$, about $6{,}100$ nodes, no date changes by more than $0.001$ periods and no probability by more than $0.0001$. In Figure~\ref{fig:duration}b, the interval extends $21\sigma^2/\delta+6\sigma+4$ units beyond $-\xh$ and $2\xh$, and the panels have width at most $\sigma$ with $12$ nodes. For $\sigma=0.7$, $1$ and $2$, this rule and the one with $24$ nodes give the same dates and probabilities to at least seven digits. The dotted line evaluates the double integral in Corollary~\ref{cor:return}(ii) by the trapezoidal rule.

As a check, we simulated between $20{,}000$ and $400{,}000$ paths for each value of $\theta_H$ in the table, with $G^{-1}$ interpolated from a table and refined by a Newton step. A path is followed, without a limit on the number of periods, until its gap exceeds $30$. The date of the final loss is recorded as one plus the last period with $x_t\le0$ up to then. The probability of a later return, about $10^{-12}$, is neglected. The simulated dates and probabilities agree with the computed ones within two standard errors.

\paragraph{Patient sides: sufficient condition (Appendix~\ref{sec:patience}).} The number $M(x)$ is the supremum over $v$ of $m(x,v)=2\,[p(x-v)-p(x)-\rho q(x)v]/(\rho v)^2$, with $m(x,0)=q(x)[1-2p(x)]$. Since $|p'''|\le\rho^3/8$, $m$ is Lipschitz continuous with constants $\rho/8$ in $x$ and $\rho/24$ in $v$. We evaluate $m$ on a grid with spacing $0.005$ in both variables for $|v|\le60$ and add the largest errors that these constants allow between grid points. For $|v|>60$, we use the bounds $2/(\rho v)^2$ if $v>0$ and $2q(x)/(\rho|v|)$ if $v<0$. The resulting upper bounds for $M$ are compared with $(1-\sqrt\beta)^2$ on intervals of $\beta$ of length $0.001$, each of which corresponds to a range of steady-state gaps. Gaps wider than $12$ are covered by $M\le1/(6\sqrt3)$ for the AI side and by $M(x)\le q(x)^2/[2p(x)-1]$ for $x<0$, which holds because $m(x,v)>0$ then requires $p(x-v)<\tfrac12$. With these errors included, \eqref{eq:patience} holds on the whole ranges of $\beta$ and $\delta$ stated in Appendix~\ref{sec:patience}, not only at grid points.

\paragraph{Patient sides: profitable deviations.} To search for profitable deviations from the steady state with $\delta=0.5$ and $x_0<0$, we fix the other side's effort at its steady-state value and solve the deviating side's problem in two ways.

The first is a dynamic program with the realized gap as the state. The value function is interpolated by cubic splines on a grid that extends $14$ units from the steady state to the deviating side's disadvantage and $20$ units to its advantage, with spacing $0.01$ for the AI side and $0.02$ for the human side. In each state, the effort is the best of $61$ equally spaced values between $0$ and the cap, refined by a golden-section search between its neighbors. The caps do not bind, because optimal cost reductions never exceed $\rho\theta_i/[4(1-\beta)]$. Value iteration stops when the value function changes by less than $10^{-12}$. Interpolation limits the accuracy of the computed value to a few millionths of the discounted payoff, so smaller gains cannot be detected in this way.

The second method solves the first-order conditions of the deviating side for the whole path, $R_t=\rho\theta_iq(x_t)+\beta R_{t+1}$, by Newton's method over $110$ periods, after which the gap is held constant. It starts from $144$ different paths for the AI side and $180$ for the human side, and it also follows the solution as $\beta$ falls from $0.6$ in steps of $0.0005$. The discounted payoff of the resulting sequence is then evaluated directly. A positive gain found in this way shows that the steady state is not an equilibrium, because it is the gain from a feasible sequence of efforts, and rounding errors are smaller by many orders of magnitude.

At $\beta=0.6$, the AI side gains $0.066$, or $48\%$ of its discounted payoff, with a peak effort of $1.04$. At $\beta=0.485$, it gains $2.9\times10^{-6}$, or $0.002\%$. The computed gain is positive at every $\beta$ examined from $0.4805$ to $0.6$ and tends to zero as $\beta$ falls toward $0.48$. At $\beta=0.478$ and at ten smaller values down to $0.2$, we found no path other than the steady state that satisfies the first-order conditions, and the dynamic program shows no gain beyond its accuracy. For the human side, neither method finds a profitable deviation at any of eight values of $\beta$ between $0.2$ and $0.6$. Failure to find a deviation is evidence, not a proof, and the computations do not establish an exact or unique critical discount factor. The gain at $\beta=0.6$ can also be verified without optimization: raising the AI side's cost reduction from $1/6$ to $0.7$ for ten periods and then returning to $1/6$ raises its discounted payoff by $13\%$.

\section{Appendix: The HAT Model and the Results Used}
\label{app:hat}

This appendix describes the setting from which the stage game is taken, compares the notation of the two papers and lists every result of HAT \citep{banerjee2026hat} that we use. As in Section~\ref{sec:model}, numbers marked ``there'' refer to the publicly available HAT version (v4, December 2026); the result names identify them if its numbering changes. Our analysis uses only the risk-adjusted costs, not how they are composed.

\paragraph{Agents and tasks.} HAT studies an organization with $D$ managerial layers above a layer of line workers, which is level $D+1$. A position at level $i$ can be filled by a human agent, written $(i,j)$, or by an AI agent, written $(i,k)$, and the organization divides a given task among the available agents (Section~3 there). We compare one human agent with one AI agent at the same level and take the hierarchy itself as given.

\paragraph{Costs and risks.} Agents $(i,j)$ and $(i,k)$ have direct costs $C_{ij}$ and $C'_{ik}$ per unit of time and risks $R_{ij}\ge0$ and $R'_{ik}\ge0$, which give the risk-adjusted costs $\widetilde C_{ij}=C_{ij}+\lambda R_{ij}$ and $\widetilde C'_{ik}=C'_{ik}+\lambda R'_{ik}$. For line workers and the AI agents that can replace them, direct costs are
\begin{equation}
C_{D+1,j}=\textup{Min\$}+\tfrac12\,\Delta\$\,D\,\mu_{D+1,j},\qquad
C'_{D+1,k}=\frac{T_k}{n_k}+M'_k+\tfrac12\,\Delta\$'\,D\,\mu'_{D+1,k}.
\label{eq:directcosts}
\end{equation}
A human agent costs a baseline compensation $\textup{Min\$}$ plus an amount that rises with the agent's skill $\mu_{D+1,j}$. An AI agent costs its training cost $T_k$, expressed per unit of time and spread over $n_k$ deployments, plus an operating cost $M'_k$ and an amount that rises with its capability $\mu'_{D+1,k}$. The parameters $\Delta\$$ and $\Delta\$'$ are the marginal costs of skill and of capability. Costs at managerial levels are derived from a reference cost at the line-worker level and can escalate toward the top of the hierarchy. Human risk covers errors, absenteeism and turnover. AI risk is a weighted sum of reliability, compliance and reputational risk (Sections~3.2 and~3.3 there). The symbols in~\eqref{eq:directcosts} are those of HAT and are used only here. In terms of this equation, AI progress can come from a lower $T_k$, a higher $n_k$, a lower $M'_k$ or a lower risk $R'_{ik}$.

\paragraph{Allocation rule.} The organization chooses the shares of the task that the agents perform so as to minimize total risk-adjusted cost. Moving a share of the task from the human agent to the AI agent lowers the total if and only if
\[
C'_{ik}+\lambda R'_{ik}<C_{ij}+\lambda R_{ij},
\]
that is, if and only if the AI agent has the lower risk-adjusted cost. This is the \emph{Human--AI Substitution Principle} (Theorem~5 there). It holds for any values of the costs. Neither it nor our results need HAT's assumption on how human and AI costs scale (Assumption~1 there).

Table~\ref{tab:notation} compares the notation, and Table~\ref{tab:hatresults} lists the results of HAT that we use and restates them in our notation.

\begin{table}[tb!]
\centering
\caption{Notation of this paper and of HAT \citep{banerjee2026hat}. Entries separated by commas refer to the human side and to the AI side; semicolons separate different objects.}
\label{tab:notation}
\small
\renewcommand{\arraystretch}{1.2}
\begin{tcolorbox}[enhanced, sharp corners, boxrule=0pt, colback=white, frame hidden]
\centering
\rowcolors{1}{gray!20}{gray!0}
\begin{tabular}{>{\raggedright\arraybackslash}p{7.6cm}>{\raggedright\arraybackslash}p{2.9cm}>{\raggedright\arraybackslash}p{2.9cm}}
\toprule
\textbf{Object} & \textbf{This paper} & \textbf{HAT} \\
\midrule
Agents & $H$, $A$ & $(i,j)$, $(i,k)$ \\
Risk-adjusted costs before adaptation & $\widetilde C_H^0$, $\widetilde C_A^0$ & $\widetilde C_{ij}^0$, $\widetilde C_{ik}^{\prime0}$ \\
Initial cost gap; realized cost gap in equilibrium & $y$; $x$ & $g_0$; $g^*$ \\
Adaptation efforts & $u_H$, $u_A$ & $u_j$, $u_k$ \\
Cost reductions from effort & $h_H$, $h_A$ & $h_j$, $a_k$ \\
Costs of effort & $\varphi_H$, $\varphi_A$ & $\phi_j$, $\psi_k$ \\
Stakes of the two sides & $B_H$, $B_A$ & $B_j$, $B'_k$ \\
Selection prospects & $p$, $1-p$ & $p_j$, $p'_k$ \\
Sensitivity of the contest to cost differences & $\rho$ & $\rho$ \\
Adaptation indices & $\theta_H$, $\theta_A$ & $\theta_j$, $\theta_k$ \\
Equilibrium substitution threshold (one-period threshold) & $\gd$ & $\gd$ \\
Closeness of the contest & $q$ & $p_jp'_k$ \\
Net adaptation of the human side; AI progress per period & $N(x)$; $\delta$ & new \\
Tipping point; critical rate & $\xh(\delta)$; $\bar g$ & new \\
\bottomrule
\end{tabular}
\end{tcolorbox}
\end{table}

\begin{table}[tb!]
\centering
\caption{Results of HAT \citep{banerjee2026hat} used in this paper.}
\label{tab:hatresults}
\small
\renewcommand{\arraystretch}{1.2}
\begin{tcolorbox}[enhanced, sharp corners, boxrule=0pt, colback=white, frame hidden]
\centering
\rowcolors{1}{gray!20}{gray!0}
\begin{tabular}{>{\raggedright\arraybackslash}p{4.0cm}>{\raggedright\arraybackslash}p{6.9cm}>{\raggedright\arraybackslash}p{2.5cm}}
\toprule
\textbf{Result in HAT} & \textbf{Content} & \textbf{Used in} \\
\midrule
Theorem~5: Human--AI Substitution Principle & Moving a share of a task from a human agent to an AI agent lowers total cost if and only if the AI agent has the lower risk-adjusted cost. & Section~\ref{sec:model} \\
Theorem~6: Global Optimal Allocation / Extreme Point Optimality & Without further constraints, it is optimal to assign the whole task to an agent with the lowest risk-adjusted cost. & Section~\ref{sec:model} \\
Corollary~6: Irreversibility of Automation & Without further constraints, if AI costs never rise, human costs stay fixed and switching costs are negligible, the task does not return to the human agent once an AI agent is strictly cheaper. & Sections~\ref{sec:introduction}, \ref{sec:progress} \\
Theorem~15: Perturbation Stability & The cost-minimizing allocation is locally stable under small perturbations that preserve the strict ordering of risk-adjusted costs. & Section~\ref{sec:adjustment} \\
Theorem~16: Strategic Substitution Equilibrium & The effort game has a pure-strategy Nash equilibrium if each side's payoff is quasiconcave in its own effort. The task goes to the agent with the lower realized risk-adjusted cost. & Section~\ref{sec:model}, Lemma~\ref{lem:stage} \\
Corollary~8: Uniqueness and General Substitution Threshold & The effort game has the best responses of a zero-sum game. Under Assumption~\ref{ass:stage}, its equilibrium is unique, and the realized gap has the sign of $y-\gd$. & Lemma~\ref{lem:stage}, Section~\ref{sec:adjustment} \\
Theorem~17: Equilibrium Substitution Threshold & In the linear--quadratic case under~\eqref{eq:lq}, $\gd=\rho(\theta_H-\theta_A)/4$, and both efforts are largest at $y=\gd$, where realized costs are tied. & Section~\ref{sec:stage}, Lemma~\ref{lem:stage}, running example \\
Corollary~9: Existence Boundary and Allocation Margin & Theorem~17 also holds with equality in~\eqref{eq:lq}. The selected agent stays the same if $y-\gd$ changes by less than the allocation margin $|y-\gd|$. & Section~\ref{sec:stage}, Proposition~\ref{prop:risk} \\

\bottomrule
\end{tabular}
\end{tcolorbox}
\end{table}

The uniqueness and threshold properties used in this paper, including the linear--quadratic formula and the sufficient curvature condition, are also derived here for the present contest, so that the paper can be read on its own.

\clearpage
\section*{About the Authors}

\begin{minipage}{\textwidth}
\begin{wrapfigure}{l}{0.25\textwidth}
\vspace{-\baselineskip}
\includegraphics[width=\linewidth]{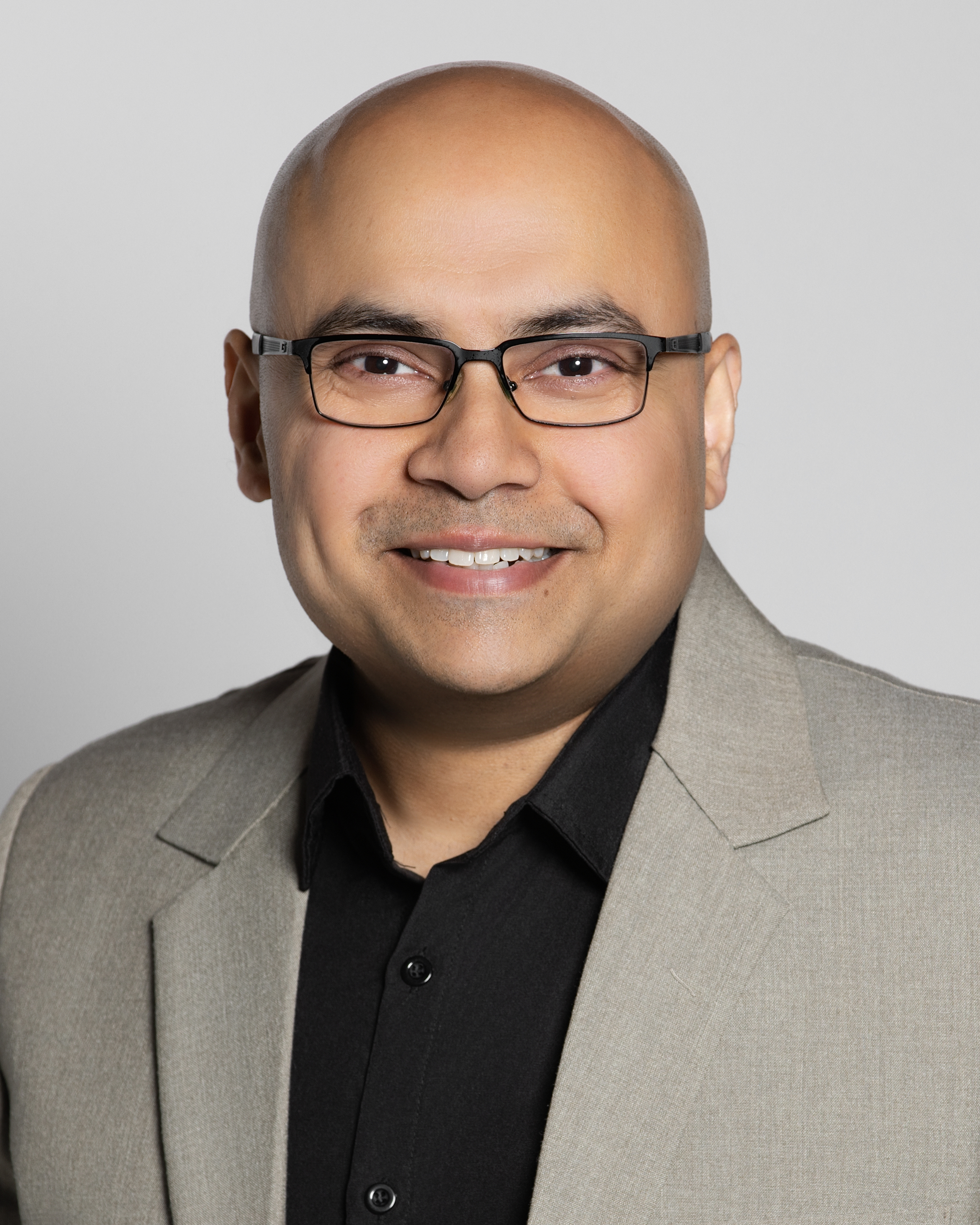} 
\end{wrapfigure}
\textbf{Bonny Banerjee} received M.S. in Electrical Engineering and Ph.D. in Computer Science (major AI, minor Cognitive Science) from the Ohio State University, USA. Just after graduating with Ph.D., he spent 3.5 years (2007-2011, through the Great Recession) leading the research at a startup, which resulted in a number of patents, substantial investor funding, and launch of a commercial product for the end-user which received wide media coverage. The intellectual property was acquired by the leading company in the field. For the last 15 years, he has served as a faculty member at institutions of higher education, and as a consultant for small and large businesses in the U.S. and abroad. Dr. Banerjee holds 8 patents and has published over 75 peer-reviewed articles in reputed journals and conference proceedings on AI agents and related areas. He received the Best Paper Award at a NeurIPS 2023 Workshop. He has served as the Principal Investigator of research projects funded by the U.S. National Science Foundation, Department of Homeland Security, Army, St. Jude Children’s Research Hospital, and startup investors. He serves on the editorial boards of \textit{IEEE Transactions on Cybernetics} (IEEE), \textit{Neural Networks} (Elsevier), and \textit{Brain Theory and Intelligence Science} (Springer Nature) journals.\\
\end{minipage}

\noindent
\begin{minipage}{\textwidth}
\begin{wrapfigure}{l}{0.25\textwidth}
\vspace{-\baselineskip}
\includegraphics[width=\linewidth]{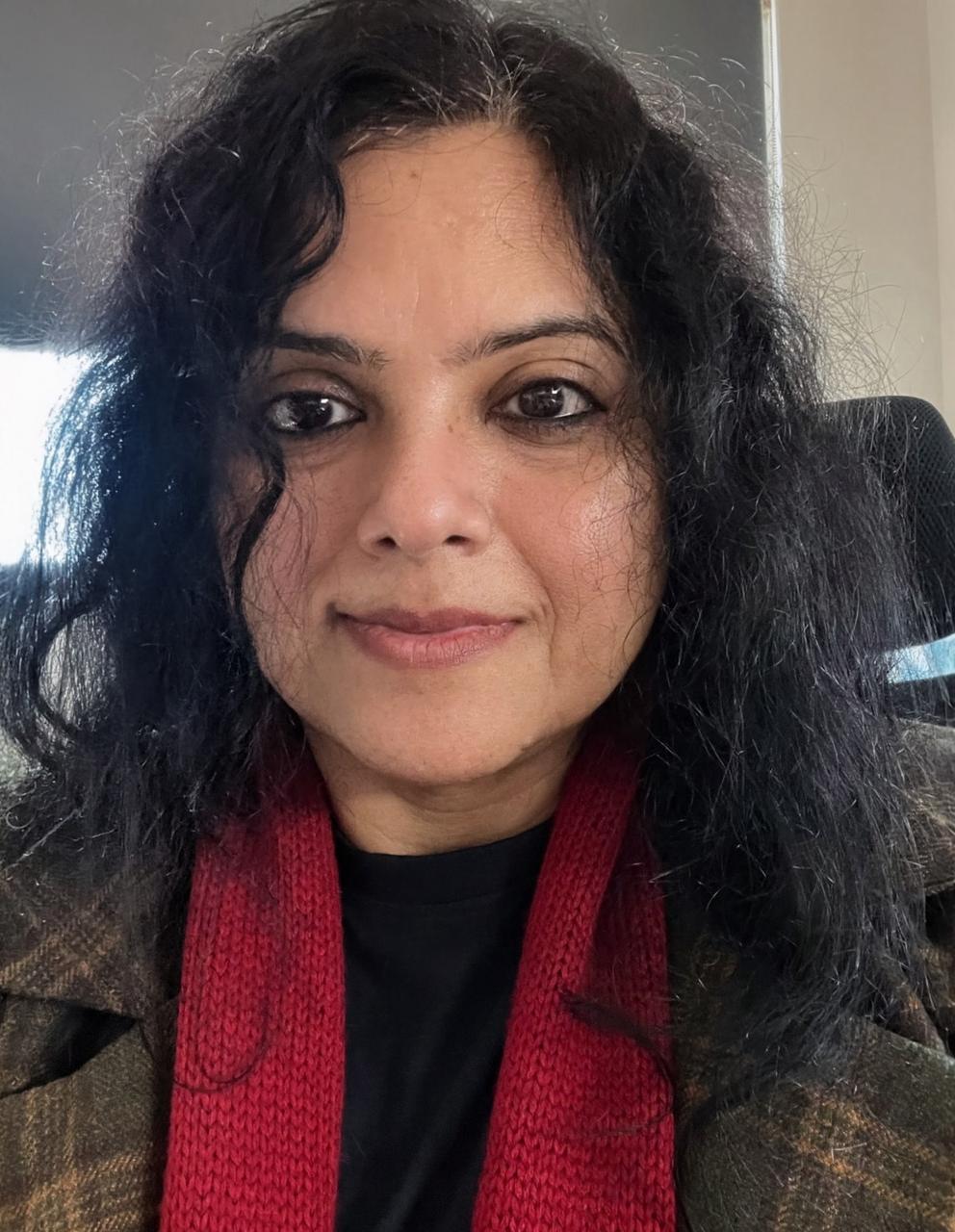} 
\end{wrapfigure}
\noindent\textbf{Simanti Bandyopadhyay} received M.Sc. in Economics from the University of Calcutta, India and Ph.D. in Economics from Jawaharlal Nehru University, New Delhi, India. She is Professor of Economics in the School of Management and Entrepreneurship, Shiv Nadar University, an Institution of Eminence located in Delhi-NCR, India. She was a Senior Economist with National Institute of Public Finance and Policy (an autonomous research institute under the Ministry of Finance, India), New Delhi for 11 years before joining the university. Her professional experience consists of research, consultancy and teaching for over 25 years. She works on development economics, in diverse areas related to development finance and public policy. She has visited many institutions of repute in India and abroad for assignments on research, teaching and research guidance. She received the MacArthur Foundation Award. A regular contributor of research articles and an external reviewer to several international journals on public policy, economics and operations research, Dr. Bandyopadhyay has led important projects and has worked as Advisor/Consultant to the World Bank, Asian Development Bank, United Nations Development Program (UNDP), Planning Commission of India (erstwhile), and multiple Ministries and Commissions in the Government of India and different state governments in India. She has worked extensively on different aspects of Development of South Asian Countries and has conducted international training programs on public finance and public policy for Government officials of South Asian countries.\\
\end{minipage}

\noindent
\begin{minipage}{\textwidth}
\begin{wrapfigure}{l}{0.25\textwidth}
\vspace{-\baselineskip}
\includegraphics[width=\linewidth]{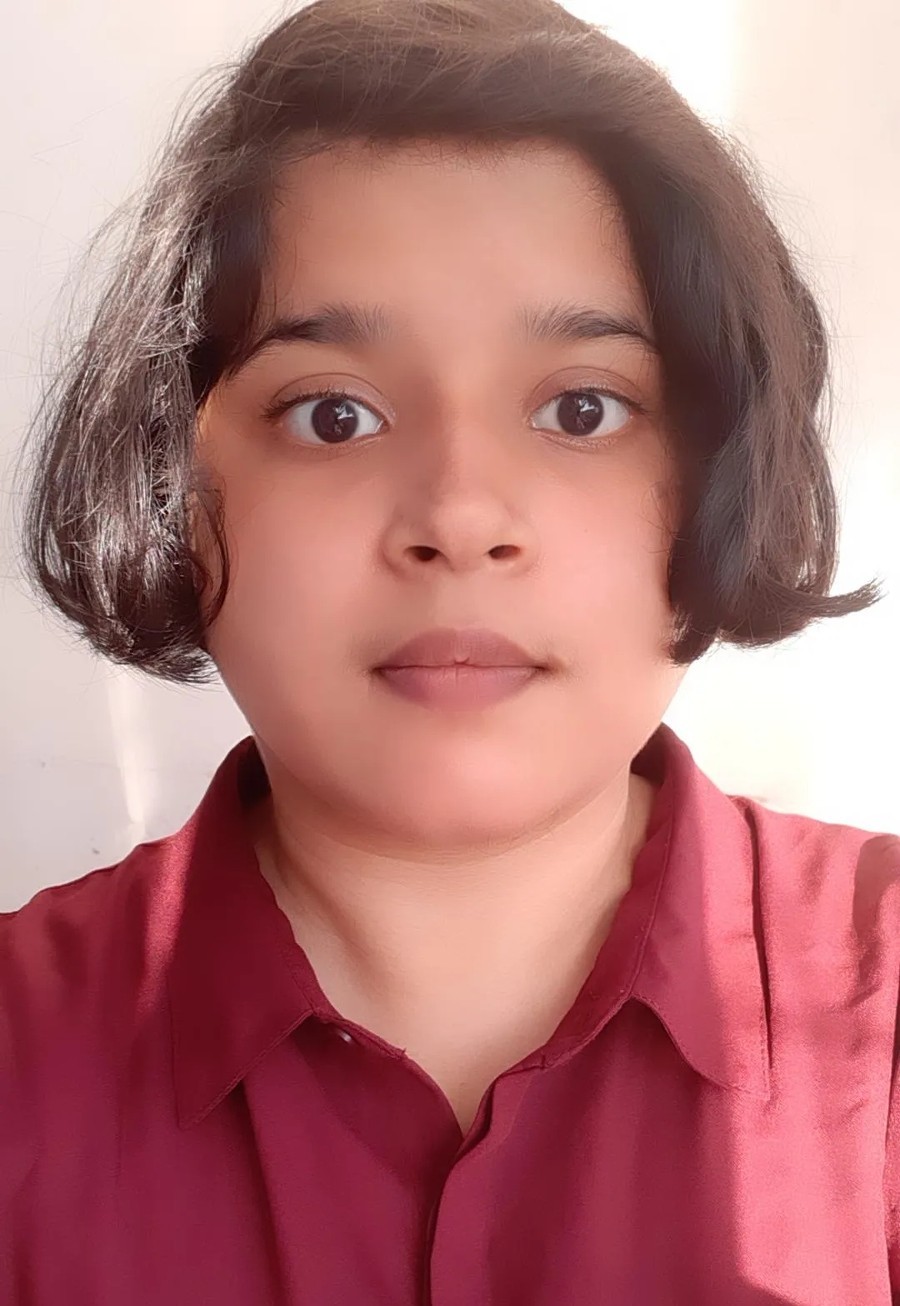}
\end{wrapfigure}
\noindent\textbf{Shreya Singh} earned a Master's in Data Science from Chennai Mathematical Institute, India, and a Master's in Mathematics from Central University of Rajasthan, India. Her research interests include number theory, automatic sequences, stochastic processes, quantitative research, game theory, mathematical modeling, optimization, topological data analysis, and machine learning. She has qualified CSIR NET JRF and GATE Data Science.
\vspace{34mm}
\end{minipage}

\end{document}